\documentclass[sigconf,nonacm]{acmart}

\usepackage{amsmath}
\usepackage{graphicx}
\usepackage{booktabs}
\usepackage{algorithm}
\usepackage{algpseudocode}
\usepackage{xcolor}
\definecolor{hbmBlue}{RGB}{35,105,181}
\definecolor{chipGreen}{RGB}{20,136,85}
\newcommand{\HBM}[1]{\textcolor{hbmBlue}{#1}}
\newcommand{\CHIP}[1]{\textcolor{chipGreen}{#1}}
\usepackage[algo2e,ruled,vlined]{algorithm2e}
\algdef{SE}[MOEFOR]{MoeFor}{MoeEndFor}[1]{\algorithmicfor\ #1\ \algorithmicdo}{\algorithmicend\ \algorithmicfor}

\SetCommentSty{graycomment}
\SetKwProg{Fn}{Function}{:}{}
\makeatletter
\let\c@algocf\c@algorithm
\makeatother
\usepackage{tikz}
\definecolor{moeBfFill}{HTML}{DBE8F7}
\definecolor{moeBfEdge}{HTML}{6F93C4}
\definecolor{moeFpFill}{HTML}{D6EAD3}
\definecolor{moeFpEdge}{HTML}{7FB069}
\definecolor{moeMetaFill}{HTML}{F2F2F2}
\definecolor{moeMetaEdge}{HTML}{9A9A9A}
\definecolor{moeKernelEdge}{HTML}{D1A000}
\definecolor{moeResultEdge}{HTML}{9A6FB0}
\definecolor{moeReplayText}{HTML}{D62728}

\tikzset{
  moe legend/.style={
    x=1bp, y=-1bp,
    every node/.style={inner sep=0pt,outer sep=0pt,
      font=\sffamily\fontsize{7.6}{9}\selectfont},
  },
  moe legend swatch/.style={
    line width=.8bp,rounded corners=1.5bp,
    minimum width=11bp,minimum height=7bp,
  },
  moe fp8/.style={draw=moeFpEdge,fill=moeFpFill},
  moe bf16/.style={draw=moeBfEdge,fill=moeBfFill},
  moe metadata/.style={draw=moeMetaEdge,fill=moeMetaFill},
}

\newcommand{\MoeLegendEntry}[4]{%
  \node[moe legend swatch,#2] at ({#1+5.5},6) {#3};
  \node[anchor=west] at ({#1+14.5},6) {#4};
}

\newcommand{\MoeCommonLegend}[5]{%
  \MoeLegendEntry{#1}{moe fp8}{}{FP8}%
  \MoeLegendEntry{#2}{moe bf16}{}{BF16}%
  \MoeLegendEntry{#3}{moe metadata}{}{#5}%
  \MoeLegendEntry{#4}{draw=moeKernelEdge,line width=1.1bp}{}{Kernel}%
  \node[draw=black,line width=.65bp,rounded corners=.6bp,
    minimum width=7bp,minimum height=3.7bp] at ({#4+5.5},6) {};
}

\usepackage{subcaption}
\usepackage{colortbl}
\usepackage{stfloats}

\providecommand{\Description}[2][]{}
\providecommand{\keywords}[1]{}

\usepackage{xspace}

\newcommand{\sysname}{FacetMoE}
\newcommand{\sys}{\sysname\xspace}
\newcommand{\papertitle}{\sysname: Rethinking MoE Training for Fine-Grained Experts}

\setcopyright{none}
\renewcommand\footnotetextcopyrightpermission[1]{}
\title{\papertitle}

\author{%
  \texorpdfstring{%
    Ximeng Liu\footnotemark[1]\hspace{1.2em}%
    Chenjie Wang\footnotemark[1]\hspace{1.2em}%
    Yufeng Li\footnotemark[2]\hspace{1.2em}%
    Yubin Wang\footnotemark[2]\hspace{1.2em}%
    Junwei Feng\\[4pt]
    Zhuoheng Zhang\hspace{1.2em}%
    Xiaoling Zhou\hspace{1.2em}%
    Yiqiao Liao\footnotemark[3]\hspace{1.2em}%
    Chengru Song\footnotemark[3]\rule[-8pt]{0pt}{0pt}%
  }{Ximeng Liu et al.}%
}
\affiliation{%
  \institution{Independent Researcher}%
  \city{}%
  \country{}%
}

\makeatletter
\g@addto@macro\@authornotes{%
  \setcounter{footnote}{0}%
  \stepcounter{footnote}\footnotetext{Equal contribution.}%
  \stepcounter{footnote}\footnotetext{Project leader.}%
  \stepcounter{footnote}\footnotetext{Corresponding author.}%
}
\makeatother

\begin{document}

\begin{abstract}
Fine-grained Mixture-of-Experts (MoE) architectures improve model quality by activating more, narrower experts without increasing expert computation FLOPs. However, unchanged expert FLOPs mask a fundamental shift in the execution characteristics of MoE layers: activating more experts per token makes sparse communication nearly dense, a larger expert pool increases the cost of high-precision routing, and distributing the same computation across more, narrower experts increases activation traffic and temporary storage, reducing arithmetic intensity. These shifts call for rethinking the design of MoE training systems.
We present \sys, a training system designed for fine-grained MoE architectures. First, \sys exploits diminishing communication sparsity to decouple token dispatch from routing using hardware-assisted AllGather and ReduceScatter, enabling communication to overlap with both router and expert computation. Second, it accelerates high-precision router computation on Tensor Cores through windowed accumulation and FP32 merging. Third, it redesigns MXFP8 expert computation to minimize memory traffic and storage through kernel fusion, shared FP8 representations, and on-chip activation replay.
At the MoE layer level, \sys achieves up to $2.50\times$ speedup over the fastest evaluated baseline while maintaining comparable numerical accuracy. At the end-to-end level, we evaluate \sys through from-scratch training of FG-OLMoE on 8~GPUs and continued pretraining of the 120B-parameter Nemotron~3 Super on 64~GPUs. \sys achieves up to $2.00\times$ the training throughput of Megatron-Core with BF16 All-to-All. Compared with MXFP8 HybridEP, \sys completes both 1.05B-token training runs $1.38\times$ faster, with 22--54\% lower peak device memory and comparable validation loss.
\end{abstract}

\keywords{Mixture-of-Experts, Distributed Training,
Expert Parallelism, MXFP8}

\maketitle
\pagestyle{plain}
\thispagestyle{plain}

\section{Introduction}
\label{sec:introduction}

\begingroup
\setlength{\emergencystretch}{1.5em}

Mixture-of-Experts (MoE) has emerged as a promising architecture
for scaling large language models, allowing model capacity to grow
without proportionally increasing the computation required for
each token. Recent studies have further demonstrated the benefits
of fine-grained MoE architectures, which partition the feed-forward
capacity into more, narrower experts and activate more experts per
token. Under comparable total and activated parameter budgets,
increasing expert granularity enables finer expert specialization
and improves model quality~\cite{dai2024deepseekmoe,krajewski2024scaling}.

However, increasing expert granularity fundamentally changes the
execution characteristics of MoE training. Although the total and
activated expert parameter counts and the expert computation FLOPs
remain unchanged, each token is routed to more experts, the router
evaluates a larger number of experts, and individual expert matrix
multiplications become narrower. These changes expose three
limitations of existing MoE training systems.

\noindent\textbf{Challenge 1: Diminishing benefits of sparse
communication.}
Existing expert-parallel MoE systems commonly use All-to-Allv
to dispatch tokens according to their routing decisions, thereby
avoiding unnecessary communication with GPUs that do not host
any selected experts. However, as the number of activated experts
per token increases, each token becomes increasingly likely to
be dispatched to most GPUs in the expert-parallel group.
For example, under uniform routing with 512 experts, 32 activated
experts per token, and eight expert-parallel GPUs, All-to-Allv
already transfers 98.8\% of the activation volume of AllGather,
even when duplicate transfers to the same GPU are eliminated.
Despite this diminishing communication-volume advantage,
All-to-Allv still requires routing decisions before token dispatch
can begin. Routing-dependent destinations also complicate the use
of fixed multicast groups and the alignment of partial outputs
for in-network reduction.

\noindent\textbf{Challenge 2: Increasing cost of high-precision
router computation.}
As the number of experts increases, the computational cost of
the router grows proportionally. However, router computation
is particularly sensitive to numerical errors, since small
perturbations in the routing logits can change the discrete
Top-$K$ expert selection~\cite{fedus2022switch}.
Existing implementations face a trade-off between numerical
accuracy and computational efficiency. Computing router
projections in FP32 on CUDA cores incurs substantial overhead,
whereas using reduced-precision operands on Tensor Cores
introduces numerical errors even with FP32 accumulation.
Prior techniques that decompose FP32 operands into multiple
BF16 components mitigate operand rounding errors but do not
eliminate Tensor Core accumulation errors, particularly for
GEMMs with long reduction dimensions.

\noindent\textbf{Challenge 3: Increasing memory overhead of
expert computation.}
As individual experts become narrower, the arithmetic intensity
of expert computation decreases, making data movement increasingly
expensive relative to computation. While low-precision formats
such as MXFP8 reduce operand sizes and accelerate GEMMs, existing
MXFP8 implementations only partially address the memory overhead
of the entire expert computation pipeline.
TorchAO~\cite{torchao} performs quantization separately from
grouped GEMMs and maintains multiple FP8 representations of
operands used along different reduction axes.
Transformer Engine~\cite{transformerengine} addresses some of
these overheads through kernel fusion and two-dimensional weight
scaling. However, its evaluated activation-checkpointing path
still materializes replayed activations in BF16 and maintains
separate FP8 representations of activation gradients.
These overheads limit the benefits of MXFP8.

Together, these challenges suggest that efficiently training
fine-grained MoE models requires more than accelerating individual
expert GEMMs. Instead, it requires reconsidering the communication
pattern, the execution of precision-sensitive router operations,
and the dataflow of expert computation.

In this paper, we present \textbf{\sys}, an efficient training
system designed for fine-grained MoE architectures. We find that the changes in execution characteristics induced
by increasing expert granularity also create opportunities to
better exploit modern GPU hardware. \sys realizes these
opportunities through three complementary designs.

\noindent\textbf{Routing-decoupled expert-parallel communication.}
We exploit the diminishing sparsity of token communication
at large Top-$K$ by replacing routing-dependent All-to-Allv
with AllGather for dispatch and ReduceScatter for combine.
This removes the dependency of token dispatch on routing decisions.
The regular communication pattern can use hardware multicast and
in-network reduction on compatible GPU interconnect fabrics.
We further integrate MXFP8 quantization into token dispatch
to reduce communication volume and introduce a double-buffered
chunk pipeline to overlap communication with expert computation
while bounding temporary buffer sizes.

\noindent\textbf{High-precision Tensor Core router computation.}
We accelerate router GEMMs using BF16 operand decomposition
and introduce windowed accumulation to mitigate the numerical
errors of Tensor Core accumulation.
Rather than accumulating over the entire reduction dimension
on Tensor Cores, we divide the reduction into smaller windows
and merge their partial sums using FP32 arithmetic.
We double-buffer the partial sums in an on-chip tensor buffer
to overlap Tensor Core computation with FP32 merging.

\noindent\textbf{IO-efficient MXFP8 expert computation.}
We redesign the MXFP8 expert computation pipeline to minimize
redundant data movement and storage.
We fuse activation and quantization with grouped GEMMs and
gather routed FP8 operands on demand, avoiding intermediate
tensor materialization.
We further introduce shared FP8 representations that allow
weights and activation gradients to be reused across GEMMs
with different reduction axes.
Finally, through careful management of on-chip accumulator
capacity, we fuse activation replay with backward computation,
eliminating the intermediate materialization of replayed
activations under activation checkpointing.

We evaluate \sys at three levels: individual components, the
complete distributed MoE layer, and end-to-end model training.
At the component level, \sys outperforms NCCL All-to-Allv,
DeepEP~v2, and HybridEP at Top-32, reducing pure activation
dispatch latency by 16--39\%, complete GEMM-ready dispatch
latency by 10--38\%, and combine latency by 25--67\%. Its high-precision router
achieves up to $3.38\times$ speedup over CUDA Core FP32, while
reducing the numerical errors of router logits and weight gradients by
factors of $5.7$ and $2.6$, respectively, in our main configuration.
Its MXFP8 expert computation achieves $1.34$--$2.07\times$ and
$1.22$--$1.36\times$ training-step speedups over Transformer Engine
and QuACK++, respectively, and reduces backward peak memory by
26--52\% compared with QuACK++ across five public-model
configurations.
At the MoE layer level, integrating the three designs yields a
$2.22\times$ speedup over the fastest evaluated baseline in our main
configuration. Notably, the speedup over this baseline increases from
$1.19\times$ at Top-8 to $2.50\times$ at Top-64, demonstrating the
growing benefits of \sys as more experts are activated per token.
\sys also achieves the lowest peak allocator memory across all
evaluated configurations while maintaining numerical accuracy
comparable to existing MXFP8 implementations.
For end-to-end evaluation, we train FG-OLMoE from scratch on 8~GPUs
and continue pretraining Nemotron~3 Super, a 120B-parameter model, on
64~GPUs, processing 1.05B training tokens per model. Compared with
Megatron-Core using BF16 All-to-All, \sys completes training
$1.94\times$ and $1.34\times$ faster on FG-OLMoE and Nemotron~3 Super
while reducing peak device memory by 66\% and 17\%, respectively.
Compared with MXFP8 HybridEP, \sys completes both training runs
$1.38\times$ faster while reducing peak device memory by 54\% and
22\%, respectively, and achieving comparable validation loss.\par
\endgroup

\section{Background and Motivation}
\label{sec:related-work}

A Mixture-of-Experts (MoE) layer replaces the feed-forward network
(FFN) in a Transformer block with $E$ experts, activating only
$K$ experts per token~\cite{fedus2022switch,dai2024deepseekmoe,jiang2026mohp}.

Recent studies have explored fine-grained MoE architectures,
which partition the feed-forward capacity into more, narrower
experts~\cite{shi2026omnimoe}. This gives the router finer control
over which parameters are activated for each token. Prior work has
shown that, under comparable total and activated parameter budgets,
activating more, narrower experts per token can improve language model
quality~\cite{dai2024deepseekmoe,krajewski2024scaling,muennighoff2025olmoe}.

Formally, let $n$ denote the intermediate dimension of each expert.
Increasing the expert granularity by a factor of $m$ transforms
the configuration as
\begin{equation}
(E,K,n) \longrightarrow (mE,mK,n/m).
\end{equation}
This scaling preserves both the total expert parameter count,
proportional to $En$, and the activated expert parameter count
per token, proportional to $Kn$.

However, despite its modeling benefits, fine-grained MoE scaling
changes the computational characteristics of MoE layers,
introducing new challenges in communication, router computation,
and expert computation. We examine these three challenges in
the following subsections.

\subsection{Communication}
\label{sec:communication motivation}
In expert-parallel MoE training, token activations are dispatched
to the GPUs hosting their selected experts, and the computed
outputs are subsequently returned to their original GPUs
~\cite{zhang2025popfetcher,skiadopoulos2026symi}.
This process is commonly implemented using All-to-Allv, which
determines token destinations based on routing decisions.
Studies of distributed MoE training identify these token exchanges
as a major communication bottleneck~\cite{liu2025netmoe,liao2025mixnet}.
However, as fine-grained MoE activates more experts per token,
AllGather becomes a potential alternative.

To compare their communication volumes, consider $T$ tokens
of hidden dimension $d$ distributed across $P$ GPUs, with
$E/P$ experts per GPU. We focus on the forward token dispatch.
All-to-Allv sends each token only once to each remote GPU
hosting at least one of its selected experts, whereas AllGather
distributes all tokens to every GPU. Assuming uniform routing
without replacement, their expected communication volumes are
\begin{equation}
\begin{aligned}
\mathbb{E}[V_{\mathrm{A2Av}}]
&= Td(P-1)
\left(1-\frac{\binom{E-E/P}{K}}{\binom{E}{K}}\right),\\
V_{\mathrm{AG}} &= Td(P-1).
\end{aligned}
\end{equation}
Their ratio is therefore
\begin{equation}
\frac{\mathbb{E}[V_{\mathrm{A2Av}}]}{V_{\mathrm{AG}}}
= 1-\frac{\binom{E-E/P}{K}}{\binom{E}{K}}.
\end{equation}

As fine-grained MoE scaling increases $E$ and $K$ while
keeping $P$ fixed, this ratio approaches one, diminishing
the communication-volume advantage of All-to-Allv.
For example, with $E=512$, $K=32$, and $P=8$, All-to-Allv
already transfers 98.8\% of the data volume of AllGather.
Moreover, All-to-Allv requires routing decisions to determine
token destinations, whereas AllGather can initiate communication
as soon as token activations are available, potentially
overlapping communication with router computation.
These observations motivate reconsidering the communication
strategy for fine-grained MoE layers.

\subsection{Router Computation}
\label{sec:router-motivation}

The router determines which $K$ experts process each token.
Given $T$ tokens of hidden dimension $d$, it first computes
a logit for each token--expert pair through a linear projection:
\begin{equation}
G = XW_r:
\mathbb{R}^{T\times d}\rightarrow\mathbb{R}^{T\times E},
\end{equation}
where $W_r\in\mathbb{R}^{d\times E}$ denotes the router weights.
The router then selects the Top-$K$ experts for each token
based on these logits. The projection requires approximately
$2TdE$ floating-point operations. Under fine-grained MoE
scaling, $E$ increases by a factor of $m$, increasing the
projection's computational cost by the same factor.

Compounding this cost, router computation is sensitive to
numerical precision. Top-$K$ selection is a discrete decision:
when the $K$-th and $(K+1)$-th highest scores are close,
as observed in fine-grained MoE models~\cite{chen2026expertsample},
even a small numerical error can change which expert is
selected. Using BF16 or TF32 operands instead of full-precision
FP32 operands can perturb the router logits, even with FP32
accumulation. Hardware measurements also show that internal reduction
precision varies across Tensor Core architectures~\cite{yu2026mmascope}.
Switch Transformer showed that selectively computing routing
operations in FP32 stabilized training
in a configuration where BF16 training diverged
~\cite{fedus2022switch}.

\begingroup
\setlength{\emergencystretch}{1.5em}
Tensor Cores provide high GEMM throughput with reduced-precision
operands such as BF16 and TF32. Conventional router GEMM with
full-precision FP32 operands runs on CUDA cores
~\cite{torchtitanRouterFP32}. Our router benchmarks in
Section~\ref{sec:eval-router} quantify the resulting performance cost.\par
\endgroup

Existing implementations make different precision--performance
trade-offs. DeepSpeed casts both router inputs and weights
to FP32 before the projection~\cite{deepspeedTopKGate}.
Megatron Core supports BF16 operands with configurable FP32
router outputs~\cite{megatronRouterGating}, while TorchTitan's
\texttt{HiMidLoLinear} uses BF16 GEMM with FP32 accumulation
and FP32 outputs, falling back to FP32 GEMM when required
~\cite{torchtitanHiMidLoLinear}. However, FP32 accumulation
and outputs do not eliminate errors introduced by rounding
the operands to lower precision. These limitations motivate
accelerating router computation with Tensor Cores while
preserving the numerical accuracy needed for routing.

\subsection{Expert Computation}
\label{sec:moe-background}
\label{sec:expert computation}

After token dispatch, each expert processes its assigned tokens
through a feed-forward network. Training systems can use grouped
GEMMs to batch expert projections with different token counts
~\cite{yuan2025xmoe}. To understand the computational characteristics
of MoE training, we first summarize the forward and backward
operations of an expert.

For an expert $e$ receiving $T_e$ tokens, let
$X_{\pi,e}\in\mathbb{R}^{T_e\times d}$ denote its gathered
input activations. The forward computation for a SwiGLU
expert~\cite{shazeer2020glu} consists of
\begin{equation}
\label{eq:moe-up}
\begin{aligned}
H_e &= \text{up-projection}(X_{\pi,e})
     = X_{\pi,e}W_{1,e}
     : \mathbb{R}^{T_e\times d}\rightarrow\mathbb{R}^{T_e\times 2n},\\
A_e &= \text{SwiGLU}(H_e)
     : \mathbb{R}^{T_e\times 2n}\rightarrow\mathbb{R}^{T_e\times n},\\
Y_e &= \text{down-projection}(A_e)
     = A_eW_{2,e}
     : \mathbb{R}^{T_e\times n}\rightarrow\mathbb{R}^{T_e\times d}.
\end{aligned}
\end{equation}

In backward, let $S_e$ denote the routing scores and let
$dO_{\pi,e}$ denote the gathered upstream gradients. We define
$A'_e = S_e\odot A_e$, where $\odot$ denotes row-wise scaling.
The backward computation consists of
\begin{equation}
\label{eq:moe-dh}
\begin{aligned}
dA'_e &= \text{down-proj. act. grad.}(dO_{\pi,e})
      = dO_{\pi,e}W_{2,e}^{\top},\\
dA_e &= \text{score scaling}(dA'_e)
     = S_e\odot dA'_e,\\
dH_e &= \text{SwiGLU backward}(H_e,dA_e),\\
dW_{2,e} &= \text{down-proj. weight grad.}(A'_e,dO_{\pi,e})
         = (A'_e)^{\top}dO_{\pi,e},\\
dX_{\pi,e} &= \text{up-proj. input grad.}(dH_e)
           = dH_eW_{1,e}^{\top},\\
dW_{1,e} &= \text{up-proj. weight grad.}(X_{\pi,e},dH_e)
         = X_{\pi,e}^{\top}dH_e.
\end{aligned}
\end{equation}

We use the forward pass to illustrate how expert granularity
and numerical precision affect arithmetic intensity.
The up and down projections require $4T_end$ and $2T_end$
FLOPs, respectively.
Let $b$ denote the storage bytes per
element for expert weights and intermediate activations,
with $b=2$ for BF16 and approximately $b=1$ for FP8.
Assuming BF16 expert inputs and outputs, and ignoring
the HBM traffic of $H_e$ and quantization overhead,
the total memory traffic is
\begin{equation}
B(b)=4T_ed+b(3nd+2T_en).
\end{equation}
Under uniform routing, each expert receives $T_e=TK/E$
tokens on average. The arithmetic intensity is therefore
\begin{equation}
\mathcal{I}(b)
=\frac{6T_end}{B(b)}
=\frac{6}{\frac{4}{n}
+b\left(\frac{2}{d}+\frac{3E}{TK}\right)}.
\end{equation}

Under fine-grained MoE scaling, $E$ and $K$ increase
proportionally while $n$ decreases, leaving $T_e=TK/E$
unchanged. Consequently, the arithmetic intensity decreases
as experts become narrower. Although the total expert FLOPs
remain unchanged, the aggregate activation traffic increases,
making expert computation increasingly susceptible to HBM
bandwidth limitations. The equation also shows that reducing
$b$ can improve arithmetic intensity by decreasing memory
traffic. This motivates two complementary optimizations:
reducing HBM traffic through kernel fusion and tensor reuse,
as explored by SonicMoE~\cite{guo2025sonicmoe}, and using low-precision
formats such as FP8
~\cite{zhao2025deepseekinsights,hernandez2025fp8gemm,fishman2025scalingfp8}
to reduce operand traffic and accelerate expert GEMMs.

\noindent\textbf{Limitations of existing MXFP8 expert layers.}
\label{sec:moe-quant-background}
However, realizing the benefits of FP8 is not as simple as
changing the operand data type. MXFP8~\cite{rouhani2023mx} requires
GEMM operands to be quantized along their reduction axes, introducing
two additional sources of overhead.

First, separate kernels incur extra HBM traffic. In the
unfused forward pass, SwiGLU writes $A_e$ in BF16, which
a separate quantization kernel reads and converts to FP8
for the down-projection GEMM. Fusing SwiGLU with quantization
eliminates this BF16 write and subsequent read. Similarly,
under activation checkpointing~\cite{yuan2024rematerialization},
the unfused backward pass writes the replayed $H_e$ and the
gradient $dA'_e$ to HBM in BF16. SwiGLU backward reads both
back, introducing additional memory traffic.

Second, one-dimensional MXFP8 scaling requires separate
FP8 representations when the same operand is used along
different reduction axes. The forward and input-gradient
GEMMs require weights quantized along different axes.
Similarly, $dH_e$ must be quantized along features for
the input gradient and along expert tokens for the weight
gradient. Even with kernel fusion, these incompatible
scaling requirements prevent a single FP8 representation
from being reused across GEMMs, resulting in redundant
quantization and additional memory traffic.

Existing implementations address these overheads only
partially.
TorchAO~\cite{torchao} performs quantization separately
from grouped GEMMs, requiring quantized operands to pass
through HBM between kernels. Its one-dimensional MXFP8
implementation also prepares two FP8 copies of each weight
for the forward and input-gradient GEMMs, and two copies
of $dH_e$ for the input- and weight-gradient GEMMs.

Transformer Engine~\cite{transformerengine} fuses the
up-projection GEMM with SwiGLU and quantization in forward,
and the down-projection activation-gradient GEMM with
SwiGLU backward and quantization in backward. However,
in the evaluated activation-checkpointing path, the replayed
up projection remains separate from SwiGLU backward.
It recomputes $H_e=X_{\pi,e}W_{1,e}$ and writes it to HBM
in BF16, which the subsequent SwiGLU backward kernel
reads back. Moreover, although Transformer Engine supports
two-dimensional scaling for weights to avoid duplicate
FP8 copies, the evaluated fused backward path still uses
one-dimensional scaling for $dH_e$, producing separate
FP8 copies along the feature and expert-token axes.

Our method addresses these remaining overheads by fusing
the replayed up projection with SwiGLU backward, in addition
to forward and backward kernel fusion. We further apply
two-dimensional scaling to both weights and $dH_e$,
allowing each tensor to use a single FP8 data copy shared
across GEMMs with different reduction axes.

\section{Design}
\label{sec:design}
\subsection{Expert-Parallel Communication}
\label{sec:design-comm}
As discussed in \S\ref{sec:communication motivation}, fine-grained MoE
scaling reduces the traffic savings of All-to-Allv because each token is
increasingly likely to be routed to experts on every GPU. This observation
allows us to replace routing-dependent sparse communication with regular
collective operations. We exploit this opportunity to decouple token
dispatch from router computation, offload cross-GPU aggregation to the
network, and pipeline communication with expert computation.

\noindent\textbf{AllGather--ReduceScatter communication.} At large $K$, All-to-Allv and AllGather have comparable communication volumes. However, All-to-Allv introduces a sequential dependency between router computation and token dispatch. We therefore adopt AllGather for dispatch and ReduceScatter for combine. Since AllGather does not depend on routing decisions, token dispatch can proceed concurrently with router computation. Once routing completes, we perform a separate AllGather for the Top-$K$ indices and routing scores, after which each GPU processes only the tokens assigned to its local experts. For combine, each GPU computes the weighted sum of its local expert outputs in the global token order established by AllGather, with zeros for tokens not assigned to any local expert. We then use ReduceScatter to sum these partial results across GPUs and return each token's output to its original GPU.

The backward pass reverses the communication pattern: AllGather distributes the upstream gradients $dO$, while ReduceScatter aggregates the expert input gradients and routing-score gradients.

We further reduce communication volume by exploiting the MXFP8 operand preparation described in \S\ref{sec:design-moe}. Since feature-wise MXFP8 quantization operates independently on each token row, it can be performed before AllGather without changing the quantized values. We therefore transmit the FP8 payload together with its scales, rather than transmitting BF16 activations and quantizing them at the receivers. With one byte of scale per 32 FP8 elements, this reduces the activation communication volume to 51.6\% of its BF16 counterpart. For the up-projection weight gradient, which requires quantization along the expert-token dimension, we dequantize the received activations and requantize them along that dimension.

\noindent\textbf{Hardware-assisted collective communication.}
On a compatible GPU interconnect fabric, \sys uses hardware
multicast for AllGather dispatch and in-network reduction for
ReduceScatter combine.

For dispatch, hardware multicast lets a GPU send a single copy
of its data for the fabric to replicate across a predefined group
of GPUs. The membership of a multicast group is fixed once
established. With $P$ GPUs, the routing-dependent destinations
in All-to-Allv can form up to $2^{P-1}-1$ distinct nonempty remote
destination sets per source GPU. Supporting those sets through
hardware multicast would require managing multiple groups and
selecting one for each token at runtime. AllGather uses a single
group for all tokens, so the fabric handles replication and
reduces source-side interconnect traffic and GPU-side overhead.

For combine, every GPU stores its locally aggregated expert
outputs in the same global token order. The fabric can therefore
reduce corresponding partial results directly during ReduceScatter.
The irregular token layouts of All-to-Allv require index-based
aggregation on the GPU or data rearrangement before the fabric
can reduce them.

\noindent\textbf{Chunk-pipelined execution.} We further optimize our AllGather--ReduceScatter scheme to reduce memory overhead and improve communication--computation overlap. Gathering the entire sequence requires communication buffers whose sizes grow linearly with the number of tokens. Moreover, performing ReduceScatter only after all expert computations complete limits opportunities for overlapping communication with computation.

\begin{figure}[!t]
  \centering
  \includegraphics[width=\columnwidth]{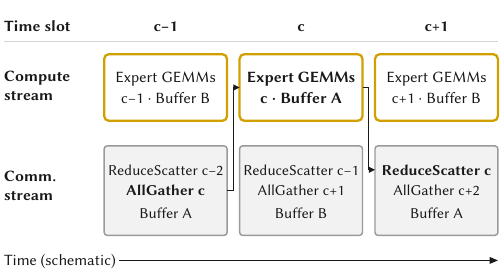}
  \caption{Double-buffered chunk pipeline. While one buffer set serves
  the expert GEMMs for chunk $c$, the other serves ReduceScatter for
  chunk $c-1$ and AllGather for chunk $c+1$. Bold labels and arrows
  trace chunk $c$.}
  \label{fig:communication-pipeline}
  \Description{Two lanes show compute and communication across three
  consecutive time slots. The compute stream alternates between buffer
  sets B, A, and B. In each slot, the communication stream uses the
  other set to combine the previous chunk and dispatch the next chunk.
  Arrows trace the center chunk from AllGather to expert GEMMs and
  then ReduceScatter.}
\end{figure}

To address both issues, we partition tokens into fixed-size chunks and pipeline their communication and computation using two sets of symmetric-memory buffers. While the computation stream processes chunk $c$ using one buffer set, the communication stream performs ReduceScatter for chunk $c-1$ and AllGather for chunk $c+1$ using the other set. Adjacent chunks alternate between the two buffer sets, as illustrated in Figure~\ref{fig:communication-pipeline}.

Let $L$ denote the maximum number of input tokens per GPU and $C$ the chunk size. Double buffering reduces the memory requirement of the activation communication buffers from $\mathcal{O}(PLd)$ to $\mathcal{O}(PCd)$. With a fixed chunk size, increasing the sequence length only increases the number of pipeline iterations, rather than the size of the activation communication buffers.

\subsection{Router Computation}
\label{sec:design-router}

We accelerate router computation using Tensor Cores while
preserving the numerical accuracy required for routing.
Router training involves three GEMMs: one in forward and
two in backward.

Recall that $X\in\mathbb{R}^{T\times d}$ denotes the input
tokens and $W_r\in\mathbb{R}^{E\times d}$ denotes the router
weights. The forward projection computes the logits
$Z\in\mathbb{R}^{T\times E}$, from which the router selects
the Top-$K$ experts and computes their routing scores.
During backward, the gradient $dS$ of the routing scores
is propagated through the score function to obtain the
logit gradient $dZ\in\mathbb{R}^{T\times E}$, treating
the discrete expert selections as fixed.
The three GEMMs are
\begin{equation}
\begin{aligned}
Z &= \text{router-projection}(X)
   = XW_r^{\top},\\
dW_r &= \text{weight-gradient}(dZ,X)
     = dZ^{\top}X,\\
dX_{\mathrm{router}} &= \text{input-gradient}(dZ,W_r)
     = dZW_r.
\end{aligned}
\end{equation}
Here, $dW_r\in\mathbb{R}^{E\times d}$ is the router
weight gradient, and
$dX_{\mathrm{router}}\in\mathbb{R}^{T\times d}$
is the router's contribution to the input gradient.

The input $X$ is stored in BF16, whereas $W_r$ and
$dZ$ are stored in FP32. Consequently, the forward
and weight-gradient GEMMs each have one FP32 operand,
while the input-gradient GEMM has two. Directly computing
these products in FP32 incurs substantial overhead on
CUDA cores. We instead decompose FP32 operands into
BF16 components to enable Tensor Core computation,
and use windowed accumulation to control numerical
errors along the reduction dimension.

\begin{algorithm2e}[t]
\caption{Router forward GEMM with windowed accumulation.}
\label{alg:router-forward-gemm}
\KwIn{$X$ (BF16), $W_{\mathrm r}$ (FP32), window size $w$}
\KwOut{$Z$ (FP32)}

\ForEach{output tile $\tau$ \textnormal{in parallel}}{
    $R \gets 0$ \tcp*{FP32 running sum}
    $J \gets \lceil d/w \rceil$\;

    \For{$j \gets 0$ \KwTo $J-1$}{
        $\beta \gets j\bmod 2$\;

        \tcp{Decompose FP32 weights into three BF16 components}
        $(W_j^{\mathrm{hi}},W_j^{\mathrm{mid}},W_j^{\mathrm{lo}})
        \gets \operatorname{BF16Split}(W_{\mathrm r,\tau,j})$\;

        \tcp{Three accumulators in the tensor buffer}
        $C_\beta \gets \operatorname{AsyncMMA3}
        (X_{\tau,j},W_j^{\mathrm{hi}},W_j^{\mathrm{mid}},
        W_j^{\mathrm{lo}})$\;

        \If{$j>0$}{
            \tcp{Overlap current MMA with previous readback}
            $R \gets R+\operatorname{ReadMerge}(C_{1-\beta})$\;
        }
    }

    \tcp{Read and merge the final window}
    $R \gets R+\operatorname{ReadMerge}(C_{(J-1)\bmod 2})$\;
    $Z_\tau \gets \operatorname{store}(R)$\;
}
\end{algorithm2e}

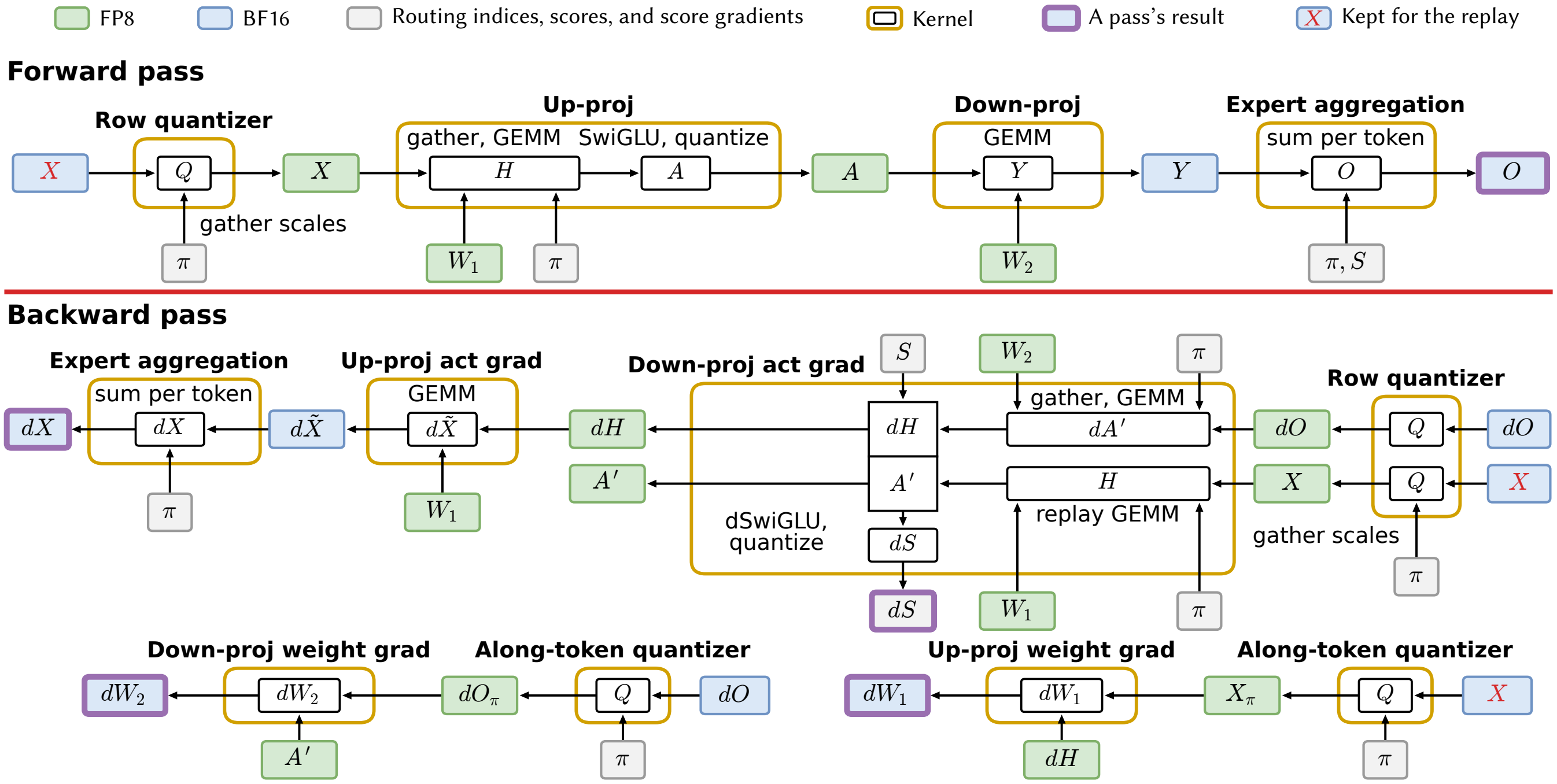
\begin{figure*}[!b]
  \centering
  \resizebox{\textwidth}{!}{%
    \begin{tikzpicture}[moe legend]
      \path[use as bounding box] (0,0) rectangle (511.2,12);
      \MoeCommonLegend{18}{65}{114}{285}{Routing indices, scores, and score gradients}
      \MoeLegendEntry{343}{moe bf16,draw=moeResultEdge,line width=1.9bp}{}{A pass's result}
      \MoeLegendEntry{426}{moe bf16}{\textcolor{moeReplayText}{$X$}}{Kept for the replay}
    \end{tikzpicture}%
  }\par\nointerlineskip
  \vspace{2bp}
  \includegraphics[width=\textwidth]{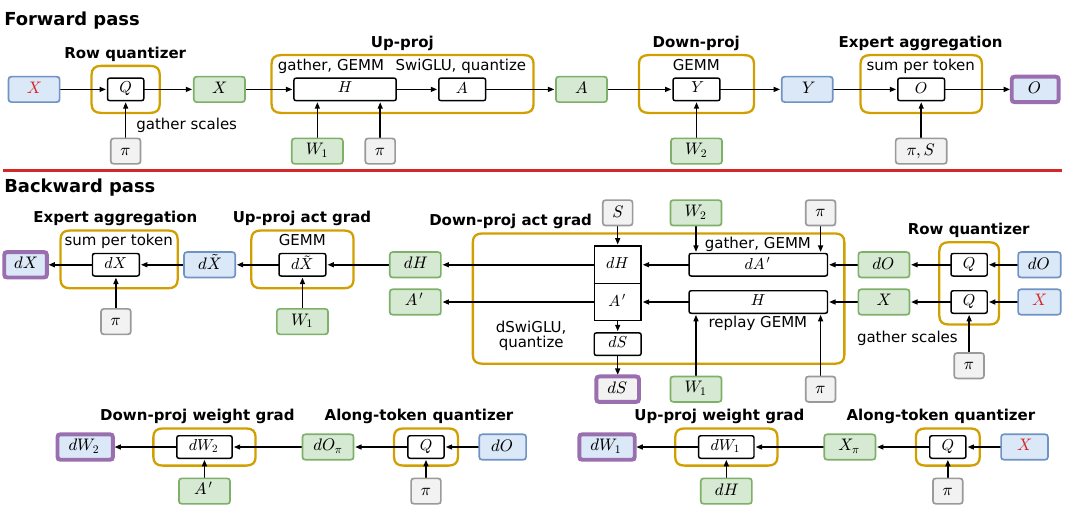}
  \caption{Overview of our MXFP8 expert layer. The figure illustrates the forward and backward dataflows, highlighting fused computation, shared FP8 representations, and fused activation replay.}
  \Description{Flow diagram of the forward and the backward pass of the
  expert layer under a one-line legend: kernels as frames, the tensors between them marked
  by type.}
  \label{fig:moe-workflow}
\end{figure*}

\noindent\textbf{Three BF16 values represent one FP32 value exactly.}
Intuitively, an FP32 value has 24 significant bits and a BF16 value has 8,
so three BF16 values can carry one FP32 value. Following Henry et
al.~\cite{henry2019bfloat16}, we take the BF16 rounding of an FP32 value
$v$ and then the BF16 roundings of two successive residuals,
\begin{equation}
\begin{aligned}
  v^{\mathrm{hi}} &= \operatorname{bf16}(v),\\
  v^{\mathrm{mid}} &= \operatorname{bf16}\bigl(v-v^{\mathrm{hi}}\bigr),\\
  v^{\mathrm{lo}} &= \operatorname{bf16}\bigl(v-v^{\mathrm{hi}}-v^{\mathrm{mid}}\bigr),
\end{aligned}
\label{eq:router-decomp}
\end{equation}
so that, barring underflow, $v=v^{\mathrm{hi}}+v^{\mathrm{mid}}+v^{\mathrm{lo}}$.
The decomposition is therefore a mathematically equivalent rewriting of
$v$, not an approximation: it loses no bit of precision. We decompose
every element of the two FP32 operands, $W_{\mathrm{r}}$ and $dZ$, in this
way: $W_{\mathrm{r}}$ before each forward GEMM and $dZ$ before each
weight-gradient GEMM in backward. A GEMM with one FP32 operand then
becomes the sum of three BF16 GEMMs (BF16$\times$3),
\begin{equation}
  XW_{\mathrm{r}}^{\top}
  = X\bigl(W_{\mathrm{r}}^{\mathrm{hi}}\bigr)^{\top}
  + X\bigl(W_{\mathrm{r}}^{\mathrm{mid}}\bigr)^{\top}
  + X\bigl(W_{\mathrm{r}}^{\mathrm{lo}}\bigr)^{\top},
\label{eq:router-bf16x3}
\end{equation}
and a GEMM with two FP32 operands becomes the sum of nine
(BF16$\times$9).

\noindent\textbf{The rewriting is exact, but Tensor Core accumulation is not.}
Tensor Core accumulation can discard low-order bits through
truncation toward zero~\cite{fasi2021tensorcores}. To illustrate the
resulting error, consider a dot product
$s=\sum_{i=1}^{L}p_i$, where $p_i=a_ib_i$.
Let $\mathcal{T}$ model truncation of the running sum.
Starting from $\hat{s}_0=0$, the accumulation follows
\begin{equation}
\begin{aligned}
\hat{s}_i &= \mathcal{T}(\hat{s}_{i-1}+p_i),\\
\epsilon_i &= \hat{s}_{i-1}+p_i-\hat{s}_i,\\
\epsilon_{\mathrm{full}}
&=s-\hat{s}_L=\sum_{i=1}^{L}\epsilon_i.
\end{aligned}
\end{equation}
For nonnegative products, each $\epsilon_i$ is
nonnegative, so truncation errors accumulate rather
than cancel, biasing the result toward zero.
With mixed-sign products, cancellation is possible
but not guaranteed.

Whether this error matters depends on how the result
is used. The router logits $Z$ feed the discrete
Top-$K$ selection, where small errors can change the
selected experts. The weight gradient $dW_{\mathrm r}$
updates FP32 weights, so accumulation errors can
propagate across training steps. Both therefore
require additional control of Tensor Core accumulation.
In contrast, $dX_{\mathrm{router}}$ is written in BF16,
matching the format of $X$. Since BF16 output rounding
dominates the measured error for this gradient, we
use cuBLAS's BF16$\times$9 GEMM~\cite{cublas}.

\noindent\textbf{Windowed accumulation for the router
logits and weight gradient.}
To mitigate accumulated truncation errors, we divide
the reduction into $J=\lceil L/w\rceil$ windows of at
most $w$ elements and merge their partial sums in FP32.
Let $s_j$ be the exact sum of window $j$, and
$\hat{s}_j$ its Tensor Core accumulation result,
computed using the same truncation model with a
fresh accumulator. The windowed result is
$\hat{s}_{\mathrm{win}}=
\operatorname{fl}_{32}(\sum_{j=1}^{J}\hat{s}_j)$.
Its error can be decomposed as
\begin{equation}
\begin{aligned}
\epsilon_{\mathrm{win}}
&=s-\hat{s}_{\mathrm{win}}\\
&=\sum_{j=1}^{J}(s_j-\hat{s}_j)
+\left(\sum_{j=1}^{J}\hat{s}_j
-\hat{s}_{\mathrm{win}}\right).
\end{aligned}
\end{equation}
The first term captures Tensor Core truncation within
each window, while the second captures FP32 rounding
during the merging of partial sums.

To quantify these errors, we adopt a simplified
relative-error model and apply the standard
floating-point accumulation bounds~\cite{higham2002accuracy}.
Let $u_{\mathrm{TC}}$ and $u_{32}$ denote the
per-operation relative-error bounds for Tensor Core
accumulation and FP32 addition, respectively.
The errors of unwindowed and windowed accumulation
are bounded by
\begin{equation}
\begin{aligned}
|\epsilon_{\mathrm{full}}|
&\leq \gamma_L(u_{\mathrm{TC}})M,\\
|\epsilon_{\mathrm{win}}|
&\leq \left[
\gamma_w(u_{\mathrm{TC}})
+(1+\gamma_w(u_{\mathrm{TC}}))
\gamma_{J-1}(u_{32})
\right]M,
\end{aligned}
\end{equation}
where $M=\sum_{i=1}^{L}|p_i|$ and
$\gamma_k(u)=ku/(1-ku)$.
Since $u_{32}\ll u_{\mathrm{TC}}$, windowed
accumulation replaces a long low-precision reduction
of length $L$ with shorter reductions of length at
most $w$, at the cost of a much smaller FP32
merging error.

We implement this windowed reduction on Tensor Cores
using a dedicated on-chip tensor buffer for partial sums.
For $Z$ and $dW_{\mathrm r}$, we partition the
reduction along the feature and token dimensions,
respectively, with $w=128$.
Within each window, the three BF16 GEMMs use separate
accumulators in the tensor buffer. This prevents the leading
component from overwhelming lower-order contributions.
Their partial sums are then read into
registers and merged into an FP32 running total using
round-to-nearest-even addition. After the final window,
the completed output tile is written to HBM in FP32.

\noindent\textbf{Double buffering for windowed accumulation.}
Reading partial sums at each window boundary can stall the MMA
pipeline. To hide this cost, we alternate between two tensor buffer
regions with three accumulators each. While the MMA warp computes
the next window, the epilogue warps read the previous window's partial
sums and merge them into the FP32 running total. Readback releases
each region for reuse.

Algorithm~\ref{alg:router-forward-gemm} shows the forward GEMM.
The weight-gradient GEMM uses the same schedule. Within each window,
\textsc{AsyncMMA3} accumulates the three BF16 products asynchronously
in one buffer region. \textsc{ReadMerge} reads the partial sums
and merges them in FP32 with round-to-nearest-even addition.

\subsection{MXFP8 Expert Computation}
\label{sec:design-moe}
As discussed in \S\ref{sec:expert computation}, fine-grained MoE reduces the arithmetic
intensity of expert computation, making extra memory traffic increasingly
costly. Existing MXFP8 implementations incur two additional overheads:
intermediate BF16 tensors crossing kernel boundaries and multiple FP8
representations of operands used along different reduction axes. We
address them with fused FP8 computation and shared FP8 representations.
We further fuse activation replay with the backward computation to avoid
materializing the preactivation under activation checkpointing.
Figure~\ref{fig:moe-workflow} summarizes the resulting dataflow.
Appendix~\ref{sec:moe-app-workflow} gives the corresponding unfused
workflow and the operands of the six grouped GEMMs.
We denote the routing mask by $\pi_{t,e}\in\{0,1\}$, the corresponding
routing weights by $S_{t,e}$, and the number of routed token--expert
pairs by $N=TK$.

\noindent\textbf{Fused FP8 computation.}
We reduce HBM traffic in MXFP8 expert computation through two
complementary techniques. First, we fuse activation and quantization
with grouped GEMMs to eliminate intermediate BF16 materialization.
Second, we use routing-aware operand preparation to avoid
materializing expert-ordered FP8 inputs.

\textit{Kernel fusion.} In forward, the up-projection kernel computes
$H_e=X_{\pi,e}W_{1,e}$, applies SwiGLU, and quantizes $A_e$
in its epilogue. As shown in
Algorithm~\ref{alg:fused_mxfp8_forward_colored}, neither $H_e$
nor the unquantized $A_e$ is materialized in HBM. Similarly,
in backward, we fuse the down-projection activation-gradient GEMM
with SwiGLU backward and quantization, avoiding the intermediate
BF16 materialization of $dA'_e$.

\begin{algorithm2e}[!ht]
\caption{Fused MXFP8 expert forward pass.}
\label{alg:fused_mxfp8_forward_colored}
\KwIn{$\HBM{X}$, routing mask $\pi$, scores $S$, and prequantized
      weights $\HBM{\widehat W_1}$, $\HBM{\widehat W_2}$ with scales}
\KwOut{MoE output $\HBM{O}$}
{\scriptsize\HBM{\textbf{Blue: HBM-resident}}\quad
 \CHIP{\textbf{Green: tensor buffer and registers}}\par}

$(\HBM{\widehat X},\HBM{s_X})\gets Q_{\mathrm{feat}}(\HBM{X})$
    \tcp*{token order}
$\HBM{s_{X,\pi}}\gets\operatorname{Gather}(\HBM{s_X},\pi)$
    \tcp*{scales only}
\ForEach{expert $e$ \textnormal{in parallel}}{
    $\CHIP{\widehat X_e}\gets\operatorname{GatherOnLoad}(\HBM{\widehat X},\pi_e)$\;
    $\CHIP{H_e}\gets\operatorname{GEMM}(\CHIP{\widehat X_e},\HBM{\widehat W_{1,e}})$\;
    $(\HBM{\widehat A_e},\HBM{s_{A,e}})\gets
        Q_{\mathrm{feat}}(\operatorname{SwiGLU}(\CHIP{H_e}))$\;
    \tcp{Shared kernel keeps $\CHIP{H_e}$ and BF16 $\CHIP{A_e}$ on-chip}
    $\HBM{Y_e}\gets\operatorname{GEMM}(\HBM{\widehat A_e},\HBM{\widehat W_{2,e}})$\;
}
$\HBM{O_t}\gets\displaystyle\sum_{e:\pi_{t,e}=1} S_{t,e}\,\HBM{Y_{e,t}}$\;
\end{algorithm2e}

To illustrate the traffic reduction, materializing a BF16 tensor $V$
between two kernels requires one HBM write and one read, or
$2b_{16}|V|$ bytes, where $b_{16}=2$ bytes per element.
Since $A$ has $Nn=TKn$ elements, eliminating its intermediate BF16
materialization avoids approximately
\begin{equation}
  \Delta B_A \simeq 2b_{16}TKn
  \label{eq:fp8_fusion_traffic}
\end{equation}
bytes of HBM traffic relative to an unfused activation--quantization
path. This reduces memory movement without changing the expert GEMM
FLOPs.

\begin{figure}[!htbp]
  \centering
  \definecolor{routingRule}{HTML}{D5D5D5}
  \tikzset{routing fp8 diagram/.style={
    x=1bp, y=-1bp,
    every node/.style={inner sep=0pt, outer sep=0pt,
      font=\sffamily\fontsize{7.6}{9}\selectfont},
    kernel label/.style={font=\sffamily\bfseries\fontsize{8}{9}\selectfont},
    bf/.style={moe bf16,line width=.7bp,
      rounded corners=1.25bp, minimum width=24bp, minimum height=10bp},
    fp/.style={moe fp8,line width=.7bp,
      rounded corners=1.25bp, minimum width=24bp, minimum height=10bp},
    op/.style={draw=moeMetaEdge, fill=white, line width=.7bp,
      rounded corners=1.3bp, minimum height=13bp},
    meta/.style={op,moe metadata,minimum height=11bp},
    kernel/.style={draw=moeKernelEdge, line width=1.1bp, rounded corners=3bp},
    flow/.style={->, >=stealth, line width=.65bp, shorten >=.45bp, shorten <=.35bp},
  }}
  \newcommand{\RoutingFpRoutes}{1/1/3,2/1/2,3/2/3}
  \newcommand{\RoutingFpInputs}{%
    \node at (15,7) {$X$};
    \node at (77,7) {$\widehat X$ ($T$ rows)};
    \foreach \row/\y in {1/19,2/31,3/43} {
      \node[bf] at (15,\y) {$x_{\row}$};
      \node[fp] at (77,\y) {$\widehat x_{\row}$};
    }
    \node[op,minimum width=23bp] at (46,31) {$Q_{\rm feat}$};
    \draw[flow] (27,31) -- (34.5,31);
    \draw[flow] (57.5,31) -- (65,31);
  }
  \resizebox{\columnwidth}{!}{%
    \begin{tikzpicture}[moe legend]
      \path[use as bounding box] (0,0) rectangle (240,12);
      \MoeCommonLegend{1}{37}{78}{202}{Routing indices and FP8 scales}
    \end{tikzpicture}%
  }\par\smallskip
  \captionsetup[subfigure]{position=top,justification=raggedright,
    singlelinecheck=false,font={small,sf,bf},labelformat=parens,
    hypcap=true,skip=2pt}
  \begin{subfigure}{\columnwidth}
    \caption[Explicit FP8 gather]{Explicit FP8 gather\hfill{\mdseries $T=3$, $K=2$, $E=3$}}
    \label{fig:routing-fp8-explicit}
    \resizebox{\linewidth}{!}{\begin{tikzpicture}[routing fp8 diagram]
\path[use as bounding box] (0,0) rectangle (240,82);
\RoutingFpInputs

\node[op,align=center,minimum width=34bp,minimum height=22bp]
  at (113,31) {Gather\\+ store};
\node at (164,7) {$\widehat X_{\pi}$ ($TK$ rows)};
\draw[moeFpEdge,densely dashed,line width=.65bp,rounded corners=2bp]
  (138,12.5) rectangle (190,49.5);
\foreach \expert/\one/\two [count=\row from 0] in \RoutingFpRoutes {
  \pgfmathsetmacro{\rowY}{19 + 12*\row}
  \node at (147,\rowY) {$e_{\expert}$};
  \node[fp,minimum width=12.5bp] at (161,\rowY) {$\widehat x_{\one}$};
  \node[fp,minimum width=12.5bp] at (178,\rowY) {$\widehat x_{\two}$};
}
\node[op,minimum width=31bp] at (221,31) {GEMM};
\draw[flow] (89,31) -- (96,31);
\draw[flow] (130,31) -- (138,31);
\draw[flow] (190,31) -- (205.5,31);

\node[meta,minimum width=20bp] (scales) at (77,61) {$s_X$};
\node[meta,minimum width=14bp] (routing) at (122,61) {$\pi$};
\node[meta,minimum width=26bp] (routed-scales) at (172,61) {$s_{X,\pi}$};
\draw[flow] (46,37.5) |- (scales.west);
\draw[flow] (scales.east) -- (104,61) -- (104,42);
\draw[flow] (routing.north) -- (122,42);
\draw[flow] (130,38.5) -- (135,38.5) |- (routed-scales.west);
\draw[flow] (routed-scales.east) -| (221,37.5);

\node[anchor=west] at (1,76) {Extra HBM payload $TKd$ FP8 elements};
\node[anchor=east] at (239,76) {Reads $TK$ routed rows};
\end{tikzpicture}%
}
  \end{subfigure}\par\smallskip
  {\color{routingRule}\hrule height .55bp}\smallskip
  \begin{subfigure}{\columnwidth}
    \caption{Routing-aware FP8 preparation}
    \label{fig:routing-fp8-on-load}
    \resizebox{\linewidth}{!}{\begin{tikzpicture}[routing fp8 diagram]
\path[use as bounding box] (0,0) rectangle (240,110);
\RoutingFpInputs

\draw[kernel] (110,4) rectangle (238,61);
\node[kernel label] at (174,11.5) {Grouped GEMM};
\node at (174,21.5) {Gather rows on load via $\pi$};
\foreach \expert/\one/\two [count=\row from 0] in \RoutingFpRoutes {
  \pgfmathsetmacro{\rowY}{32 + 10.5*\row}
  \node[op,minimum width=93bp,minimum height=8.7bp,line width=.42bp]
    at (174,\rowY) {$e_{\expert}\colon (\widehat x_{\one},\widehat x_{\two})$};
}
\draw[flow] (89,31) -- (110,31);

\node[meta,minimum width=20bp] (scales) at (77,90) {$s_X$};
\node[op,minimum width=51bp] (gather-scales) at (125,90) {Gather scales};
\node[meta,minimum width=26bp] (routed-scales) at (211,90) {$s_{X,\pi}$};
\node[meta,minimum width=14bp] (routing) at (125,71.5) {$\pi$};
\draw[flow] (46,37.5) |- (scales.west);
\draw[flow] (scales.east) -- (gather-scales.west);
\draw[flow] (routing.north) -- (125,61);
\draw[flow] (routing.south) -- (gather-scales.north);
\draw[flow] (gather-scales.east) -- (routed-scales.west);
\draw[flow] (routed-scales.north) -- (211,61);

\node[anchor=west] at (1,104) {Stored HBM payload \textcolor[HTML]{B23731}{$Td$} FP8 elements};
\node[anchor=east] at (239,104) {Reads $TK$ routed rows};
\end{tikzpicture}%
}
  \end{subfigure}\par
  \caption{FP8 operand preparation for feature-reduction GEMMs.
  Both paths read $TK$ routed rows. Gathering on load avoids the
  additional $TKd$-element FP8 write to HBM.}
  \label{fig:routing-fp8-prep}
  \Description{Two stacked subfigures compare explicit FP8 gather and
  gather on load for three tokens routed to two experts each. The first
  writes six expert-ordered FP8 rows to HBM. The second keeps three
  token-order FP8 rows, gathers the scales ahead of time, and fetches
  the same six routed rows inside the grouped GEMM.}
\end{figure}
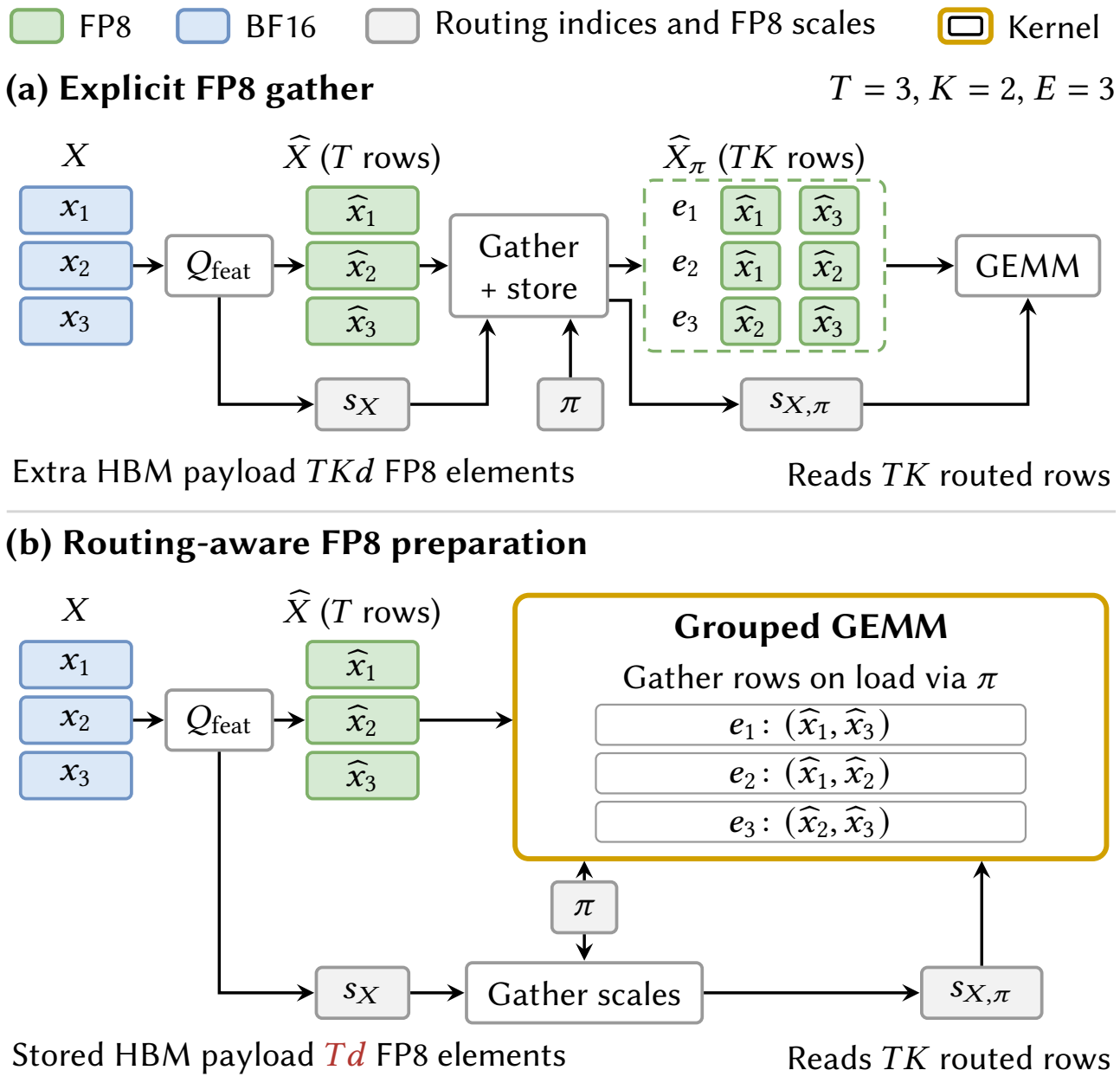

\textit{Routing-aware operand preparation.} Figure~\ref{fig:routing-fp8-prep} illustrates the second technique
by comparing two ways to prepare FP8 operands. Explicit gather
materializes an expert-ordered FP8 payload in HBM
(Figure~\ref{fig:routing-fp8-explicit}).
For feature-reduction GEMMs, we instead quantize $X$ and $dO$
once in their original token order. The grouped GEMMs gather
the required FP8 rows according to $\pi$ as they load their
operands (Figure~\ref{fig:routing-fp8-on-load}).
Only the much smaller scale tables are rearranged per expert
beforehand. This avoids materializing an additional $N\times d$
expert-ordered FP8 payload.
In contrast, weight-gradient GEMMs reduce along the routed-token
dimension, so their $X_\pi$ and $dO_\pi$ operands are separately
gathered and quantized along that axis.

\begin{figure}[!t]
  \centering
  \includegraphics[width=\columnwidth]{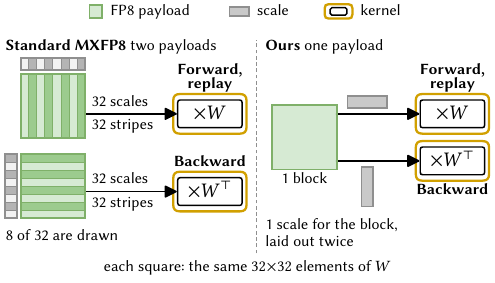}
  \caption{One $32 \times 32$ block of a weight.}
  \Description{One block of a weight drawn three times: twice cut into stripes, along either axis, each with its row of 32 scales and its own product; once whole, read by both products, with its one scale drawn beside each.}
  \label{fig:shared_payload}
  \label{fig:moe-payload}
\end{figure}

\noindent\textbf{Shared FP8 representations.}
Standard one-dimensional MXFP8 quantizes each GEMM operand along its
reduction axis. For the up and down projections, the forward GEMMs
use $W_{1,e}$ and $W_{2,e}$, and the corresponding activation-gradient
GEMMs use $W_{1,e}^{\top}$ and $W_{2,e}^{\top}$. These GEMMs reduce
along different axes of each weight. Similarly, $dH_e$ is reduced
along the feature dimension in $dH_eW_{1,e}^{\top}$ and along the
expert-token dimension in $X_{\pi,e}^{\top}dH_e$. Each of these operands
then needs two FP8 payloads.

We quantize each $32\times32$ block of $W_{1,e}$, $W_{2,e}$, and $dH_e$
with a single power-of-two scale. As Figure~\ref{fig:shared_payload}
shows for a weight block, we store the same scale value in two
axis-specific layouts for Tensor Cores. The forward, replay, and
activation-gradient GEMMs share one FP8 payload per weight, and the
input- and weight-gradient GEMMs share one FP8 payload for $dH_e$.
For $X_\pi$ and $dO_\pi$, we retain separate one-dimensional
quantization because routing changes which token rows share a scale
in the weight-gradient GEMMs.

The memory savings can be quantified from the sizes
of the duplicated operands. Across all $E$ experts,
$W_1$ and $W_2$ contain $3Edn$ elements in total,
while $dH$ contains $2TKn$ elements. Eliminating
the second FP8 copy of each tensor therefore reduces
redundant FP8 storage by approximately
\begin{equation}
  \Delta M_{\mathrm{FP8}}
  \simeq b_8(3Edn+2TKn),
  \label{eq:shared_fp8_saving}
\end{equation}
where $b_8=1$ byte per FP8 element and scale metadata
is excluded. For example, with $E=512$, $d=2048$,
and $n=1280$, eliminating the second FP8 copy of
$W_1$ alone saves $2.5$ GiB. Besides reducing
storage, sharing FP8 payloads avoids redundant
quantization and associated HBM traffic.
The trade-off is a coarser scaling granularity,
whose numerical impact we evaluate in \S\ref{sec:eval-mxfp8-accuracy}.

\begin{figure}[!htbp]
  \centering
  \resizebox{\columnwidth}{!}{%
    \begin{tikzpicture}[moe legend,
      replay stage/.style={draw=black,fill=white,line width=.7bp,rounded corners=1.3bp},
      replay next/.style={replay stage,fill=moeMetaFill},
      replay fp8/.style={moe fp8,line width=.7bp,rounded corners=1.3bp},
      replay partial/.style={moe metadata,line width=.7bp,rounded corners=1.3bp},
      replay label/.style={anchor=west,font=\sffamily\bfseries\fontsize{7.6}{9}\selectfont},
      replay arrow/.style={->,>=stealth,line width=.75bp},
      replay blocked/.style={draw=moeKernelEdge!64!black,line width=.75bp},
      replay occupied/.style={replay blocked,fill=moeKernelEdge!16,rounded corners=1.3bp}]
      \path[use as bounding box] (0,0) rectangle (240,213);
      \MoeLegendEntry{2}{moe fp8}{}{FP8}
      \node[replay label,anchor=east] at (238,6) {Tensor buffer regions};

      \foreach \event in {94,127,209} {
        \draw[black!36,densely dashed,line width=.55bp] (\event,32) -- (\event,207);
      }
      \node[align=center] at (94,23) {$H^{(1)}$ to\\registers};
      \node[align=center] at (127,23) {Epilogue\\starts};
      \node[align=center] at (209,23) {$dA'$ region\\released};
      \foreach \divider in {60,96,148,180} {
        \draw[black!19,line width=.45bp] (2,\divider) -- (238,\divider);
      }

      \node[replay label] at (2,47) {HBM prefetch};
      \foreach \starttime/\endtime/\operands in {
        53/79/{\widehat X,\widehat W_1},
        94/121/{\widehat{dO},\widehat W_2},
        124/150/{\widehat X,\widehat W_1},
        162/188/{\widehat X,\widehat W_1},
        194/223/{\widehat{dO},\widehat W_2}} {
        \path[replay fp8] (\starttime,40) rectangle (\endtime,54) node[midway] {$\operands$};
      }

      \node[replay label] at (2,81) {Replay region};
      \path[replay stage] (53,73) rectangle (94,89) node[midway] {$H^{(1)}$};
      \path[replay stage] (127,73) rectangle (168,89) node[midway] {$H^{(2)}$};
      \path[replay next] (168,73) rectangle (209,89) node[midway] {$H^{(1)}_{\mathrm{next}}$};
      \draw[replay arrow] (94,89) -- (94,156);
      \draw[densely dashed,line width=.75bp] (168,89) -- (168,106.5);
      \draw[replay arrow,densely dashed] (168,127.5) -- (168,156);
      \node at (168,66.5) {$H^{(2)}$ readout};
      \node[anchor=east] at (91,135) {Read out / reuse buffer};

      \node[replay label] at (2,111) {Activation-grad.};
      \node[anchor=west] at (2,120) {region};
      \path[replay stage] (98,109) rectangle (127,125) node[midway] {$dA'$};
      \path[replay occupied]
        (127,109) rectangle (209,125) node[midway] {Occupied until consumed};
      \path[replay next] (209,109) rectangle (238,125) node[midway] {$dA'_{\mathrm{next}}$};
      \node[anchor=east,text=moeKernelEdge!64!black,fill=white,inner xsep=1bp]
        at (165,101) {Next $dA'$ blocked};
      \draw[replay blocked,dashed,->,>=stealth] (173,101) -- (209,101);
      \foreach \x/\tile in {135/1,176/2} {
        \draw[replay arrow,black!75,line width=.5bp] (\x,125) -- (\x,156);
        \node[anchor=west,text=black!75] at ({\x+3},139.5) {$(dA')^{(\tile)}$};
      }

      \node[replay label] at (2,159) {Registers};
      \node[anchor=west] at (2,169) {SwiGLU backward};
      \node[anchor=west] at (2,177) {+ quantize};
      \path[replay stage,dashed] (94,156) rectangle (127,172) node[midway] {$H^{(1)}$ held};
      \path[replay stage] (127,156) rectangle (168,172) node[midway] {$h=1$};
      \path[replay stage] (168,156) rectangle (209,172) node[midway] {$h=2$};
      \node[replay label] at (2,192) {HBM stores};
      \path[replay fp8] (123,185) rectangle (170,199)
        node[midway] {$\widehat{dH}^{(1)},\widehat{A'}^{(1)}$};
      \path[replay fp8] (172,185) rectangle (219,199)
        node[midway] {$\widehat{dH}^{(2)},\widehat{A'}^{(2)}$};
      \path[replay partial] (221,185) rectangle (238,199) node[midway] {$\widetilde{dS}$};
      \draw[replay arrow] (168,172) -- (168,185);
      \draw[replay arrow] (209,172) -- (209,185);
      \draw[replay arrow] (209,176) -- (229.5,176) -- (229.5,185);

      \node[anchor=west] at (2,209) {Time (not to scale)};
      \draw[replay arrow] (64,209) -- (238,209);
    \end{tikzpicture}%
  }
  \caption{Tensor buffer scheduling in fused activation replay. The tensor
  buffer has separate regions for replay and activation-gradient GEMMs.
  Moving replayed preactivations into registers frees the replay region
  for reuse. The activation-gradient region stays occupied until the
  epilogue consumes $dA'$, delaying the next activation-gradient GEMM.}
  \label{fig:fused_replay_schedule}
  \Description{Five timeline lanes show HBM prefetch, the replay and
  activation-gradient regions of the tensor buffer, the register epilogue,
  and HBM stores. Three guides mark
  the transfer of the first replay tile to registers, the start of the
  epilogue when the activation gradient is ready, and the release of the
  activation-gradient region after the epilogue. Downward arrows show
  both replay tiles moving to registers. The first tile stays in
  registers until the first epilogue tile uses it. Two thin arrows show
  the corresponding activation-gradient slices feeding the two epilogue
  tiles. The second replay overlaps the first epilogue tile, and the next
  work unit's replay overlaps the second. Its activation-gradient GEMM
  waits for the epilogue to consume the current gradient. Each epilogue
  tile writes its quantized outputs to HBM, and the accumulated partial
  score gradient is stored after the second tile.}
\end{figure}
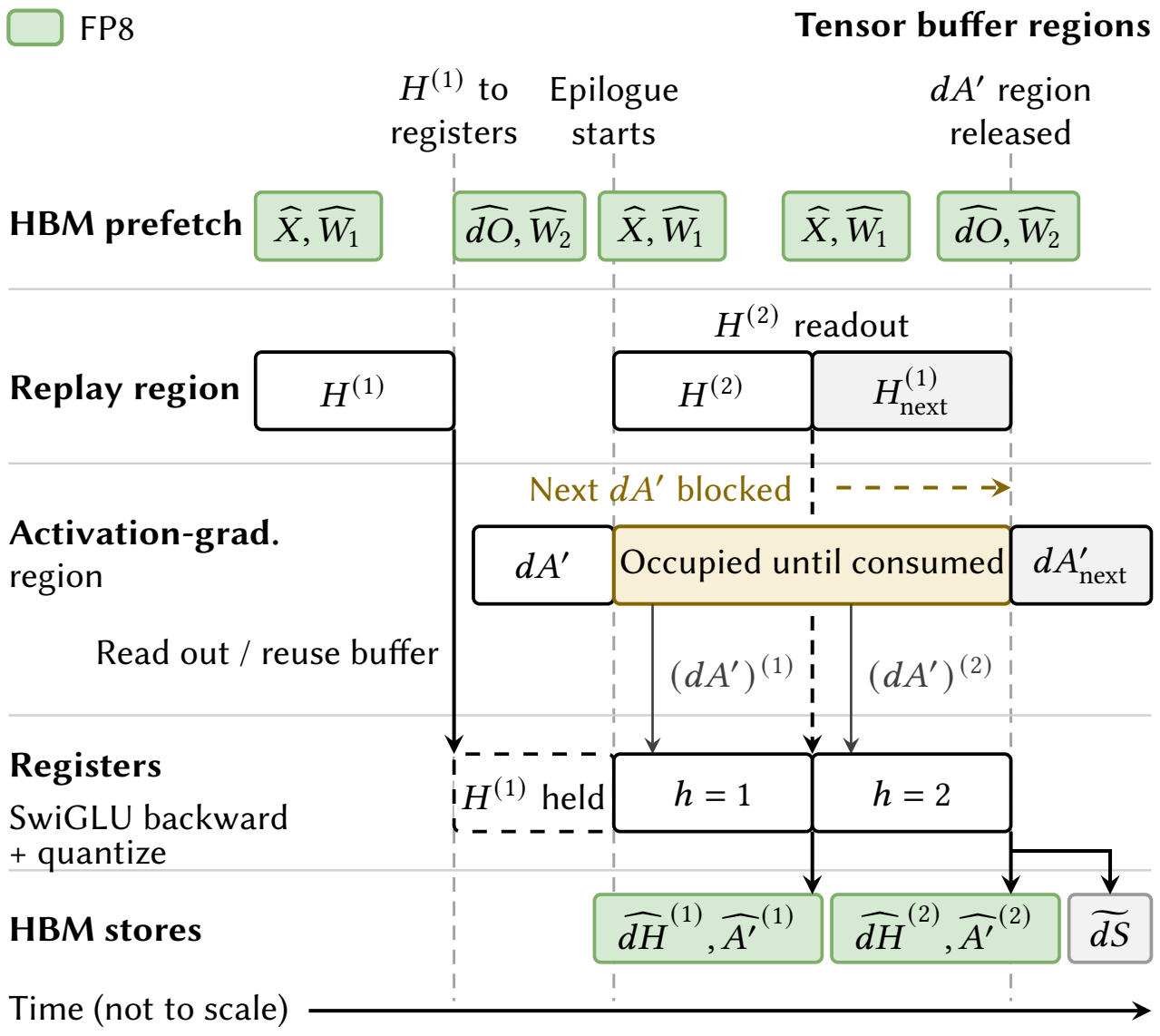

\noindent\textbf{Fused activation replay.}
Beyond the preceding two optimizations, we introduce an additional
optimization for training with activation checkpointing.
Under activation checkpointing, the preactivation $H_e$ is not
retained from the forward pass but must be recomputed for SwiGLU
backward. Existing implementations perform this replay using a
separate up-projection GEMM, write the resulting $H_e$ to HBM in
BF16, and read it back during SwiGLU backward. This introduces
additional HBM traffic even when the activation-gradient GEMM
and SwiGLU backward are already fused.

We eliminate this intermediate materialization by integrating
the replay GEMM into the fused backward kernel. As shown in
Algorithm~\ref{alg:fused_mxfp8_replay}, the kernel computes
the replayed $H_e=X_{\pi,e}W_{1,e}$ alongside
$dA'_e=dO_{\pi,e}W_{2,e}^{\top}$.
Both intermediate results remain on-chip and are immediately
consumed by SwiGLU backward to produce $dH_e$.
The kernel also reconstructs $A'_e=S_e\odot A_e$ for the
down-projection weight gradient and computes the routing-score
gradient $dS_e$. Before writing to HBM, $dH_e$ is quantized
using two-dimensional scaling, while $A'_e$ is quantized
along the expert-token dimension. Consequently, neither the
replayed $H_e$ nor $dA'_e$ is materialized in HBM.
Appendix~\ref{sec:moe-app-method} describes the work units and fallback.

\begin{algorithm2e}[t]
\caption{MXFP8 backward with fused replay.}
\label{alg:fused_mxfp8_replay}
\DontPrintSemicolon
\SetKwInOut{Input}{Input}
\SetKwInOut{Output}{Output}
\definecolor{tensorBufferOrange}{RGB}{193,94,24}
\newcommand{\TensorBuffer}[1]{\textcolor{tensorBufferOrange}{#1}}
\let\REG\CHIP
\Input{Token-ordered FP8 $\HBM{\widehat X},\HBM{\widehat{dO}}$ with scales;
       $\HBM{\widehat W_1},\HBM{\widehat W_2}$ with 2D scales;
       routing mask $\pi$ and scores $S$.}
\Output{$\HBM{\widehat{dH}}$ (one payload, two scale layouts),
        $\HBM{\widehat{A'}}$, and $\HBM{dS}$.}
\smallskip
{\footnotesize\HBM{\textbf{Blue: HBM}}\quad
 \TensorBuffer{\textbf{Orange: tensor buffer}}\quad
 \REG{\textbf{Green: epilogue registers}}}\;
\ForEach{expert $e$ and work unit $u$ \textbf{in parallel}}{
  $\widehat X_{e,u}^{(1)}\gets \operatorname{GatherOnLoad}(\HBM{\widehat X},\pi_{e,u})$\;
  $\TensorBuffer{H_{e,u}^{(1)}}\gets\operatorname{GEMM}(\widehat X_{e,u}^{(1)},\HBM{\widehat W_{1,e}^{(1)}})$
    \tcp*[r]{replay tile 1}
  $\REG{H_{e,u}^{(1)}}\gets\operatorname{MoveToRegs}(\TensorBuffer{H_{e,u}^{(1)}})$
    \tcp*[r]{free replay region}
  $\widehat{dO}_{e,u}\gets\operatorname{GatherOnLoad}(\HBM{\widehat{dO}},\pi_{e,u})$\;
  $\TensorBuffer{dA'_{e,u}}\gets\operatorname{GEMM}(\widehat{dO}_{e,u},\HBM{\widehat W_{2,e}^{\top}})$\;
  \tcp{Keep gradient tile until read}
  $\widehat X_{e,u}^{(2)}\gets \operatorname{GatherOnLoad}(\HBM{\widehat X},\pi_{e,u})$\;
  $\TensorBuffer{H_{e,u}^{(2)}}\gets\operatorname{GEMM}(\widehat X_{e,u}^{(2)},\HBM{\widehat W_{1,e}^{(2)}})$
    \tcp*[r]{reuse replay region}
  $\REG{\widetilde{dS}_{e,u}}\gets 0$\;
  \For{$h\gets 1$ \KwTo $2$}{
    \If{$h=2$}{
      $\REG{H_{e,u}^{(2)}}\gets\operatorname{MoveToRegs}(\TensorBuffer{H_{e,u}^{(2)}})$\;
    }
    $\REG{(dA'_{e,u})^{(h)}}\gets\operatorname{MoveToRegs}(\TensorBuffer{(dA'_{e,u})^{(h)}})$\;
    $\REG{dA_{e,u}^{(h)}}\gets S_{e,u}\odot \REG{(dA'_{e,u})^{(h)}}$\;
    $(\REG{A_{e,u}^{(h)}},\REG{dH_{e,u}^{(h)}})\gets
       \operatorname{dSwiGLU}(\REG{H_{e,u}^{(h)}},\REG{dA_{e,u}^{(h)}})$\;
    $\REG{(A'_{e,u})^{(h)}}\gets S_{e,u}\odot\REG{A_{e,u}^{(h)}}$\;
    $\REG{\widetilde{dS}_{e,u}}\mathrel{+}=
       \langle\REG{(dA'_{e,u})^{(h)}},\REG{A_{e,u}^{(h)}}\rangle$\;
    $(\HBM{\widehat{dH}_{e,u}^{(h)}},\HBM{s_{dH,e,u}^{(h)}})
       \gets Q_{32\times32}(\REG{dH_{e,u}^{(h)}})$\;
    \tcp{one FP8 payload}
    $(\HBM{(\widehat{A'}_{e,u})^{(h)}},\HBM{s_{A',e,u}^{(h)}})
       \gets Q_{32\times1}(\REG{(A'_{e,u})^{(h)}})$\;
  }
  $\HBM{\widetilde{dS}_{e,u}}\gets\REG{\widetilde{dS}_{e,u}}$\;
}
$\HBM{dS}\gets\operatorname{ReduceWorkUnits}(\HBM{\widetilde{dS}})$\;
\end{algorithm2e}

Fusing the replay and activation-gradient GEMMs introduces an
on-chip storage challenge. A full work unit processes 256 token
rows and 256 activation channels. The replayed preactivation $H_e$
spans 512 channels across the two SwiGLU branches, while $dA'_e$
spans 256 channels. Keeping both halves of $H_e$ in the tensor
buffer at once would leave no room for $dA'_e$.

To accommodate both GEMMs, we split the replayed preactivation
into two 256-column tiles. We compute the first tile and move
it to registers, freeing its region in the tensor buffer. We then
compute $dA'_e$ and the second tile of $H_e$ in separate buffer
regions. The epilogue consumes both replay tiles together with
$dA'_e$ to perform SwiGLU backward without materializing $H_e$ in HBM.
As illustrated in Figure~\ref{fig:fused_replay_schedule}, this
arrangement lets the two GEMMs share the tensor buffer.
Once $H^{(2)}$ moves to registers, the next work unit can start
replay while the current epilogue processes its second tile.
The next activation-gradient GEMM must wait until the epilogue consumes
the current $dA'_e$ and releases its buffer region.

The memory benefit follows directly from the size of the
preactivation. Across all experts, $H$ contains $2TKn$
elements. Avoiding its BF16 materialization eliminates
a temporary tensor of size
\begin{equation}
    M_H = 2b_{16}TKn,
\end{equation}
and removes one HBM write and one read, saving approximately
\begin{equation}
    \Delta B_{\mathrm{replay}}
    \simeq 2M_H = 4b_{16}TKn.
    \label{eq:replay_traffic}
\end{equation}
For $T=32768$, $K=32$, and $n=1280$, this corresponds
to a $5$ GiB preactivation tensor and approximately
$10$ GiB of avoided HBM traffic per replay.
The fused kernel performs the same replay GEMM computation,
but eliminates the intermediate HBM transfer.

\newif\ifmoeBF
\moeBFtrue
\newif\ifmoeStepBFPartial
\newif\ifmoeOneCluster
\moeOneClustertrue
\newcommand{\moeRowCount}{four}
\newcommand{\moeShapeD}{2048}
\newcommand{\moeShapeN}{1280}
\newcommand{\moeShapeE}{512}
\newcommand{\moeShapeK}{32}
\newcommand{\moeTokTa}{4{,}096}
\newcommand{\moeTokTb}{8{,}192}
\newcommand{\moeTokTc}{16{,}384}
\newcommand{\moeTokTd}{32{,}768}
\newcommand{\moeTokTe}{65{,}536}
\newcommand{\moeTokTf}{98{,}304}
\newcommand{\moeTokMin}{4{,}096}
\newcommand{\moeTierCount}{six}
\newcommand{\moeTokMax}{98{,}304}
\newcommand{\moeTokMain}{32{,}768}
\newcommand{\moeWeightsBF}{7.5}
\newcommand{\moeHGiB}{5.0}
\newcommand{\moeFusedPeakTa}{4.89}
\newcommand{\moeTwoPeakTa}{5.19}
\newcommand{\moeFusedPeakTb}{5.79}
\newcommand{\moeTwoPeakTb}{6.38}
\newcommand{\moeFusedPeakTc}{7.59}
\newcommand{\moeTwoPeakTc}{8.75}
\newcommand{\moeFusedPeakTd}{11.18}
\newcommand{\moeTwoPeakTd}{13.50}
\newcommand{\moeFusedPeakTe}{11.70}
\newcommand{\moeTwoPeakTe}{18.91}
\newcommand{\moeFusedPeakTf}{12.22}
\newcommand{\moeTwoPeakTf}{24.31}
\newcommand{\moeFusedPeakMain}{11.18}
\newcommand{\moeTwoPeakMain}{13.50}
\newcommand{\moeFusedPeakMax}{12.22}
\newcommand{\moeTwoPeakMax}{24.31}
\newcommand{\moeMemFwdTE}{23.00}
\newcommand{\moeMemBwdTE}{35.60}
\newcommand{\moeMemFwdTorchAO}{21.84}
\newcommand{\moeMemBwdTorchAO}{30.15}
\newcommand{\moeMemFwdDeepGEMM}{12.23}
\newcommand{\moeMemBwdDeepGEMM}{20.26}
\newcommand{\moeMemFwdQuack}{11.65}
\newcommand{\moeMemBwdQuack}{19.35}
\newcommand{\moeMemFwdNearOneChunk}{0.82 to 0.95}
\newcommand{\moeMemFwdNearMax}{0.38}
\newcommand{\moeMemBwdNearOneChunk}{0.58 to 0.61}
\newcommand{\moeMemBwdNearMax}{0.28}
\newcommand{\moeIdleS}{0.5}
\newcommand{\moeBurstS}{0.5}
\newcommand{\moeBursts}{three}
\newcommand{\moeBarProcesses}{two}
\newcommand{\moeHeadComposed}{1.22 to 1.32}
\newcommand{\moeProdThroughputGain}{15}
\newcommand{\moeTunedRange}{0.92 to 1.04}
\newcommand{\moeFusedTimeTa}{0.69}
\newcommand{\moeFusedTimeTb}{0.77}
\newcommand{\moeFusedTimeTc}{0.82}
\newcommand{\moeFusedTimeTd}{0.84}
\newcommand{\moeFusedTimeTe}{0.84}
\newcommand{\moeFusedTimeTf}{0.84}
\newcommand{\moeFusedTime}{0.69 to 0.84}
\newcommand{\moeFusedModKernel}{0.84 to 0.96}
\newcommand{\moeTopkKA}{8}
\newcommand{\moeTopkMemA}{5.45 / 6.17}
\newcommand{\moeTopkSpdA}{1{,}786 / 1{,}279}
\newcommand{\moeTopkKB}{16}
\newcommand{\moeTopkMemB}{6.78 / 7.84}
\newcommand{\moeTopkSpdB}{1{,}984 / 1{,}499}
\newcommand{\moeTopkKC}{32}
\newcommand{\moeTopkMemC}{9.44 / 11.18}
\newcommand{\moeTopkSpdC}{2{,}157 / 1{,}625}
\newcommand{\moeTopkQuackMemA}{6.00 / 9.95}
\newcommand{\moeTopkQuackMemB}{7.88 / 13.09}
\newcommand{\moeTopkQuackA}{1{,}406 / 996}
\newcommand{\moeTopkQuackB}{1{,}529 / 1{,}149}
\newcommand{\moeTopkQuackC}{1{,}642 / 1{,}232}
\newcommand{\moeTopkDeepGEMMA}{1{,}321 / 875}
\newcommand{\moeTopkDeepGEMMB}{1{,}481 / 1{,}007}
\newcommand{\moeTopkDeepGEMMC}{1{,}583 / 1{,}103}
\newcommand{\moeTopkTEA}{818 / 749}
\newcommand{\moeTopkTEB}{1{,}164 / 956}
\newcommand{\moeTopkTEC}{1{,}450 / 1{,}074}
\newcommand{\moeStepAllTa}{1.36}
\newcommand{\moeStepAllTb}{1.36}
\newcommand{\moeStepAllTc}{1.34}
\newcommand{\moeStepAllTd}{1.34}
\newcommand{\moeStepAllTe}{1.28}
\newcommand{\moeStepAllTf}{1.27}
\newcommand{\moeStepAllMB}{1.22}
\newcommand{\moeStepAllMC}{1.29}
\newcommand{\moeStepAllMD}{1.24}
\newcommand{\moeStepAllME}{1.23}
\newcommand{\moeStepAllMF}{1.35}
\newcommand{\moeStepAllKA}{1.36}
\newcommand{\moeStepAllKB}{1.33}
\newcommand{\moeHeadStepTE}{1.51}
\newcommand{\moeHeadStepTorchAO}{2.19}
\newcommand{\moeStepSmallest}{1.22}
\newcommand{\moeStepSmallestShape}{GLM-5.2}
\newcommand{\moeModCount}{five}
\newcommand{\moeModMemBwdNear}{0.48 to 0.74}
\newcommand{\moeModFwdLevelCount}{two}
\newcommand{\moeModFwdLevelShare}{1.00 to 1.01}
\newcommand{\moeModTorchAONA}{one}
\newcommand{\moeModTorchAONAWord}{shape}
\newcommand{\moeModLatentShapes}{Kimi K3 and Nemotron 3 Ultra}
\newcommand{\moeModLatentCountCap}{Two}
\newcommand{\moeModTorchAOWeights}{7.5 to 30}
\newcommand{\moeModSpdSmallest}{1.13}
\newcommand{\moeAcrossNear}{1.13 to 1.33}
\newcommand{\moeAcrossNearOther}{1.13 to 1.33}
\newcommand{\moeCellsAll}{thirteen}
\newcommand{\moeModSpdSmallestShape}{GLM-5.2}
\newcommand{\moeModSpdSmallestCall}{forward}
\newcommand{\moeTheQuack}{QuACK++}
\newcommand{\moeTheDG}{DeepGEMM++}
\newcommand{\moeCompositionCount}{two}
\newcommand{\moeStepBFPartialNote}{}
\newcommand{\moeStepBFPartialClause}{}
\newcommand{\moeBFWeightsTa}{7.50}
\newcommand{\moeBFRestTa}{1.49 / 1.63}
\newcommand{\moeBFOursCopiesTa}{3.87 / 3.98}
\newcommand{\moeBFOursMemTa}{4.57 / 4.89}
\newcommand{\moeBFRatioTa}{0.51 / 0.54}
\newcommand{\moeBFWeightsTb}{7.50}
\newcommand{\moeBFRestTb}{2.98 / 3.27}
\newcommand{\moeBFOursCopiesTb}{3.87 / 3.98}
\newcommand{\moeBFOursMemTb}{5.27 / 5.79}
\newcommand{\moeBFRatioTb}{0.51 / 0.54}
\newcommand{\moeBFWeightsTc}{7.50}
\newcommand{\moeBFRestTc}{5.95 / 6.53}
\newcommand{\moeBFOursCopiesTc}{3.87 / 3.98}
\newcommand{\moeBFOursMemTc}{6.66 / 7.59}
\newcommand{\moeBFRatioTc}{0.50 / 0.55}
\newcommand{\moeBFWeightsTd}{7.50}
\newcommand{\moeBFRestTd}{11.91 / 13.06}
\newcommand{\moeBFBarTd}{19.41 / 20.56}
\newcommand{\moeBFOursCopiesTd}{3.87 / 3.98}
\newcommand{\moeBFOursMemTd}{9.44 / 11.18}
\newcommand{\moeBFRatioTd}{0.49 / 0.55}
\newcommand{\moeBFWeightsTe}{7.50}
\newcommand{\moeBFRestTe}{23.81 / 26.13}
\newcommand{\moeBFOursCopiesTe}{3.87 / 3.98}
\newcommand{\moeBFOursMemTe}{9.83 / 11.70}
\newcommand{\moeBFRatioTe}{0.32 / 0.35}
\newcommand{\moeBFWeightsTf}{7.50}
\newcommand{\moeBFRestTf}{35.72 / 39.19}
\newcommand{\moeBFOursCopiesTf}{3.87 / 3.98}
\newcommand{\moeBFOursMemTf}{10.22 / 12.22}
\newcommand{\moeBFRatioTf}{0.24 / 0.27}
\newcommand{\moeBFShapeMB}{GLM-5.2}
\newcommand{\moeBFWeightsMB}{18.00}
\newcommand{\moeBFRestMB}{7.13 / 7.51}
\newcommand{\moeBFOursCopiesMB}{9.29 / 9.56}
\newcommand{\moeBFOursMemMB}{13.57 / 15.14}
\newcommand{\moeBFRatioMB}{0.54 / 0.60}
\newcommand{\moeBFShapeMC}{Qwen3.5-397B-A17B}
\newcommand{\moeBFWeightsMC}{12.00}
\newcommand{\moeBFRestMC}{5.13 / 5.38}
\newcommand{\moeBFOursCopiesMC}{6.19 / 6.38}
\newcommand{\moeBFOursMemMC}{9.53 / 10.56}
\newcommand{\moeBFRatioMC}{0.56 / 0.61}
\newcommand{\moeBFShapeMD}{DeepSeek-V4-Flash}
\newcommand{\moeBFWeightsMD}{12.00}
\newcommand{\moeBFRestMD}{4.51 / 4.76}
\newcommand{\moeBFOursCopiesMD}{6.19 / 6.38}
\newcommand{\moeBFOursMemMD}{8.59 / 9.69}
\newcommand{\moeBFRatioMD}{0.53 / 0.58}
\newcommand{\moeBFShapeME}{Kimi K3}
\newcommand{\moeBFWeightsME}{55.13}
\newcommand{\moeBFRestME}{13.17 / 15.92}
\newcommand{\moeBFOursCopiesME}{28.45 / 29.29}
\newcommand{\moeBFOursMemME}{33.96 / 36.90}
\newcommand{\moeBFRatioME}{0.50 / 0.52}
\newcommand{\moeBFShapeMF}{Nemotron 3 Ultra}
\newcommand{\moeBFWeightsMF}{30.00}
\newcommand{\moeBFRestMF}{23.77 / 34.96}
\newcommand{\moeBFOursCopiesMF}{15.48 / 15.94}
\newcommand{\moeBFOursMemMF}{22.06 / 28.66}
\newcommand{\moeBFRatioMF}{0.42 / 0.45}
\newcommand{\moeBFWithin}{0.42 to 0.61}
\newcommand{\moeBFBeyond}{0.24 to 0.35}
\newcommand{\moeBFVersion}{0.1.2.post1}
\newcommand{\moeVersionTE}{2.19.0}
\newcommand{\moeVersionTorchAO}{0.18.0}
\newcommand{\moeVersionDeepGEMM}{2.8.2}
\newcommand{\moeVersionQuack}{0.6.5}
\newcommand{\moeVersionOurs}{0.6.5}
\newcommand{\moeVersionOursDsl}{4.8.1}
\newcommand{\moeAccStdCount}{four}
\newcommand{\moeAccCGaussOursO}{0.066}
\newcommand{\moeAccCGaussStdO}{0.066}
\newcommand{\moeAccCGaussOursdX}{0.068}
\newcommand{\moeAccCGaussStddX}{0.068}
\newcommand{\moeAccCGaussOursWg}{0.069}
\newcommand{\moeAccCGaussStdWg}{0.069}
\newcommand{\moeAccCGaussOursWu}{0.066}
\newcommand{\moeAccCGaussStdWu}{0.066}
\newcommand{\moeAccCGaussOursWd}{0.066}
\newcommand{\moeAccCGaussStdWd}{0.066}
\newcommand{\moeAccBfGauss}{0.0028 to 0.0035}
\newcommand{\moeAccGaussOurs}{0.066 to 0.069}
\newcommand{\moeAccCHardOursO}{0.053}
\newcommand{\moeAccCHardStdO}{0.055--0.059}
\newcommand{\moeAccCHardOursdX}{0.050}
\newcommand{\moeAccCHardStddX}{0.049}
\newcommand{\moeAccCHardOursWg}{0.075}
\newcommand{\moeAccCHardStdWg}{0.062}
\newcommand{\moeAccCHardOursWu}{0.048}
\newcommand{\moeAccCHardStdWu}{0.047}
\newcommand{\moeAccCHardOursWd}{0.062}
\newcommand{\moeAccCHardStdWd}{0.059--0.060}
\newcommand{\moeAccBfHard}{0.0024 to 0.0134}
\newcommand{\moeHardBinades}{12}
\newcommand{\moeHardSigma}{2}
\newcommand{\moeHardOutliers}{four}
\newcommand{\moeHardFactor}{1024}
\newcommand{\moeSeedsCount}{five}
\newcommand{\moeSeedsGaussWithin}{0.2}
\newcommand{\moeSeedsWgOurs}{0.080}
\newcommand{\moeSeedsWgStd}{0.063}
\newcommand{\moeSeedsWgOver}{1.21 to 1.35}
\newcommand{\moeSeedsWgTopOurs}{3.45}
\newcommand{\moeSeedsWgTopStd}{1.06}
\newcommand{\moeSeedsOtherOver}{0.88 to 1.05}
\newcommand{\moeSeedsWgTopOver}{2.89 to 3.60}
\newcommand{\moeSeedsWuTopOurs}{1.06}
\newcommand{\moeSeedsWuTopStd}{0.43}
\newcommand{\moeSeedsWuTopOver}{2.29 to 2.74}
\newcommand{\moeSeedsDxTopOver}{1.14 to 1.20}
\newcommand{\moeWkWgWhole}{0.062}
\newcommand{\moeWkWgTop}{1.06}
\newcommand{\moeWkWuTopOver}{1.3 to 1.4}
\newcommand{\moeWkDxTopOver}{1.10 to 1.17}
\newcommand{\moeWBwdSaved}{2.5}
\newcommand{\moeAccOursCells}{eleven}
\newcommand{\moeAccOursDrawTokens}{8{,}192}
\newcommand{\moeAccOursDrawDxBefore}{3.68}
\newcommand{\moeAccOursDrawDx}{0.109}
\newcommand{\moeAccOursDxElse}{0.057 to 0.074}
\newcommand{\moeAccOursWgAll}{0.070 to 0.124}
\newcommand{\moeGateMaxLow}{2.4\times 10^{10}}
\newcommand{\moeGateMaxHigh}{9.3\times 10^{10}}
\newcommand{\moeOneChunkMemTe}{15.01 / 18.37}
\newcommand{\moeOneChunkMemTf}{20.58 / 25.56}
\newcommand{\moeOneChunkExtra}{5 to 13}
\newcommand{\moeCapAt}{32}
\newcommand{\moeFusedLevelShapes}{GLM-5.2 and Qwen3.5-397B-A17B}
\newcommand{\moeFusedLevelCount}{two}
\newcommand{\moeCellSpdTEMA}{1.48 / 1.51}
\newcommand{\moeCellSpdQuackMA}{1.31 / 1.31}
\newcommand{\moeCellSpdDeepGEMMMA}{1.36 / 1.47}
\newcommand{\moeCellMemQuackMA}{0.82 / 0.58}
\newcommand{\moeCellMemTEMA}{0.42 / 0.32}
\newcommand{\moeCellSpdTEMB}{1.25 / 1.33}
\newcommand{\moeCellSpdQuackMB}{1.13 / 1.14}
\newcommand{\moeCellSpdDeepGEMMMB}{1.16 / 1.26}
\newcommand{\moeCellMemQuackMB}{1.00 / 0.71}
\newcommand{\moeCellMemTEMB}{0.62 / 0.41}
\newcommand{\moeCellSpdTEMC}{1.70 / 1.57}
\newcommand{\moeCellSpdQuackMC}{1.20 / 1.22}
\newcommand{\moeCellSpdDeepGEMMMC}{1.21 / 1.35}
\newcommand{\moeCellMemQuackMC}{1.01 / 0.74}
\newcommand{\moeCellMemTEMC}{0.57 / 0.39}
\newcommand{\moeCellSpdTEMD}{1.41 / 1.40}
\newcommand{\moeCellSpdQuackMD}{1.15 / 1.17}
\newcommand{\moeCellSpdDeepGEMMMD}{1.16 / 1.28}
\newcommand{\moeCellMemQuackMD}{0.96 / 0.66}
\newcommand{\moeCellMemTEMD}{0.62 / 0.41}
\newcommand{\moeCellSpdTEME}{1.38 / 1.39}
\newcommand{\moeCellSpdQuackME}{1.19 / 1.18}
\newcommand{\moeCellSpdDeepGEMMME}{1.18 / 1.27}
\newcommand{\moeCellMemQuackME}{0.90 / 0.59}
\newcommand{\moeCellMemTEME}{0.64 / 0.40}
\newcommand{\moeCellSpdTEMF}{1.17 / 1.34}
\newcommand{\moeCellSpdQuackMF}{1.21 / 1.33}
\newcommand{\moeCellSpdDeepGEMMMF}{1.25 / 1.49}
\newcommand{\moeCellMemQuackMF}{0.61 / 0.48}
\newcommand{\moeCellMemTEMF}{0.36 / 0.38}
\newcommand{\moeCellSpdTEKB}{1.70 / 1.56}
\newcommand{\moeCellSpdQuackKB}{1.29 / 1.30}
\newcommand{\moeCellSpdDeepGEMMKB}{1.33 / 1.48}
\newcommand{\moeCellMemQuackKB}{0.87 / 0.60}
\newcommand{\moeCellMemTEKB}{--}
\newcommand{\moeCellSpdTEKA}{2.18 / 1.70}
\newcommand{\moeCellSpdQuackKA}{1.27 / 1.28}
\newcommand{\moeCellSpdDeepGEMMKA}{1.35 / 1.46}
\newcommand{\moeCellMemQuackKA}{0.91 / 0.62}
\newcommand{\moeCellMemTEKA}{--}
\newcommand{\moeShapeDimsMA}{512, 32, 2048, 1280}
\newcommand{\moeShapeDimsMB}{256, 8, 6144, 2048}
\newcommand{\moeShapeDimsMC}{512, 10, 4096, 1024}
\newcommand{\moeShapeDimsMD}{256, 6, 4096, 2048}
\newcommand{\moeShapeDimsME}{896, 16, 3584, 3072}
\newcommand{\moeShapeDimsMF}{512, 22, 2048, 5120}
\newcommand{\moeShapeDimsKB}{512, 16, 2048, 1280}
\newcommand{\moeShapeDimsKA}{512, 8, 2048, 1280}
\newcommand{\moeKMin}{6}
\newcommand{\moeKMax}{32}
\newcommand{\moeFusedPeakMB}{15.14}
\newcommand{\moeTwoPeakMB}{15.14}
\newcommand{\moeFusedTimeMB}{0.96}
\newcommand{\moeFusedPeakMC}{10.56}
\newcommand{\moeTwoPeakMC}{10.56}
\newcommand{\moeFusedTimeMC}{0.92}
\newcommand{\moeFusedPeakMD}{9.69}
\newcommand{\moeTwoPeakMD}{9.98}
\newcommand{\moeFusedTimeMD}{0.91}
\newcommand{\moeFusedPeakME}{36.90}
\newcommand{\moeTwoPeakME}{40.95}
\newcommand{\moeFusedTimeME}{0.89}
\newcommand{\moeFusedPeakMF}{28.66}
\newcommand{\moeTwoPeakMF}{41.15}
\newcommand{\moeFusedTimeMF}{0.84}
\newcommand{\moeScaleTableOneIn}{30}
\newcommand{\moeWgradRepeatUp}{10}
\newcommand{\moeWgradRepeatDown}{5}
\newcommand{\moeVersionTELater}{2.21.0}
\newcommand{\moeTEGroupMax}{64}
\newcommand{\moeCallsFwdOverTECells}{1.17 to 3.05}
\newcommand{\moeCallsBwdOverTECells}{1.33 to 2.06}
\newcommand{\moeCallsFwdOverQuackCells}{1.13 to 1.32}
\newcommand{\moeCallsBwdOverQuackCells}{1.14 to 1.33}
\newcommand{\moeCallsFwdOverDeepGEMMCells}{1.16 to 1.45}
\newcommand{\moeCallsBwdOverDeepGEMMCells}{1.26 to 1.49}
\newcommand{\moeNearestNotQuack}{Kimi K3 (forward: DeepGEMM++) and Nemotron 3 Ultra (forward: Megatron-Core)}
\newcommand{\moeStepTimedQuackAtMain}{1.34}
\newcommand{\moeStepTimedQuackCells}{1.22 to 1.36}
\newcommand{\moeStepTimedDeepGEMMAtMain}{1.49}
\newcommand{\moeStepTimedDeepGEMMCells}{1.33 to 1.61}
\newcommand{\moeStepTimedTEAtMain}{1.51}
\newcommand{\moeStepTimedTECells}{1.34 to 2.07}
\newcommand{\moeStepTimedTEMin}{1.34}
\newcommand{\moeStepTimedTorchAOAtMain}{2.19}
\newcommand{\moeStepTimedTorchAOCells}{1.68 to 2.38}
\newcommand{\moeStepTimedTorchAOMin}{1.68}
\newcommand{\moeStepTimedDGTa}{1.61}
\newcommand{\moeStepTimedTETa}{2.07}
\newcommand{\moeStepTimedAOTa}{2.35}
\newcommand{\moeStepTimedDGTb}{1.52}
\newcommand{\moeStepTimedTETb}{1.79}
\newcommand{\moeStepTimedAOTb}{2.23}
\newcommand{\moeStepTimedDGTc}{1.50}
\newcommand{\moeStepTimedTETc}{1.61}
\newcommand{\moeStepTimedAOTc}{2.18}
\newcommand{\moeStepTimedDGTd}{1.49}
\newcommand{\moeStepTimedTETd}{1.51}
\newcommand{\moeStepTimedAOTd}{2.19}
\newcommand{\moeStepTimedDGTe}{1.42}
\newcommand{\moeStepTimedTETe}{1.43}
\newcommand{\moeStepTimedAOTe}{2.25}
\newcommand{\moeStepTimedDGTf}{1.40}
\newcommand{\moeStepTimedTETf}{1.41}
\newcommand{\moeStepTimedAOTf}{2.38}
\newcommand{\moeStepTimedDGMB}{1.33}
\newcommand{\moeStepTimedTEMB}{1.35}
\newcommand{\moeStepTimedAOMB}{1.68}
\newcommand{\moeStepTimedDGMC}{1.44}
\newcommand{\moeStepTimedTEMC}{1.60}
\newcommand{\moeStepTimedAOMC}{2.12}
\newcommand{\moeStepTimedDGMD}{1.35}
\newcommand{\moeStepTimedTEMD}{1.41}
\newcommand{\moeStepTimedAOMD}{1.72}
\newcommand{\moeStepTimedDGME}{1.34}
\newcommand{\moeStepTimedTEME}{1.37}
\newcommand{\moeStepTimedAOME}{--}
\newcommand{\moeStepTimedDGMF}{1.49}
\newcommand{\moeStepTimedTEMF}{1.34}
\newcommand{\moeStepTimedAOMF}{1.91}
\newcommand{\moeStepTimedDGKA}{1.52}
\newcommand{\moeStepTimedTEKA}{1.76}
\newcommand{\moeStepTimedAOKA}{2.26}
\newcommand{\moeStepTimedDGKB}{1.51}
\newcommand{\moeStepTimedTEKB}{1.61}
\newcommand{\moeStepTimedAOKB}{2.18}
\newcommand{\moeStepTimedBFAtMain}{1.77}
\newcommand{\moeStepTimedBFCells}{1.24 to 1.80}
\newcommand{\moeStepTimedBFTa}{1.24}
\newcommand{\moeStepTimedBFTb}{1.48}
\newcommand{\moeStepTimedBFTc}{1.65}
\newcommand{\moeStepTimedBFTd}{1.77}
\newcommand{\moeStepTimedBFTe}{1.80}
\newcommand{\moeStepTimedBFTf}{1.78}
\newcommand{\moeStepTimedBFMB}{1.61}
\newcommand{\moeStepTimedBFMC}{1.49}
\newcommand{\moeStepTimedBFMD}{1.55}
\newcommand{\moeStepTimedBFME}{1.49}
\newcommand{\moeStepTimedBFMF}{1.74}
\newcommand{\moeStepTimedBFKA}{1.46}
\newcommand{\moeStepTimedBFKB}{1.64}

\section{Evaluation}

\begingroup
\setlength{\emergencystretch}{2em}

\subsection{Experimental Setup}
We evaluate \sys at three levels: individual components,
the complete distributed MoE layer, and end-to-end model
training. Unless otherwise specified, distributed experiments
run on a single eight-GPU node with a switch-based interconnect.
The isolated MXFP8 expert computation experiments use one GPU
of the same type.

\noindent\textbf{Component-level evaluation.}
We evaluate the three designs of \sys independently:

\begin{itemize}
    \item \textbf{Expert-parallel communication.}
    We compare \sys with NCCL All-to-Allv, DeepEP~v2, and
    HybridEP across different Top-$K$ values in terms of
    communication volume, GEMM-ready dispatch latency, and
    combine latency.

    \item \textbf{Router computation.}
    We compare our router implementation with CUDA Core
    FP32, Tensor Core TF32 and BF16, and chained
    BF16$\times$3 computation in terms of latency and
    numerical accuracy. We vary the number of tokens and experts
    for the latency comparison, and evaluate numerical accuracy
    at fixed router dimensions. We also evaluate the effectiveness
    of windowed accumulation and double buffering.

    \item \textbf{MXFP8 expert computation.}
    We compare our MXFP8 expert layer with four baselines:
    Megatron-Core (Transformer Engine), PyTorch (TorchAO),
    DeepGEMM++, and QuACK++.
    The first two are existing MXFP8 expert implementations,
    while the latter two combine their respective GEMM
    kernels with separate operators for the remaining
    expert computations.
    We evaluate computational performance and peak memory
    consumption across different token counts, Top-$K$ values,
    and model configurations. We evaluate numerical accuracy
    at a fixed workload configuration.
\end{itemize}

\noindent\textbf{MoE layer-level evaluation.}
We integrate the three designs into a complete distributed
MoE layer and compare \sys against six baseline
configurations: Megatron-Core with All-to-All, AllGather,
DeepEP v2, and HybridEP, TorchTitan with TorchAO, and
Dist-MoE with the TorchTitan router.
All systems use MXFP8 for routed expert GEMMs.
We evaluate forward and backward latency and peak memory
consumption across token counts, Top-$K$ values, and model
configurations. We evaluate numerical accuracy at a fixed
workload configuration.
The experiments use eight GPUs with $\mathrm{EP}=8$ and $\mathrm{TP}=1$.

\noindent\textbf{End-to-end training evaluation.}
We integrate \sys into Megatron-Core and evaluate
1.05B-token training on FineWeb-Edu at two scales:
from-scratch pretraining of FG-OLMoE on an eight-GPU node
and continued pretraining of Nemotron~3 Super (120B-A12B)
across 64 GPUs on eight eight-GPU nodes.
We compare cumulative training-step time, peak device
memory, and validation loss against BF16 All-to-All and
MXFP8 HybridEP, with additional dispatcher and microbatch
sweeps reported in Appendix~\ref{sec:moe-app-e2e-results}.

\noindent\textbf{Workloads.}
Our main router, expert computation, and distributed
MoE layer configuration uses 512 experts, Top-32 routing,
a hidden dimension of 2,048, and 32,768 input tokens
per GPU. The expert intermediate dimension is 1,280
where applicable.
We additionally evaluate expert dimensions derived from
public MoE models to examine the generality of \sys
across different architectures.

Detailed baseline implementations, workload configurations,
measurement methodologies, and training hyperparameters
are provided in Appendix~\ref{sec:moe-app-setup}.

\subsection{Expert-Parallel Communication}
\label{sec:eval-ep}

Figure~\ref{fig:ep-topk} compares \sys with NCCL All-to-Allv,
DeepEP~v2, and HybridEP across different Top-$K$ values.

\begin{figure}[!t]
  \centering
  \begingroup
\definecolor{epNccl}{HTML}{335D82}
\definecolor{epDeep}{HTML}{7B4F9E}
\definecolor{epHybrid}{HTML}{26815E}
\definecolor{epOurs}{HTML}{AE5325}
\tikzset{
  epplot/.style={
    x=1pt,y=1pt,
    every node/.style={inner sep=0pt,outer sep=0pt,
      font=\sffamily\fontsize{6.8}{8}\selectfont}},
  epnccl/.style={draw=epNccl,line width=.8pt,
    dash pattern=on 2.8pt off 1.5pt},
  epdeep/.style={draw=epDeep,line width=.8pt,
    dash pattern=on 3.2pt off 1.2pt on .8pt off 1.2pt},
  ephybrid/.style={draw=epHybrid,line width=.85pt,
    dash pattern=on 1.3pt off 1.2pt},
  epours/.style={draw=epOurs,line width=.95pt},
  epaxis/.style={draw=black!65,line width=.4pt},
  epgrid/.style={draw=black!18,line width=.3pt},
  eppanel/.style={epplot,every node/.append style={font=\sffamily\fontsize{5.8}{6.8}\selectfont}}}
\captionsetup[subfigure]{font={footnotesize,sf},skip=1pt,
  justification=centering,singlelinecheck=false}

\newcommand{\epaxes}[3]{%
  \path[use as bounding box] (#3,-10) rectangle (59,54);
  \foreach \v in {#1} {%
    \draw[epgrid] (0,{\v/#2*50}) -- (57,{\v/#2*50});
    \node[anchor=east] at (-2.2,{\v/#2*50}) {\v};
  }%
  \draw[epaxis] (0,52) -- (0,0) -- (57,0);
  \foreach \i/\k in {0/2,1/4,2/8,3/16,4/32,5/64} {%
    \node[anchor=north] at ({3.5+10.0*\i},-2.5) {\k};
  }%
}

\begin{tikzpicture}[epplot]
  \draw[epnccl] (0,9.5) -- (13,9.5);
  \draw[epNccl,line width=.75pt] (4.8,7.9) -- (8.2,11.1) (4.8,11.1) -- (8.2,7.9);
  \node[anchor=west] at (16,9.5) {NCCL All-to-Allv};
  \draw[epdeep] (102,9.5) -- (115,9.5);
  \filldraw[fill=white,draw=epDeep,line width=.7pt] (107.2,8.2) rectangle (109.8,10.8);
  \node[anchor=west] at (118,9.5) {DeepEP v2};
  \draw[ephybrid] (0,0) -- (13,0);
  \filldraw[fill=white,draw=epHybrid,line width=.75pt] (6.5,0) circle[radius=1.3pt];
  \node[anchor=west] at (16,0) {HybridEP};
  \draw[epours] (102,0) -- (115,0);
  \fill[epOurs] (108.5,0) circle[radius=1.4pt];
  \node[anchor=west] at (118,0) {\sysname};
\end{tikzpicture}\par\smallskip

\begin{subfigure}[t]{.315\columnwidth}
  \centering
  \begin{tikzpicture}[eppanel]
    \epaxes{0,40,80,120}{120}{-13}
    \begin{scope}[shift={(3.5,0)},x=10.0pt,y={50pt/120}]
      \draw[epnccl] plot[mark=x,mark size=1.3pt,mark options={solid}]
        coordinates {(0,26.22656) (1,46.44434) (2,73.81445) (3,99.18994) (4,110.62842) (5,111.99072)};
      \draw[epours] plot[mark=*,mark size=1.1pt,mark options={fill=epOurs}]
        coordinates {(0,112) (1,112) (2,112) (3,112) (4,112) (5,112)};
    \end{scope}
  \end{tikzpicture}
  \caption{Logical payload\protect\\(MiB/GPU)}
  \label{fig:ep-topk-volume}
\end{subfigure}\hfill%
\begin{subfigure}[t]{.335\columnwidth}
  \centering
  \begin{tikzpicture}[eppanel]
    \epaxes{0,400,800,1200}{1200}{-17}
    \begin{scope}[shift={(3.5,0)},x=10.0pt,y={50pt/1200}]
      \draw[epnccl] plot[mark=x,mark size=1.3pt,mark options={solid}]
        coordinates {(0,795.616) (1,804.448) (2,821.008) (3,835.568) (4,858.128) (5,1130.832)};
      \draw[epdeep] plot[mark=square*,mark size=1.0pt,mark options={solid,fill=white,draw=epDeep,line width=.6pt}]
        coordinates {(0,476.608) (1,488.080) (2,500.640) (3,541.232) (4,588.400)};
      \draw[ephybrid] plot[mark=*,mark size=1.1pt,mark options={solid,fill=white,draw=epHybrid,line width=.65pt}]
        coordinates {(0,323.584) (1,377.904) (2,446.496) (3,516.960) (4,589.824) (5,945.056)};
      \draw[epours] plot[mark=*,mark size=1.1pt,mark options={fill=epOurs}]
        coordinates {(0,508.912) (1,508.912) (2,520.064) (3,524.272) (4,532.448) (5,798.656)};
    \end{scope}
  \end{tikzpicture}
  \caption{GEMM-ready dispatch\protect\\($\mu$s)}
  \label{fig:ep-topk-dispatch}
\end{subfigure}\hfill%
\begin{subfigure}[t]{.32\columnwidth}
  \centering
  \begin{tikzpicture}[eppanel]
    \epaxes{0,200,400,600}{600}{-14}
    \begin{scope}[shift={(3.5,0)},x=10.0pt,y={50pt/600}]
      \draw[epnccl] plot[mark=x,mark size=1.3pt,mark options={solid}]
        coordinates {(0,105.632) (1,146.528) (2,203.712) (3,256.992) (4,275.344) (5,279.552)};
      \draw[epdeep] plot[mark=square*,mark size=1.0pt,mark options={solid,fill=white,draw=epDeep,line width=.6pt}]
        coordinates {(0,96.480) (1,135.520) (2,194.688) (3,239.936) (4,262.544)};
      \draw[ephybrid] plot[mark=*,mark size=1.1pt,mark options={solid,fill=white,draw=epHybrid,line width=.65pt}]
        coordinates {(0,172.976) (1,277.520) (2,420.896) (3,539.680) (4,599.120) (5,605.280)};
      \draw[epours] plot[mark=*,mark size=1.1pt,mark options={fill=epOurs}]
        coordinates {(0,197.824) (1,199.600) (2,195.552) (3,197.376) (4,197.632) (5,196.208)};
    \end{scope}
  \end{tikzpicture}
  \caption{Combine latency\protect\\($\mu$s)}
  \label{fig:ep-topk-combine}
\end{subfigure}\par\smallskip
{\sffamily\fontsize{7}{8}\selectfont Top-$K$\par}
\endgroup
  \caption{Expert-parallel communication across Top-$K$.
  All three sparse baselines deduplicate activations per destination
  GPU and share the lower payload curve in~(\subref{fig:ep-topk-volume}).
  Dispatch measures the complete critical path from local activations
  ready to the first expert GEMM, and combine ends at the reduced
  output. DeepEP~v2 supports $K\leq 32$.}
  \Description{Three line plots across Top-K from 2 to 64 comparing
  NCCL All-to-Allv, DeepEP v2, HybridEP, and \sys in logical
  communication payload, complete GEMM-ready dispatch latency, and
  combine latency.}
  \label{fig:ep-topk}
\end{figure}
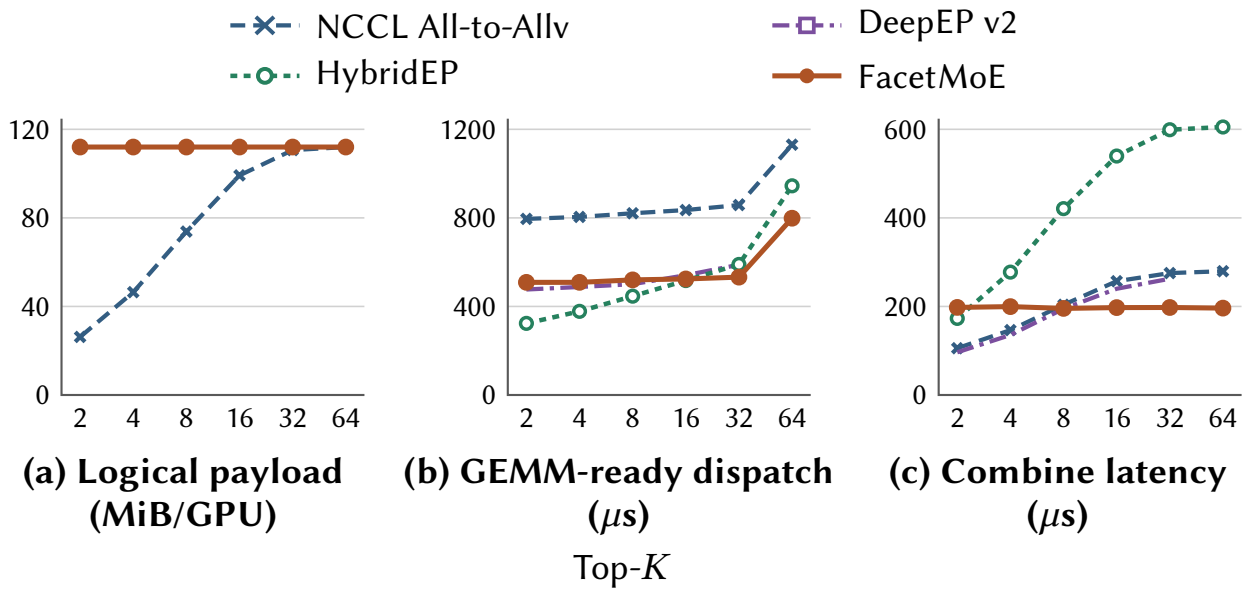

\noindent\textbf{Communication volume.}
As shown in Figure~\ref{fig:ep-topk}(\subref{fig:ep-topk-volume}),
the remote activation payload of destination-deduplicated sparse
dispatch increases from 26.2\,MiB/GPU at $K=2$ to 110.6\,MiB/GPU at
$K=32$, approaching the 112\,MiB/GPU of \sys.
These results confirm our analysis in
\S\ref{sec:communication motivation}: the communication-volume
advantage of sparse dispatch diminishes as more experts are
activated per token.

\noindent\textbf{Dispatch performance.}
Figure~\ref{fig:ep-topk}(\subref{fig:ep-topk-dispatch}) compares
complete GEMM-ready dispatch latency, measured from local
activations ready through router execution, metadata exchange, and
expert-grouping preparation to the start of the first expert GEMM.
At small Top-$K$ ($K\leq 8$), GPU-resident sparse schemes
outperform \sys---taking 324--446\,$\mu$s for HybridEP and
477--501\,$\mu$s for DeepEP~v2 versus 509--520\,$\mu$s for
\sys---while avoiding the host split-synchronization overhead of
NCCL All-to-Allv (796--821\,$\mu$s).
As Top-$K$ grows, however, sparse dispatchers must wait for routing
to complete before transferring nearly dense activation payloads and
constructing routed expert layouts, whereas \sys overlaps
activation AllGather with router computation (\S\ref{sec:design-comm})
and reads rows directly from the dense buffer in grouped expert
GEMMs (\S\ref{sec:design-moe}).
\sys overtakes DeepEP~v2 at $K=16$ (524 vs.\ 541\,$\mu$s) and
outperforms all baselines at $K=32$, taking 532\,$\mu$s compared
with 588\,$\mu$s for DeepEP~v2, 590\,$\mu$s for sync-free HybridEP
(626\,$\mu$s with dynamic token-count readback), and 858\,$\mu$s for
NCCL All-to-Allv.
At $K=64$, where all paths switch from the fused router
post-processing kernel ($K\leq 32$) to the default CUDA Top-$K$
path and DeepEP~v2 is unsupported, \sys reaches 799\,$\mu$s,
outperforming HybridEP (945\,$\mu$s) and NCCL All-to-Allv
(1,131\,$\mu$s) by 15\% and 29\%, respectively.
For isolated activation transport without router execution at
$K=32$, \sys takes 208\,$\mu$s, reducing dispatch transport
latency by 16\%, 30\%, and 39\% compared with NCCL All-to-Allv
(247\,$\mu$s), DeepEP~v2 (296\,$\mu$s), and HybridEP
(341\,$\mu$s), respectively.

\noindent\textbf{Combine performance.}
Figure~\ref{fig:ep-topk}(\subref{fig:ep-topk-combine}) compares
combine latency across Top-$K$.
All three sparse baselines are faster at $K=2$ (96, 106, and
173\,$\mu$s vs.\ 198\,$\mu$s for \sys), but their latencies
grow with Top-$K$ and cross above \sys between $K=2$ and $K=4$
for HybridEP, between $K=4$ and $K=8$ for NCCL All-to-Allv, and
above $K=8$ for DeepEP~v2.
By performing in-network reduction over globally aligned buffers
(\S\ref{sec:design-comm}), \sys keeps combine latency nearly
constant at 196--200\,$\mu$s across all Top-$K$.
At $K=32$, \sys (198\,$\mu$s) reduces combine latency by 25\%,
28\%, and 67\% compared with DeepEP~v2 (263\,$\mu$s), NCCL
All-to-Allv (275\,$\mu$s), and HybridEP (599\,$\mu$s),
respectively.

\subsection{Router Computation}
\label{sec:eval-router}

\subsubsection{Performance Comparison}

\noindent\textbf{Overall performance.}
Table~\ref{tab:router-latency} compares the performance
of the five router implementations at our main
configuration.
\sys reduces the overall router latency from
3.365\,ms to 1.045\,ms, achieving a $3.22\times$ speedup
over CUDA Core FP32.
Although directly using TF32 or BF16 Tensor Core
computation achieves lower latency, both introduce
substantially larger numerical errors, as discussed
in \S\ref{sec:router-accuracy}.
\sys instead exploits Tensor Cores while preserving
the numerical accuracy required by router computation.

\begin{table}[!ht]
\caption{Router latency at the main configuration (in $\mu$s).
The first three columns time each projection independently. The last
column directly times one router forward and backward pass.}
\label{tab:router-latency}
\centering
\small
\setlength{\tabcolsep}{3.6pt}
\begin{tabular}{@{}lrrrr@{}}
\toprule
Method & $Z$ & $dW_{\mathrm r}$ & $dX_{\mathrm{router}}$ & Router \\
\midrule
CUDA Core FP32           & 1,064 & 1,022 & 1,113 & 3,365 \\
TF32 Tensor Core         &   264 &   279 &   158 &   689 \\
BF16 Tensor Core         &    56 &    64 &    65 &   322 \\
Chained BF16$\times$3    &   229 &   400 &   449 & 1,206 \\
Ours ($w=128$)           &   156 &   308 &   449 & 1,045 \\
\bottomrule
\end{tabular}
\end{table}

\noindent\textbf{Performance breakdown.}
Table~\ref{tab:router-latency} further breaks down
the latency of the three router GEMMs.
Compared with CUDA Core FP32, \sys achieves
$6.83\times$, $3.32\times$, and $2.48\times$ speedups
for $Z$, $dW_r$, and $dX_{\mathrm{router}}$,
respectively.
For $Z$ and $dW_r$, our BF16$\times$3 kernels also
outperform the chained cuBLAS implementation,
reducing their latencies from 229 to 156\,$\mu$s and
from 400 to 308\,$\mu$s, respectively.
This is because our kernels integrate operand
decomposition, Tensor Core computation, and
partial-sum merging rather than executing three
separate GEMMs.
For $dX_{\mathrm{router}}$, both implementations
use the same cuBLAS BF16$\times$9 GEMM.
In eager execution, which also includes host-side
kernel launch overhead, \sys achieves a
$2.05\times$ overall speedup over CUDA Core FP32.

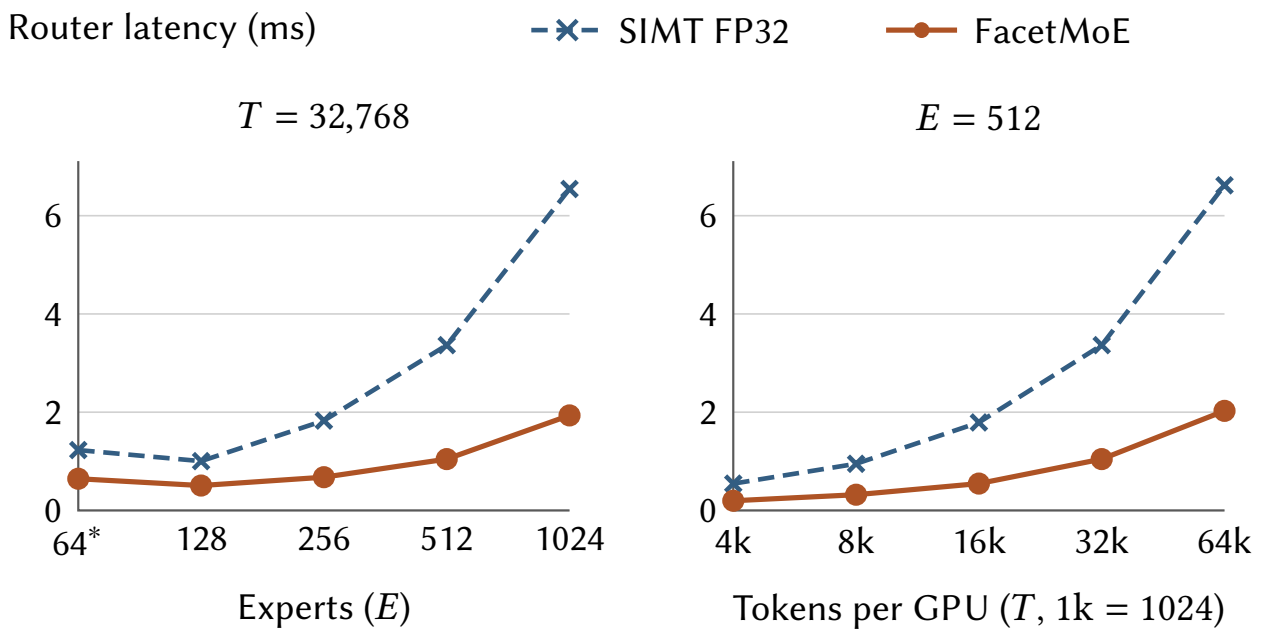
\begin{figure}[!ht]
\centering
\resizebox{\columnwidth}{!}{\begingroup
\definecolor{routerSimt}{HTML}{335D82}
\definecolor{routerOurs}{HTML}{AE5325}
\begin{tikzpicture}[
  x=1pt,y=1pt,
  every node/.style={inner sep=0pt,outer sep=0pt,font=\sffamily\fontsize{7}{8}\selectfont},
  simt/.style={draw=routerSimt,line width=.85pt,dash pattern=on 3pt off 1.6pt},
  ours/.style={draw=routerOurs,line width=.95pt},
  axis/.style={draw=black!65,line width=.4pt},
  grid/.style={draw=black!18,line width=.3pt}]
\node[anchor=west] at (-13,88) {Router latency (ms)};
\draw[simt] (83,88) -- (96,88);
\draw[routerSimt,line width=.8pt] (87.8,86.2) -- (91.4,89.8) (87.8,89.8) -- (91.4,86.2);
\node[anchor=west] at (99,88) {SIMT FP32};
\draw[ours] (148,88) -- (161,88);
\fill[routerOurs] (154.5,88) circle[radius=1.45pt];
\node[anchor=west] at (164,88) {\sysname};

\foreach \offset/\panel in {0/E,120/T} {
  \begin{scope}[shift={(\offset,0)}]
    \foreach \v in {0,2,4,6} {
      \draw[grid] (0,{9*\v}) -- (90,{9*\v});
      \node[anchor=east] at (-3,{9*\v}) {\v};
    }
    \draw[axis] (0,64) -- (0,0) -- (90,0);
    \if E\panel
      \node at (45,72) {$T=32{,}768$};
      \foreach \i/\label in {0/{64$^{*}$},1/128,2/256,3/512,4/1024}
        \node[anchor=north] at ({22.5*\i},-3) {\label};
      \node[anchor=north] at (45,-15) {Experts ($E$)};
      \begin{scope}[x=22.5pt,y=9pt]
        \draw[simt] plot[mark=x,mark size=2pt,mark options={solid}] coordinates
          {(0,1.228960) (1,1.003532) (2,1.828864) (3,3.364885) (4,6.543360)};
        \draw[ours] plot[mark=*,mark size=1.55pt,mark options={fill=routerOurs}] coordinates
          {(0,.645291) (1,.506752) (2,.676699) (3,1.045173) (4,1.934320)};
      \end{scope}
    \else
      \node at (45,72) {$E=512$};
      \foreach \i/\label in {0/4k,1/8k,2/16k,3/32k,4/64k}
        \node[anchor=north] at ({22.5*\i},-3) {\label};
      \node[anchor=north] at (45,-15) {Tokens per GPU ($T$, $1\mathrm{k}=1024$)};
      \begin{scope}[x=22.5pt,y=9pt]
        \draw[simt] plot[mark=x,mark size=2pt,mark options={solid}] coordinates
          {(0,.545488) (1,.949586) (2,1.791141) (3,3.364885) (4,6.618112)};
        \draw[ours] plot[mark=*,mark size=1.55pt,mark options={fill=routerOurs}] coordinates
          {(0,.197112) (1,.320046) (2,.546816) (3,1.045173) (4,2.027008)};
      \end{scope}
    \fi
  \end{scope}
}
\end{tikzpicture}
\endgroup}
\caption{Router forward and backward latency as expert count or
tokens per GPU varies. At $E=64$ (asterisk) we pad the FP32 baseline to 128
experts and include padding and slicing in its time. Both methods
use the production fallback for score processing at this shape.}
\Description{Two line plots compare CUDA Core FP32 and our router.
Our router has lower latency at every expert count and token count tested.}
\label{fig:router-scaling}
\end{figure}

\noindent\textbf{Varying expert counts.}
Figure~\ref{fig:router-scaling} (left) compares router
latency as the number of experts increases from
64 to 1,024 (see \S\ref{sec:router-motivation}).
\sys consistently outperforms CUDA Core FP32
across all evaluated expert counts, achieving a
speedup of $3.38\times$ at $E=1{,}024$.
These results demonstrate the effectiveness of our
router design for fine-grained MoE architectures
with large numbers of experts.

\noindent\textbf{Varying token counts.}
Figure~\ref{fig:router-scaling} (right) evaluates
different token counts from 4,096 to 65,536 while
fixing the number of experts at 512.
\sys consistently reduces router latency across
all evaluated token counts.
Overall, across the nine configurations in
Figure~\ref{fig:router-scaling}, \sys achieves
$1.90$--$3.38\times$ speedups over CUDA Core FP32.

\subsubsection{Numerical Accuracy}
\label{sec:router-accuracy}

We compare the numerical accuracy of different router
implementations against FP64 reference computations.

\begin{table}[!ht]
\caption{Projection error in parts per million (ppm) and expert
selection disagreements at $T=32{,}768$, $d=2{,}048$, $E=512$.
Counts pool 66,060,288 selected slots across eight seeds,
$K\in\{2,4,8,16,32,64\}$, and zero or Gaussian selection bias.}
\label{tab:router-accuracy}
\centering
\small
\setlength{\tabcolsep}{4pt}
\begin{tabular}{@{}lrrr@{}}
\toprule
Method & $Z$ (ppm) & $dW_{\mathrm r}$ (ppm) & Slot mismatches \\
\midrule
CUDA Core FP32        & 0.809 & 0.812 & 79 \\
TF32 Tensor Core      & 207   & 221   & 14,271 \\
BF16 Tensor Core      & 1,660 & 1,660 & 112,456 \\
Chained BF16$\times$3 & 2.10  & 9.11  & 73 \\
Ours ($w=128$)        & 0.142 & 0.312 & 14 \\
\bottomrule
\end{tabular}
\end{table}

\noindent\textbf{Router logits and expert selection.}
As shown in Table~\ref{tab:router-accuracy},
directly using TF32 and BF16 Tensor Core computation
introduces relative errors of 207 and 1,660\,ppm
in the router logits, respectively.
Although BF16 decomposition substantially reduces
operand rounding errors, the chained BF16$\times$3
implementation still exhibits a relative error of
2.10\,ppm due to Tensor Core accumulation.
\sys further reduces this error to 0.142\,ppm,
which is $5.7\times$ lower than that of CUDA Core FP32.

The improved numerical accuracy also translates into
more accurate expert selection.
Across approximately 66 million selected expert slots,
TF32 and BF16 Tensor Core computation result in
14,271 and 112,456 mismatches against the FP64
reference, respectively.
CUDA Core FP32 and chained BF16$\times$3 reduce
these numbers to 79 and 73, while \sys further
reduces the number of mismatches to only 14.
For comparison, rounding the FP64 reference logits
to FP32 before applying the production scoring path
results in 17 mismatches.

\noindent\textbf{Router weight gradient.}
As shown in Table~\ref{tab:router-accuracy},
the chained BF16$\times$3 implementation has a
relative error of 9.11\,ppm for $dW_r$, substantially
higher than the 0.812\,ppm error of CUDA Core FP32.
This demonstrates that decomposing FP32 operands
into BF16 components alone is insufficient to address
the accumulation errors of Tensor Cores, particularly
for long reduction dimensions.
By introducing windowed accumulation, \sys reduces
the relative error to 0.312\,ppm, which is
$2.6\times$ lower than that of CUDA Core FP32.

\noindent\textbf{Router input gradient.}
Unlike the router logits and weight gradient,
$dX_{\mathrm{router}}$ is ultimately stored in BF16.
After BF16 writeback, \sys and CUDA Core FP32
both achieve a relative error of approximately
$1.659\times10^{-3}$.
Their outputs match the BF16-rounded FP64 reference
in 99.990\% and 99.970\% of entries, respectively.
These results support our design choice of directly
using cuBLAS BF16$\times$9 for the router input
gradient without additional windowed accumulation.

\subsubsection{Ablation Study}

We evaluate windowed accumulation and double buffering from \S\ref{sec:design-router}.

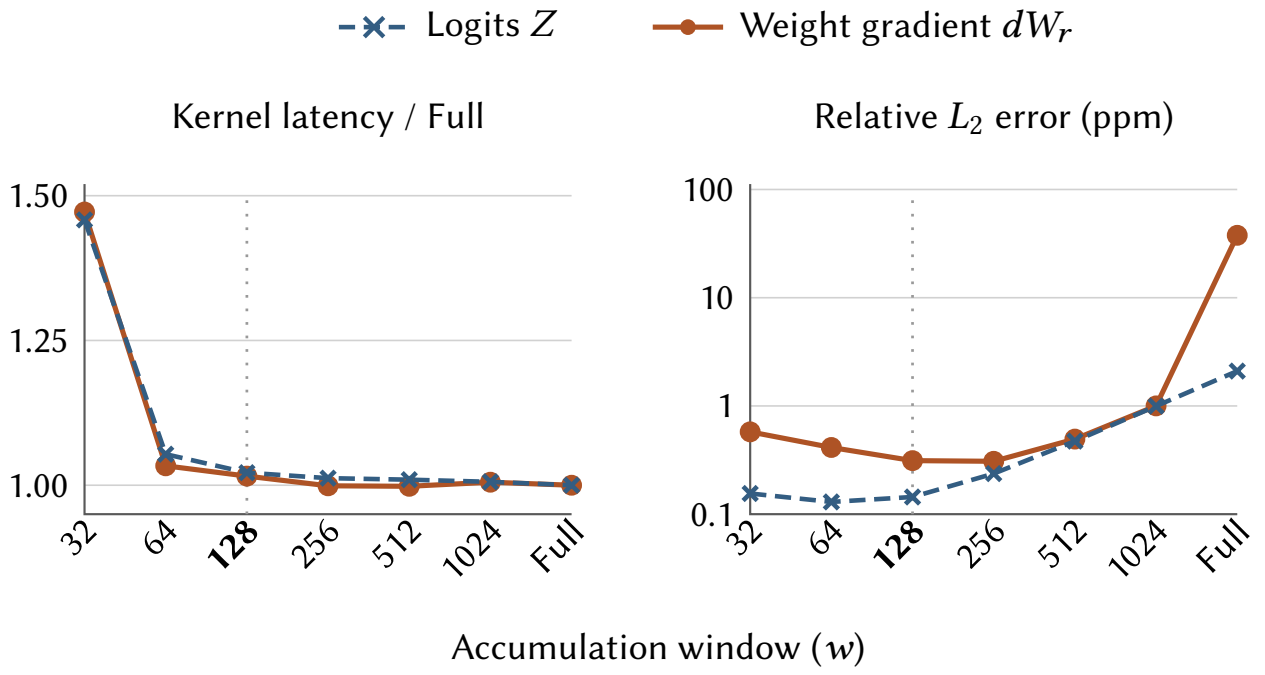
\begin{figure}[!ht]
\centering
\resizebox{\columnwidth}{!}{\begingroup
\definecolor{routerLogits}{HTML}{335D82}
\definecolor{routerGrad}{HTML}{AE5325}
\begin{tikzpicture}[
  x=1pt,y=1pt,
  every node/.style={inner sep=0pt,outer sep=0pt,font=\sffamily\fontsize{7}{8}\selectfont},
  logits/.style={draw=routerLogits,line width=.85pt,dash pattern=on 3pt off 1.6pt},
  gradient/.style={draw=routerGrad,line width=.95pt},
  axis/.style={draw=black!65,line width=.4pt},
  grid/.style={draw=black!18,line width=.3pt}]
\draw[logits] (47,90) -- (60,90);
\draw[routerLogits,line width=.8pt] (51.7,88.2) -- (55.3,91.8) (51.7,91.8) -- (55.3,88.2);
\node[anchor=west] at (63,90) {Logits $Z$};
\draw[gradient] (105,90) -- (118,90);
\fill[routerGrad] (111.5,90) circle[radius=1.45pt];
\node[anchor=west] at (121,90) {Weight gradient $dW_r$};

\def\latencyheight#1{(#1-.95)*107}
\def\errorheight#1{20*(1+ln(#1)/ln(10))}
\foreach \offset/\panel in {0/L,123/R} {
  \begin{scope}[shift={(\offset,0)}]
    \if L\panel
      \node at (45,73) {Kernel latency / Full};
      \let\ycoord\latencyheight
      \foreach \v/\lbl in {1/1.00,1.25/1.25,1.5/1.50}{
        \draw[grid] (0,{\ycoord{\v}}) -- (90,{\ycoord{\v}});
        \node[anchor=east] at (-3,{\ycoord{\v}}) {\lbl};
      }
      \def\logitdata{0/1.4582137,1/1.0535891,2/1.0216479,3/1.0122035,4/1.0095665,5/1.0058789,6/1}
      \def\graddata{0/1.4718258,1/1.0335278,2/1.0157657,3/.9990043,4/.9981537,5/1.0052185,6/1}
    \else
      \node at (45,73) {Relative $L_2$ error (ppm)};
      \let\ycoord\errorheight
      \foreach \v in {0.1,1,10,100}{
        \draw[grid] (0,{\ycoord{\v}}) -- (90,{\ycoord{\v}});
        \node[anchor=east] at (-3,{\ycoord{\v}}) {\v};
      }
      \def\logitdata{0/.1537866,1/.1265610,2/.1420756,3/.2370575,4/.4732591,5/.9966535,6/2.0997972}
      \def\graddata{0/.5763542,1/.4134053,2/.3124410,3/.3080195,4/.4941955,5/1.0012926,6/37.7178414}
    \fi
    \draw[axis] (0,61) -- (0,0) -- (90,0);
    \draw[black!40,dotted,line width=.5pt] (30,0) -- (30,60);
    \foreach \i/\val in \graddata {
      \coordinate (grad\i) at ({15*\i},{\ycoord{\val}});
    }
    \foreach \i/\val in \logitdata {
      \coordinate (logit\i) at ({15*\i},{\ycoord{\val}});
    }
    \draw[gradient] plot[mark=*,mark size=1.45pt,mark options={fill=routerGrad}] coordinates
      {(grad0) (grad1) (grad2) (grad3) (grad4) (grad5) (grad6)};
    \draw[logits] plot[mark=x,mark size=1.85pt,mark options={solid}] coordinates
      {(logit0) (logit1) (logit2) (logit3) (logit4) (logit5) (logit6)};
    \foreach \i/\lbl in {0/32,1/64,2/{\textbf{128}},3/256,4/512,5/1024,6/Full}{
      \node[anchor=east,rotate=45] at ({15*\i+1},-2) {\lbl};
    }
  \end{scope}
}
\node at (106,-25) {Accumulation window ($w$)};
\end{tikzpicture}
\endgroup}
\caption{Window length trades accumulation error against kernel time.
Both GEMMs alternate between two tensor buffer regions.
Kernel time is relative to a full window for the same projection.}
\Description{Two plots show normalized kernel time and relative error.
The shortest window incurs the largest latency overhead, while a full
window produces the largest weight-gradient error.}
\label{fig:router-window}
\end{figure}

\noindent\textbf{Effect of windowed accumulation.}
With full-window accumulation, the signed error
projections of $Z$ and $dW_r$ are $-1.82$ and
$-32.68$ ppm, respectively, indicating more pronounced
accumulation errors for longer reduction dimensions.
With $w=128$, both are reduced in magnitude
to 0.095\,ppm.

Figure~\ref{fig:router-window} further illustrates
the trade-off between numerical accuracy and kernel
latency under different accumulation window sizes.
Compared with full-window accumulation, setting
$w=128$ reduces the relative error from 2.10 to
0.142\,ppm for $Z$, and from 37.72 to 0.312\,ppm
for $dW_r$.
The improvement is particularly pronounced for
$dW_r$, whose reduction dimension is much longer.

However, smaller windows require more frequent
partial-sum readbacks and FP32 merging, increasing
kernel latency.
Although $Z$ achieves its lowest measured error at
$w=64$ and $dW_r$ at $w=256$, we use $w=128$ for
both GEMMs as it provides a favorable trade-off
between numerical accuracy and computational efficiency.

\noindent\textbf{Effect of double buffering.}
Compared with full-window accumulation, windowed
accumulation with a single buffer increases kernel
latency by 19.7\% for $Z$ and 20.7\% for $dW_r$.
Double buffering reduces these overheads to only
2.2\% and 1.6\%, respectively, while producing
bitwise-identical outputs.
Kernel traces confirm that double buffering allows
Tensor Core computation of the next window to overlap
with partial-sum readback from the previous window.

Together, these results demonstrate that windowed
accumulation substantially improves numerical accuracy,
while double buffering enables these improvements
with negligible performance overhead.

\subsection{MXFP8 Expert Computation}
\begin{figure*}[t]
  \centering
  \includegraphics{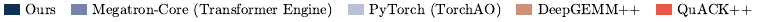}\\[2pt]
  \begin{subfigure}[t]{0.49\textwidth}
    \centering
    \includegraphics[width=\linewidth]{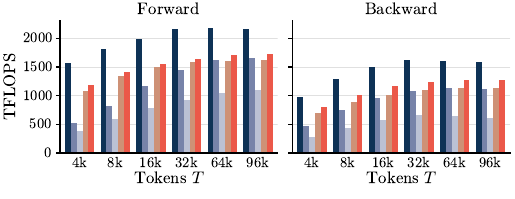}
    \caption{Speed vs.\ tokens}
    \label{fig:moe-speed}
  \end{subfigure}\hfill
  \begin{subfigure}[t]{0.49\textwidth}
    \centering
    \includegraphics[width=\linewidth]{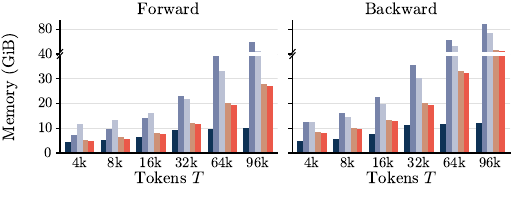}
    \caption{Peak memory vs.\ tokens}
    \label{fig:moe-memory}
  \end{subfigure}

  \vspace{4pt}
  \begin{subfigure}[t]{0.49\textwidth}
    \centering
    \includegraphics[width=\linewidth]{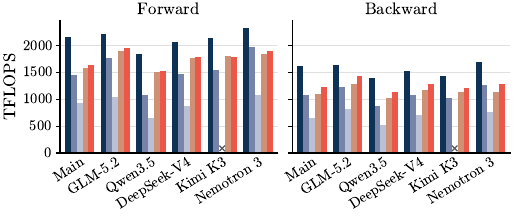}
    \caption{Speed vs.\ expert shape}
    \label{fig:moe-models-speed}
  \end{subfigure}\hfill
  \begin{subfigure}[t]{0.49\textwidth}
    \centering
    \includegraphics[width=\linewidth]{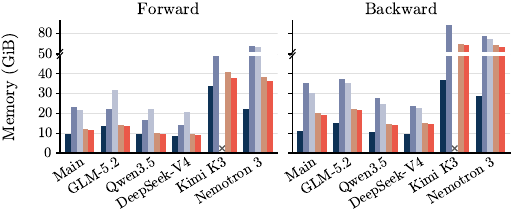}
    \caption{Peak memory vs.\ expert shape}
    \label{fig:moe-models-memory}
  \end{subfigure}
  \caption{Speed and peak memory of the forward and of the backward call.
  Speed is in TFLOPS, $6\,TKdn$ and $12\,TKdn$ over the call's time; the
  memory axes are broken. (a, b)~The main shape at six token counts.
  (c, d)~The main shape and the expert shapes of \moeModCount{} public models
  at \moeTokMain{} tokens (their sizes: Table~\ref{tab:moe-model-configs}).
  PyTorch (TorchAO) supports only online weight quantization, so its calls
  include it and its memory bars include its BF16 weights.}
  \Description{Four pairs of bar charts, each with a panel for the forward
  call beside one for the backward call: TFLOPS per system at six token
  counts; peak memory per system at six token counts; TFLOPS per system at
  six expert shapes; peak memory per system at the six shapes.}
  \label{fig:moe-models}
\end{figure*}

\subsubsection{Performance Comparison}

\noindent\textbf{Overall performance.}
Table~\ref{tab:moe-leads} summarizes the overall
speedups of \sys across different workloads.
For a complete expert-layer training step, including
forward, backward, and weight quantization,
\sys achieves $1.34$--$2.07\times$ speedups over
Transformer Engine, $1.68$--$2.38\times$ over TorchAO,
$1.33$--$1.61\times$ over DeepGEMM++, and
$1.22$--$1.36\times$ over QuACK++.

\begin{table}[!ht]
  \centering
  \caption{Our lead over each system, the system's time divided by ours:
  its range across the cells the system runs; for the whole step also at
  the main shape with \moeTokMain{} tokens. PyTorch (TorchAO) supports only
  online weight quantization, so its calls include it.}
  \label{tab:moe-leads}
  \small
  \setlength{\tabcolsep}{3pt}
  \begin{tabular}{@{}lcccc@{}}
    \toprule
    & \multicolumn{2}{c}{Calls} & \multicolumn{2}{c}{Whole step} \\
    \cmidrule(lr){2-3} \cmidrule(lr){4-5}
    System & forward & backward & range & main \\
    \midrule
    Megatron-Core (TE) & \moeCallsFwdOverTECells & \moeCallsBwdOverTECells & \moeStepTimedTECells & \moeStepTimedTEAtMain \\
    PyTorch (TorchAO) & 1.98 to 4.08 & 1.98 to 3.45 & \moeStepTimedTorchAOCells & \moeStepTimedTorchAOAtMain \\
    DeepGEMM++ & \moeCallsFwdOverDeepGEMMCells & \moeCallsBwdOverDeepGEMMCells & \moeStepTimedDeepGEMMCells & \moeStepTimedDeepGEMMAtMain \\
    QuACK++ & \moeCallsFwdOverQuackCells & \moeCallsBwdOverQuackCells & \moeStepTimedQuackCells & \moeStepTimedQuackAtMain \\
    \bottomrule
  \end{tabular}

\end{table}

\noindent\textbf{Varying token counts.}
Figure~\ref{fig:moe-models}(\subref{fig:moe-speed}) compares forward
and backward throughput across different token counts.
\sys consistently outperforms all baselines,
achieving up to 2,157\,TFLOPS in forward and
1,625\,TFLOPS in backward, with $1.22$--$1.32\times$
speedups over QuACK++.

\noindent\textbf{Varying Top-$K$.}
Table~\ref{tab:moe-topk} (left) compares expert
computation performance across different Top-$K$ values.
As $K$ increases from 8 to 32, the forward throughput
of \sys increases from 1,786 to 2,157\,TFLOPS,
and its backward throughput increases from 1,279
to 1,625\,TFLOPS.
Compared with QuACK++, its speedups increase from
$1.27\times$ to $1.31\times$ in forward and from
$1.28\times$ to $1.32\times$ in backward.
These results are consistent with our design in \S\ref{sec:design-moe}:
as the number of routed token--expert pairs ($TK$)
increases, avoiding redundant operand materialization
and intermediate HBM accesses becomes increasingly
beneficial.

\begin{table*}[!tb]
  \centering
  \caption{The main shape with fewer experts per token at \moeTokMain{}
  tokens, forward / backward. Left: speed in TFLOPS, measured as the bars of
  Figure~\ref{fig:moe-models}(\subref{fig:moe-speed}).
  Right: peaks in GiB, at the main $K$ the bars of
  Figure~\ref{fig:moe-models}(\subref{fig:moe-memory}). PyTorch (TorchAO) supports only online weight
  quantization, so its speed includes it and its peaks include its BF16 weights.}
  \label{tab:moe-topk}
  \small
  \setlength{\tabcolsep}{3.5pt}
  \begin{tabular}[t]{@{}lccc@{}}
    \toprule
    Speed (TFLOPS) & $K = \moeTopkKA$ & $K = \moeTopkKB$ & $K = \moeTopkKC$ \\
    \midrule
    Ours & \moeTopkSpdA & \moeTopkSpdB & \moeTopkSpdC \\
    Megatron-Core (TE) & \moeTopkTEA & \moeTopkTEB & \moeTopkTEC \\
    PyTorch (TorchAO) & 585 / 431 & 767 / 573 & 926 / 657 \\
    DeepGEMM++ & \moeTopkDeepGEMMA & \moeTopkDeepGEMMB & \moeTopkDeepGEMMC \\
    QuACK++ & \moeTopkQuackA & \moeTopkQuackB & \moeTopkQuackC \\
    \bottomrule
  \end{tabular}%
  \qquad
  \begin{tabular}[t]{@{}lccc@{}}
    \toprule
    Peak (GiB) & $K = \moeTopkKA$ & $K = \moeTopkKB$ & $K = \moeTopkKC$ \\
    \midrule
    Ours & \moeTopkMemA & \moeTopkMemB & \moeTopkMemC \\
    Megatron-Core (TE) & 9.72 / 16.31 & 14.16 / 22.76 & \moeMemFwdTE{} / \moeMemBwdTE \\
    PyTorch (TorchAO) & 13.51 / 14.95 & 16.29 / 19.94 & \moeMemFwdTorchAO{} / \moeMemBwdTorchAO \\
    DeepGEMM++ & 6.57 / 10.83 & 8.46 / 13.98 & \moeMemFwdDeepGEMM{} / \moeMemBwdDeepGEMM \\
    QuACK++ & \moeTopkQuackMemA & \moeTopkQuackMemB & \moeMemFwdQuack{} / \moeMemBwdQuack \\
    \bottomrule
  \end{tabular}
\end{table*}

\noindent\textbf{Varying model configurations.}
Figure~\ref{fig:moe-models}(\subref{fig:moe-models-speed}) evaluates expert
configurations derived from five public MoE models,
including conventional MoE and LatentMoE architectures.
Despite variations in expert count, Top-$K$, hidden
dimension, and expert intermediate dimension,
\sys consistently outperforms the fastest
competing MXFP8 implementation by $1.13$--$1.33\times$.

\noindent\textbf{Performance breakdown.}
Figure~\ref{fig:moe-where} breaks down execution
time into GEMM kernels and other operations.
Although our GEMM kernels incorporate additional
operations, including row gathering, activation,
quantization, and activation replay, \sys
substantially reduces the time spent outside GEMM
kernels.
These results demonstrate the benefit of optimizing
the entire expert computation pipeline rather than
GEMM throughput alone.

\begin{figure}[t]
  \centering
  \includegraphics[width=\columnwidth]{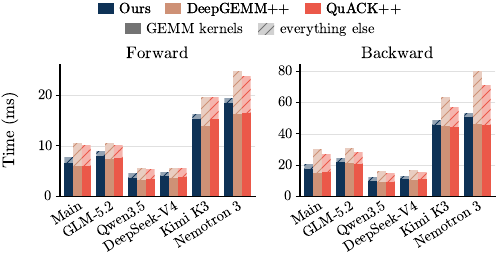}
  \caption{Where the time of a call goes at \moeTokMain{} tokens. Our GEMM
  kernels hold the steps fused into them.}
  \Description{Stacked bars of the time of the forward and of the backward
  call for six expert shapes, split into GEMM kernels and
  everything else, for ours and two compositions.}
  \label{fig:moe-where}
\end{figure}

\subsubsection{Memory Efficiency}

We compare peak allocated GPU memory during the
forward and backward passes.
The measurements exclude weight gradients and, for
implementations with prequantized weights, BF16
master weights.
All evaluated implementations reach their overall
peak memory consumption during backward, where
\sys consistently achieves the lowest peak.

\noindent\textbf{Varying token counts.}
Figure~\ref{fig:moe-models}(\subref{fig:moe-memory}) compares peak
memory consumption across different token counts.
Within a single chunk ($T\leq32{,}768$), \sys
reduces peak memory by 5--18\% in forward and
39--42\% in backward compared with QuACK++.
These savings primarily come from eliminating
intermediate BF16 tensors and redundant FP8 payloads.

Beyond a single chunk, chunked execution further
limits the size of temporary tensors.
As the token count triples from 32,768 to 98,304,
the backward peak memory of \sys increases
by only 9.3\%, from 11.18 to 12.22\,GiB.
Disabling chunking increases the backward peak
to 25.56\,GiB at 98,304 tokens
(Appendix~\ref{sec:moe-app-ablations}).

\noindent\textbf{Varying Top-$K$.}
Table~\ref{tab:moe-topk} (right) compares peak
memory consumption across different Top-$K$ values.
As $K$ increases from 8 to 32, the backward peak
memory of QuACK++ increases from 9.95 to 19.35\,GiB,
whereas that of \sys increases from 6.17 to
11.18\,GiB.
Consequently, the absolute memory savings of \sys
increase from 3.78 to 8.17\,GiB.
This is because the sizes of routed operands and
intermediate activations grow linearly with $TK$.
By avoiding explicit FP8 gathering for feature-reduction
GEMMs, sharing FP8 representations, and eliminating
the materialization of replayed activations,
\sys limits memory growth as more experts
are activated per token.

\noindent\textbf{Varying model configurations.}
Figure~\ref{fig:moe-models}(\subref{fig:moe-models-memory}) demonstrates
that our memory savings generalize across different
model configurations.
Compared with QuACK++, \sys reduces backward
peak memory by 26--52\%.
At two of the five public-model configurations,
its forward peak memory is $1.00$--$1.01\times$
that of QuACK++ (Table~\ref{tab:moe-shapes}).
The memory savings are particularly pronounced
in backward, where fused activation replay eliminates
the materialization of preactivations and shared
FP8 representations avoid duplicate storage of
activation gradients.

\subsubsection{Numerical Accuracy}
\label{sec:eval-mxfp8-accuracy}

Our shared FP8 representations use $32\times32$
scaling blocks instead of the one-dimensional
scaling used by standard MXFP8.
We evaluate the numerical impact of this coarser
scaling granularity against FP32 reference computation.

\begin{table}[!ht]
  \centering
  \caption{Relative $L_1$ error against FP32 at the main shape with \moeTokMain{} tokens, the first of
  \moeSeedsCount{} draws: ours beside \moeAccStdCount{} implementations of standard MXFP8
  (smallest and largest).}
  \label{tab:moe-accuracy-compact}
  \small
  \setlength{\tabcolsep}{4pt}
  \begin{tabular}{lcccc}
    \toprule
    & \multicolumn{2}{c}{Gaussian inputs} & \multicolumn{2}{c}{Stress inputs} \\
    \cmidrule(lr){2-3} \cmidrule(lr){4-5}
    Output & ours & standard & ours & standard \\
    \midrule
    $O$ & \moeAccCGaussOursO & \moeAccCGaussStdO & \moeAccCHardOursO & \moeAccCHardStdO \\
    $dX$ & \moeAccCGaussOursdX & \moeAccCGaussStddX & \moeAccCHardOursdX & \moeAccCHardStddX \\
    $dW_{\mathrm{gate}}$ & \moeAccCGaussOursWg & \moeAccCGaussStdWg & \moeAccCHardOursWg & \moeAccCHardStdWg \\
    $dW_{\mathrm{up}}$ & \moeAccCGaussOursWu & \moeAccCGaussStdWu & \moeAccCHardOursWu & \moeAccCHardStdWu \\
    $dW_2$ & \moeAccCGaussOursWd & \moeAccCGaussStdWd & \moeAccCHardOursWd & \moeAccCHardStdWd \\
    \bottomrule
  \end{tabular}
\end{table}

\noindent\textbf{Gaussian inputs.}
As shown in Table~\ref{tab:moe-accuracy-compact},
\sys achieves essentially the same numerical
accuracy as standard MXFP8, with relative $L_1$
errors ranging from 0.066 to 0.069 across the
five evaluated output and gradient tensors.
Across five random draws, its errors remain within
0.2\% of those of QuACK++.

\noindent\textbf{Stress inputs.}
Under inputs with large magnitude variations and
outliers, four of the five evaluated tensors exhibit
$0.88$--$1.05\times$ the errors of standard MXFP8
(QuACK++), while $dW_{\mathrm{gate}}$ exhibits
$1.21$--$1.35\times$ the error.
The degradation is more pronounced in individual
rows of small magnitude.

\noindent\textbf{Impact of coarser scaling.}
Restoring standard one-dimensional weight scaling
while retaining two-dimensional scaling for $dH_e$
reduces the error of $dW_{\mathrm{gate}}$ to the
level of standard MXFP8.
This indicates that coarser weight scaling is the
primary source of its additional error.

These results demonstrate that shared FP8
representations preserve numerical accuracy on
Gaussian inputs, although coarser scaling can
increase gradient errors under extreme magnitude
variations.
Additional numerical accuracy results are provided
in Appendix~\ref{sec:moe-app-accuracy}.

\subsection{MoE Layer Evaluation}
\label{sec:eval-moe-layer}
We next evaluate the benefits of integrating
routing-decoupled communication, high-precision
router computation, and MXFP8 expert computation
into a complete distributed MoE layer.

\subsubsection{Performance Comparison}
\label{sec:eval-moe-layer-performance}

\noindent\textbf{Overall performance.}
Table~\ref{tab:moe-layer-main}
compares the forward and backward latency of
different distributed MoE implementations at our
main configuration.
\sys achieves $2.49\times$ and $2.09\times$
speedups in forward and backward, respectively,
over Dist-MoE, the fastest baseline.
Overall, \sys reduces the combined forward
and backward latency from 88.80 to 40.04\,ms,
achieving a $2.22\times$ speedup.

\begin{table}[t]
  \centering
  \caption{Full routed MoE layer measurements at 32,768 tokens per GPU
  with activation checkpointing. Memory peaks use the PyTorch allocator.}
  \label{tab:moe-layer-main}
  \small
  \setlength{\tabcolsep}{3pt}
  \begin{tabular}{@{}lrrrr@{}}
    \toprule
    & \multicolumn{2}{c}{Latency (ms)} & \multicolumn{2}{c}{Peak memory (GiB)} \\
    \cmidrule(lr){2-3}\cmidrule(l){4-5}
    System & Fwd & Bwd & Fwd & Bwd \\
    \midrule
    Megatron-Core (A2A) & 54.55 & 162.86 & 34.17 & 45.45 \\
    Megatron-Core (AG) & 42.72 & 137.54 & 27.58 & 38.82 \\
    Megatron-Core (DeepEP v2) & 41.53 & 135.87 & 27.35 & 38.65 \\
    Megatron-Core (HybridEP) & 35.45 & 93.79 & 19.52 & 35.58 \\
    TorchTitan (TorchAO) & 71.94 & 193.32 & 33.06 & 47.84 \\
    Dist-MoE + TorchTitan router & 30.82 & 57.99 & 40.93 & 41.71 \\
    \sys (ours) & \textbf{12.35} & \textbf{27.69} & \textbf{4.51} & \textbf{7.24} \\
    \bottomrule
  \end{tabular}
\end{table}

\begin{figure*}[t]
  \centering
  \includegraphics[width=\textwidth]{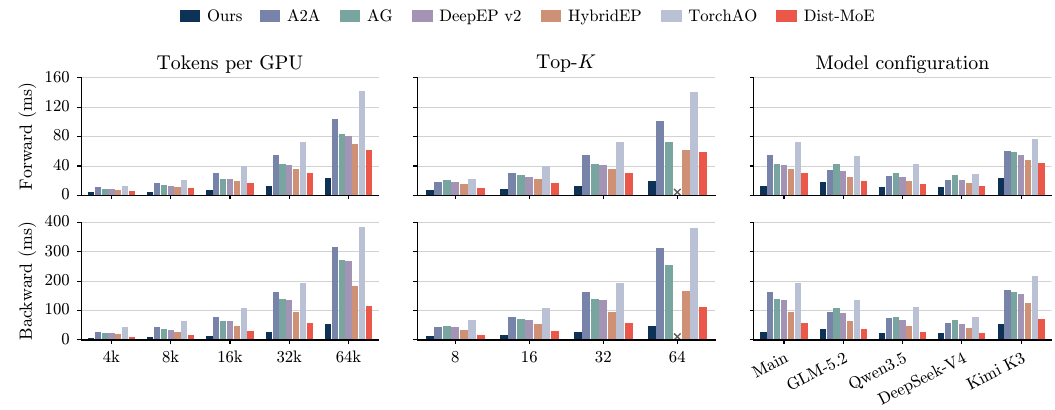}
  \caption{Full routed-layer latency across token counts, Top-$K$ values,
  and model configurations. Forward is shown above backward. The model
  sweep uses 32,768 tokens per GPU, and DeepSeek-V4 denotes the Flash
  shape. The token axis uses $1\mathrm{k}=1024$.
  A cross marks the unsupported DeepEP v2 point at $K=64$.}
  \Description{Grouped bars for seven MXFP8 MoE implementations in a
  two-by-three grid. Columns vary tokens, selected experts per token,
  and model shape. Rows show forward and backward latency.}
  \label{fig:moe-layer-performance}
\end{figure*}

\noindent\textbf{Varying token counts.}
Figure~\ref{fig:moe-layer-performance} (left)
compares different token counts from 4,096
to 65,536 per GPU.
\sys consistently achieves the lowest forward
and backward latency across all evaluated token
counts.
Its combined speedup over Dist-MoE increases from
$1.36\times$ at 4,096 tokens to $2.33\times$
at 65,536 tokens per GPU.

\noindent\textbf{Varying Top-$K$.}
Figure~\ref{fig:moe-layer-performance} (middle)
compares different Top-$K$ values.
The combined speedup of \sys over Dist-MoE
increases from $1.19\times$ at $K=8$ to
$2.50\times$ at $K=64$.
These results demonstrate the increasing benefits
of \sys as more experts are activated per token,
where the advantages of sparse communication diminish
and the overhead of routed operand materialization
increases.
The evaluated DeepEP v2 implementation does not
support $K=64$.

\noindent\textbf{Varying model configurations.}
Figure~\ref{fig:moe-layer-performance} (right)
evaluates expert configurations derived from GLM-5.2,
Qwen3.5-397B-A17B, DeepSeek-V4-Flash, and Kimi K3.
\sys achieves the lowest combined latency
on three of the four evaluated model configurations.
On the DeepSeek-V4-Flash configuration, \sys
and Dist-MoE achieve comparable performance,
with combined latencies of 35.13 and 34.34\,ms,
respectively.

\subsubsection{Memory Efficiency}
\label{sec:eval-moe-layer-memory}

\noindent\textbf{Overall memory consumption.}
Table~\ref{tab:moe-layer-main}
also compares peak memory allocated through
the PyTorch allocator.
At our main configuration, \sys reaches
only 4.51\,GiB in forward and 7.24\,GiB in backward.
Its runtime separately reports 2.61\,GiB of symmetric
communication buffers on rank zero.
These allocator peaks should therefore be
distinguished from device-level peak memory.

\begin{figure*}[t]
  \centering
  \includegraphics[width=\textwidth]{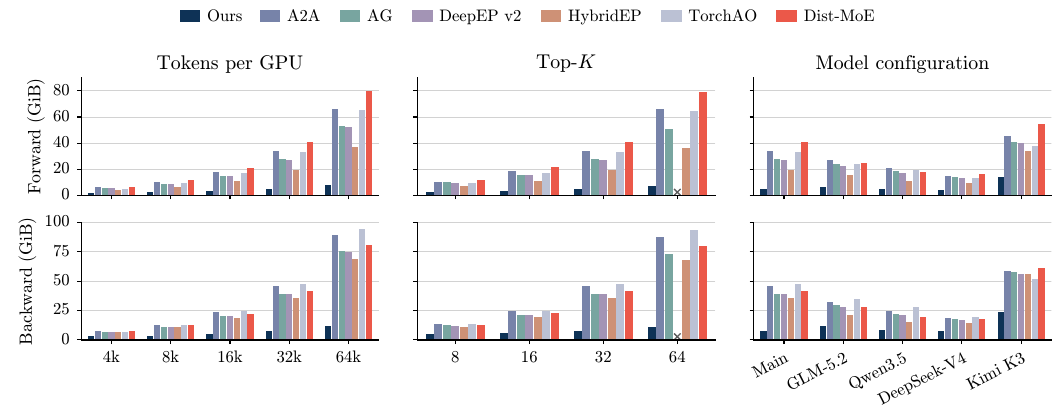}
  \caption{Forward and backward allocator peaks in the sweeps of
  Figure~\ref{fig:moe-layer-performance}. A cross marks the unsupported
  DeepEP v2 point at $K=64$.}
  \Description{Grouped bars for seven MXFP8 MoE implementations.
  Columns vary tokens, Top-K, and model shape. The top row shows
  forward peak allocation and the bottom row shows backward peak allocation.}
  \label{fig:moe-layer-memory}
\end{figure*}

\noindent\textbf{Varying token counts.}
Figure~\ref{fig:moe-layer-memory} (left)
shows that \sys achieves the lowest forward
and backward allocator peaks across all evaluated
token counts.
As the number of tokens per GPU increases from
4,096 to 65,536, its backward peak increases
from 2.99 to 12.10\,GiB.
Across the token sweep, the smallest baseline
backward peaks are $2.20$--$5.67\times$ those of
\sys.

\noindent\textbf{Varying Top-$K$.}
Figure~\ref{fig:moe-layer-memory} (middle)
compares peak memory consumption across different
Top-$K$ values.
As $K$ increases from 8 to 64, the forward peak
of \sys increases from 2.48 to 7.21\,GiB,
while its backward peak increases from 4.68
to 10.63\,GiB.
At $K=64$, the smallest available baseline forward
and backward peaks are $5.03\times$ and
$6.36\times$ those of \sys, respectively.

\noindent\textbf{Varying model configurations.}
Figure~\ref{fig:moe-layer-memory} (right)
shows that \sys achieves the lowest forward
and backward allocator peaks across all four
public-model configurations.
The smallest baseline peaks across these
configurations are $2.39$--$2.50\times$ those of
\sys in forward and $1.80$--$2.22\times$
in backward.

These memory savings are consistent with our designs
that reduce communication buffer sizes, avoid
redundant FP8 representations, and eliminate
intermediate tensor materialization.

\subsubsection{Numerical Accuracy}
\label{sec:eval-moe-layer-accuracy}

\noindent\textbf{Routing accuracy.}
All seven evaluated systems select the same
Top-$K$ expert sets as their respective FP32
references on both Gaussian and stress inputs,
with zero mismatches among 65,536 selections
per system and input distribution.

\begin{table*}[t]
  \centering
  \caption{Relative $L_2$ errors (\%) against FP32 for the routed MoE layer
  output and gradients. Bold indicates the lowest error in each column.}
  \label{tab:moe-layer-accuracy}
  \small
  \setlength{\tabcolsep}{4pt}
  \begin{tabular}{@{}l*{10}{r}@{}}
    \toprule
    & \multicolumn{5}{c}{Gaussian inputs} & \multicolumn{5}{c}{Stress inputs} \\
    \cmidrule(lr){2-6}\cmidrule(l){7-11}
    System & $O$ & $dX$ & $dW_{\mathrm r}$ & $dW_1$ & $dW_2$
           & $O$ & $dX$ & $dW_{\mathrm r}$ & $dW_1$ & $dW_2$ \\
    \midrule
    Megatron-Core (A2A)
      & 6.6320 & 6.7842 & 6.6061 & 6.7554 & 6.6035
      & 6.7171 & 6.9797 & 6.7029 & 7.0154 & 6.6838 \\
    Megatron-Core (AG)
      & 6.6041 & 6.7647 & 6.6061 & 6.7554 & 6.6035
      & 6.6899 & 6.9609 & 6.7029 & 7.0154 & 6.6838 \\
    Megatron-Core (DeepEP v2)
      & 6.6041 & 6.7570 & 6.6061 & 6.7554 & 6.6035
      & 6.6897 & 6.9531 & 6.7029 & 7.0154 & 6.6838 \\
    Megatron-Core (HybridEP)
      & 6.6001 & 6.7532 & 6.6061 & 6.7554 & 6.6035
      & 6.6858 & 6.9493 & 6.7029 & 7.0154 & 6.6838 \\
    TorchTitan (TorchAO)
      & 6.6352 & 6.7840 & 6.6044 & 6.7554 & 6.6046
      & 6.7180 & 6.9868 & 6.6857 & 7.0191 & 6.6819 \\
    Dist-MoE + TorchTitan router
      & \textbf{6.5908} & \textbf{6.7412} & \textbf{6.5959} & \textbf{6.7457} & 6.5943
      & 6.6743 & \textbf{6.9455} & \textbf{6.6727} & \textbf{7.0114} & 6.6728 \\
    \sys (ours)
      & 6.5926 & 6.7608 & 6.5971 & 6.7623 & \textbf{6.5937}
      & \textbf{6.6617} & 6.9677 & 6.6730 & 7.0356 & \textbf{6.6624} \\
    \bottomrule
  \end{tabular}
\end{table*}

\noindent\textbf{Output and gradient accuracy.}
Table~\ref{tab:moe-layer-accuracy}
compares the relative $L_2$ errors of the
MoE layer output $O$, input gradient $dX$,
router weight gradient $dW_r$, and expert
weight gradients $dW_1$ and $dW_2$.
Across systems and tensors, the errors range
from 6.59\% to 6.78\% on Gaussian inputs and
from 6.66\% to 7.04\% on stress inputs.
\sys achieves the lowest error in three
of the ten tensor--input pairs and remains
within 0.025 percentage points of the lowest
error for each pair.

These results show that integrating the three
designs preserves numerical accuracy comparable
to existing MXFP8 distributed MoE implementations
under the evaluated input distributions.

\subsection{End-to-End Training}
\label{sec:eval-end-to-end}

We evaluate whether the improvements of \sys translate into
end-to-end training efficiency without compromising model convergence.
We integrate \sys into Megatron-Core and evaluate two training
workloads on FineWeb-Edu: from-scratch pretraining of FG-OLMoE on
8~GPUs and continued pretraining of Nemotron~3 Super
(120B-A12B)~\cite{nvidia2026nemotron3super} on 64~GPUs.
For each model, we train on 1.05B tokens and compare \sys with
Megatron-Core using BF16 All-to-All and MXFP8 HybridEP.
Detailed training configurations and additional throughput sweeps are
provided in Appendices~\ref{sec:moe-app-e2e-setup}
and~\ref{sec:moe-app-e2e-results}.

\begin{figure*}[t]
  \centering
  \begingroup
\definecolor{convBlue}{HTML}{335D82}
\definecolor{convGreen}{HTML}{26815E}
\definecolor{convOrange}{HTML}{AE5325}
\tikzset{
  e2eplot/.style={x=1pt,y=1pt,
    every node/.style={inner sep=0pt,outer sep=0pt,
      font=\sffamily\fontsize{7.5}{9}\selectfont}},
  convbf/.style={draw=convBlue,line width=.95pt,
    dash pattern=on 2.8pt off 1.6pt},
  convhybrid/.style={draw=convGreen,line width=.95pt,
    dash pattern=on 1.1pt off 1.2pt},
  convours/.style={draw=convOrange,line width=1.0pt},
  e2eaxis/.style={draw=black!70,line width=.4pt},
  e2egrid/.style={draw=black!17,line width=.3pt}}
\captionsetup[subfigure]{font={footnotesize,sf},skip=3pt,
  justification=centering,singlelinecheck=false}

\begin{tikzpicture}[e2eplot]
  \draw[convbf] (0,0) -- (15,0);
  \node[anchor=west] at (19,0) {BF16 All-to-All};
  \draw[convhybrid] (102,0) -- (117,0);
  \node[anchor=west] at (121,0) {MXFP8 HybridEP};
  \draw[convours] (216,0) -- (231,0);
  \node[anchor=west] at (235,0) {\sysname};
\end{tikzpicture}\par\smallskip

\begin{subfigure}[t]{0.48\textwidth}
  \centering
  \begin{tikzpicture}[e2eplot]
    \path[use as bounding box] (-34,-23) rectangle (186,81);
    \foreach \idx/\lbl in {0/3,1/4,2/5,3/6,4/7} {%
      \draw[e2egrid] (0,{19*\idx}) -- (176,{19*\idx});
      \node[anchor=east] at (-3.5,{19*\idx}) {\lbl};
    }%
    \draw[e2eaxis] (0,78) -- (0,0) -- (176,0);
    \foreach \pos/\val in {0.00/0,44.00/0.4,88.00/0.8,132.00/1.2,176.00/1.6} {%
      \draw[e2eaxis] (\pos,0) -- (\pos,-1.8);
      \node[anchor=north] at (\pos,-3.2) {\val};
    }%
    \node[anchor=north] at (88,-13.5) {Training time (h)};
    \node[rotate=90] at (-21,38) {Validation loss};
    \draw[convours] plot coordinates {
      (2.82,72.62) (4.89,53.14) (6.97,38.20) (9.02,28.94) (11.09,22.95)
      (13.15,18.92) (15.20,16.64) (17.25,14.37) (19.30,12.96) (21.36,11.69)
      (23.43,10.81) (25.48,9.42) (27.55,8.64) (29.59,8.13) (31.68,7.35)
      (33.73,6.89) (35.80,6.75) (37.88,5.88) (39.93,5.45) (41.98,5.02)
      (44.02,4.82) (46.05,4.06) (48.09,3.80) (50.12,3.18) (52.16,2.75)
      (54.21,2.88) (56.27,2.72) (58.30,1.87) (60.35,1.77) (62.41,1.85)
      (64.46,1.46) (66.46,1.21) (68.48,0.99) (70.47,1.17) (72.49,1.09)
      (74.51,0.57) (76.54,0.69) (78.58,0.77) (80.61,0.23) (82.63,0.25)
    };
    \draw[convhybrid] plot coordinates {
      (5.23,73.09) (8.14,53.80) (10.95,37.91) (13.71,29.09) (16.50,22.82)
      (19.27,18.84) (22.04,16.59) (24.82,14.27) (27.61,12.90) (30.40,11.62)
      (33.20,10.71) (36.01,9.35) (38.81,8.59) (41.60,8.06) (44.40,7.27)
      (47.17,6.84) (49.96,6.70) (52.74,5.82) (55.53,5.38) (58.30,4.98)
      (61.07,4.78) (63.85,4.02) (66.64,3.78) (69.41,3.17) (72.16,2.72)
      (74.91,2.85) (77.68,2.70) (80.43,1.86) (83.18,1.76) (85.95,1.85)
      (88.70,1.44) (91.45,1.19) (94.23,0.98) (97.02,1.15) (99.84,1.08)
      (102.61,0.56) (105.38,0.69) (108.15,0.75) (110.94,0.22) (113.70,0.24)
    };
    \draw[convbf] plot coordinates {
      (5.37,73.12) (9.44,53.30) (13.42,38.49) (17.40,29.24) (21.39,23.10)
      (25.37,19.09) (29.35,16.85) (33.33,14.50) (37.33,13.10) (41.29,11.78)
      (45.28,10.87) (49.28,9.53) (53.28,8.73) (57.27,8.19) (61.25,7.40)
      (65.21,6.98) (69.21,6.84) (73.19,5.96) (77.15,5.52) (81.11,5.11)
      (85.07,4.90) (89.01,4.14) (92.99,3.88) (96.96,3.28) (100.92,2.85)
      (104.87,2.98) (108.83,2.81) (112.77,1.96) (116.73,1.86) (120.71,1.96)
      (124.67,1.53) (128.63,1.29) (132.59,1.08) (136.53,1.25) (140.49,1.18)
      (144.47,0.67) (148.43,0.78) (152.41,0.85) (156.37,0.33) (160.34,0.35)
    };
  \end{tikzpicture}
  \caption{FG-OLMoE (8 GPUs)}
  \label{fig:eval-e2e-time-fg}
\end{subfigure}\hfill%
\begin{subfigure}[t]{0.48\textwidth}
  \centering
  \begin{tikzpicture}[e2eplot]
    \path[use as bounding box] (-34,-23) rectangle (186,81);
    \foreach \idx/\lbl in {0/1.67,1/1.68,2/1.69,3/1.70,4/1.71} {%
      \draw[e2egrid] (0,{19*\idx}) -- (176,{19*\idx});
      \node[anchor=east] at (-3.5,{19*\idx}) {\lbl};
    }%
    \draw[e2eaxis] (0,78) -- (0,0) -- (176,0);
    \foreach \pos/\val in {0.00/0,44.00/0.6,88.00/1.2,132.00/1.8,176.00/2.4} {%
      \draw[e2eaxis] (\pos,0) -- (\pos,-1.8);
      \node[anchor=north] at (\pos,-3.2) {\val};
    }%
    \node[anchor=north] at (88,-13.5) {Training time (h)};
    \node[rotate=90] at (-27,38) {Cumulative training loss};
    \draw[convours] plot coordinates {
      (2.87,66.75) (5.75,51.66) (8.59,45.38) (11.48,41.72) (14.36,37.39)
      (17.24,36.39) (20.11,35.01) (23.00,32.95) (25.84,31.15) (28.73,30.98)
      (31.58,30.19) (34.44,28.45) (37.31,26.91) (40.13,27.03) (43.01,27.51)
      (45.89,26.51) (48.82,24.95) (51.70,24.59) (54.59,24.53) (57.48,24.48)
      (60.42,24.78) (63.32,24.17) (66.21,23.11) (69.08,22.32) (71.98,22.09)
      (74.85,22.17) (77.82,22.17) (80.74,21.95) (83.62,21.68) (86.51,21.01)
      (89.43,20.05) (92.29,19.94) (95.21,19.48) (98.11,19.21) (101.01,19.15)
      (103.89,19.00) (106.78,19.07) (109.66,18.58) (112.52,18.38) (115.45,18.07)
    };
    \draw[convhybrid] plot coordinates {
      (3.96,66.75) (7.92,51.62) (11.91,45.37) (15.89,41.69) (19.88,37.37)
      (23.82,36.36) (27.82,34.99) (31.83,32.93) (35.85,31.12) (39.83,30.97)
      (43.82,30.19) (47.80,28.46) (51.80,26.92) (55.77,27.03) (59.74,27.51)
      (63.75,26.51) (67.70,24.95) (71.66,24.59) (75.64,24.54) (79.60,24.49)
      (83.59,24.79) (87.60,24.18) (91.59,23.12) (95.59,22.33) (99.61,22.10)
      (103.65,22.19) (107.59,22.19) (111.55,21.97) (115.51,21.70) (119.44,21.02)
      (123.44,20.06) (127.40,19.95) (131.37,19.50) (135.32,19.23) (139.31,19.16)
      (143.29,19.01) (147.25,19.07) (151.20,18.59) (155.20,18.39) (159.15,18.08)
    };
    \draw[convbf] plot coordinates {
      (3.94,65.63) (8.02,50.50) (11.95,44.20) (15.85,40.50) (19.73,36.19)
      (23.60,35.17) (27.47,33.79) (31.32,31.72) (35.18,29.92) (39.06,29.76)
      (42.94,28.98) (46.82,27.24) (50.67,25.70) (54.52,25.81) (58.35,26.28)
      (62.21,25.29) (66.07,23.73) (69.93,23.36) (73.77,23.31) (77.64,23.26)
      (81.51,23.56) (85.38,22.95) (89.25,21.90) (93.12,21.10) (96.99,20.88)
      (100.86,20.95) (104.73,20.96) (108.61,20.73) (112.48,20.47) (116.35,19.79)
      (120.22,18.83) (124.09,18.72) (127.96,18.27) (131.83,18.00) (135.70,17.93)
      (139.57,17.78) (143.44,17.84) (147.32,17.35) (151.19,17.15) (155.06,16.84)
    };
  \end{tikzpicture}
  \caption{Nemotron 3 Super (64 GPUs)}
  \label{fig:eval-e2e-time-nemotron}
\end{subfigure}
\endgroup
  \caption{End-to-end loss trajectories as a function of cumulative
  training-step time over 1.05B tokens on
  (\subref{fig:eval-e2e-time-fg})~FG-OLMoE (8~GPUs, 4,000 steps;
  validation loss) and (\subref{fig:eval-e2e-time-nemotron})~Nemotron~3
  Super (64~GPUs, 1,000 steps; cumulative mean training loss).
  Token-indexed curves are provided in
  Appendix~\ref{sec:moe-app-e2e-results}.}
  \Description{Two side-by-side plots with a shared legend comparing
  BF16 All-to-All, MXFP8 HybridEP, and \sys by cumulative
  training-step time. On FG-OLMoE (8 GPUs), \sys completes training
  in 0.75 hours versus 1.03 and 1.46 hours. On Nemotron 3 Super (64 GPUs),
  \sys completes training in 1.57 hours versus 2.17 and 2.11 hours.}
  \label{fig:eval-e2e-time}
\end{figure*}
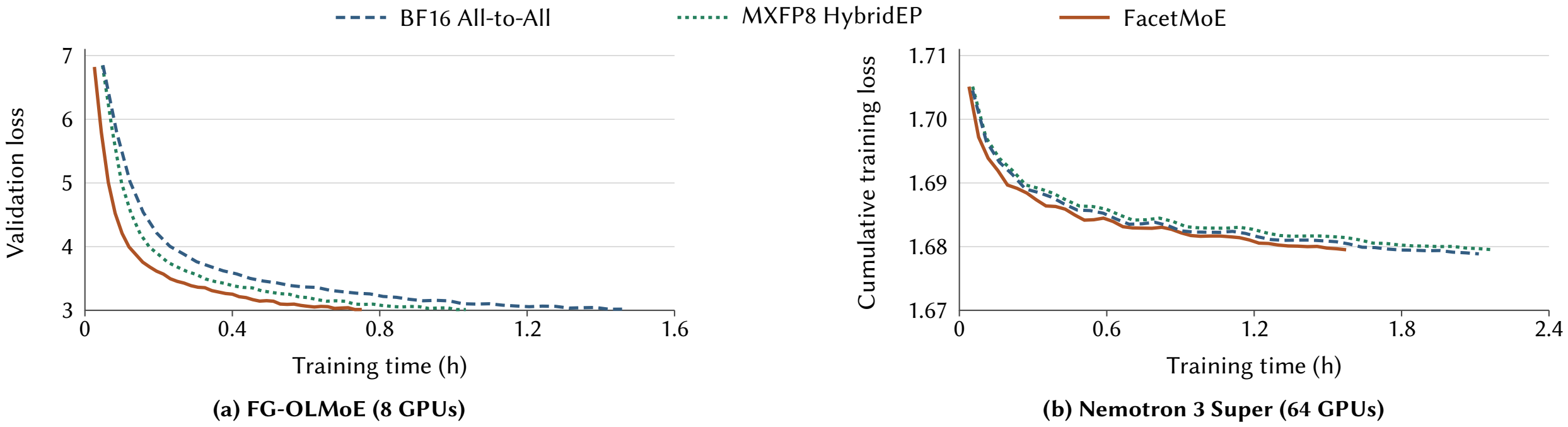

\begin{table}[t]
  \centering
  \caption{End-to-end training over 1.05B tokens on FG-OLMoE (4,000
  steps, 8~GPUs) and Nemotron~3 Super (1,000 steps, 64~GPUs). Training
  time denotes cumulative training-step time, excluding validation,
  checkpointing, and process startup.}
  \label{tab:eval-e2e-main}
  \small
  \setlength{\tabcolsep}{3.0pt}
  \begin{tabular}{@{}llrrr@{}}
    \toprule
    & & Training & Peak mem. & Val. \\
    Model & System & time (h) & (GiB/GPU) & loss \\
    \midrule
    FG-OLMoE & BF16 A2A & 1.46 & 192.8 & 3.0185 \\
    (8 GPUs) & MXFP8 HybridEP & 1.03 & 141.2 & 3.0128 \\
    & \textbf{\sys} & \textbf{0.75} & \textbf{65.6} & 3.0132 \\
    \midrule
    Nemotron 3 & BF16 A2A & 2.11 & 157.9 & 1.6844 \\
    Super & MXFP8 HybridEP & 2.17 & 167.1 & 1.6845 \\
    (64 GPUs) & \textbf{\sys} & \textbf{1.57} & \textbf{131.1} & 1.6845 \\
    \bottomrule
  \end{tabular}
\end{table}

\noindent\textbf{Training efficiency.}
As shown in Table~\ref{tab:eval-e2e-main}, \sys substantially
reduces training time and peak device memory at both scales.
Compared with BF16 All-to-All, \sys completes training $1.94\times$
and $1.34\times$ faster on FG-OLMoE and Nemotron~3 Super, respectively,
while reducing peak device memory by 66\% and 17\%.
Compared with MXFP8 HybridEP, \sys achieves a $1.38\times$ training
speedup on both models and reduces peak device memory by 54\% and 22\%,
respectively.

\noindent\textbf{Training convergence.}
Across both models, \sys achieves comparable validation loss to the
baselines at the same 1.05B-token training budget
(Table~\ref{tab:eval-e2e-main}).
As Figure~\ref{fig:eval-e2e-time} shows, its improved execution
efficiency translates into faster time-to-quality.
In particular, \sys reaches the final validation loss of BF16
All-to-All on FG-OLMoE $2.00\times$ faster (0.73 vs.\ 1.46\,h).
These results demonstrate that the benefits of \sys extend beyond
individual MoE layers to large-scale end-to-end model training.

\par
\endgroup

\section{Conclusion}
\label{sec:conclusion}

We present \sys, an efficient training system for fine-grained
Mixture-of-Experts architectures. \sys introduces
routing-decoupled expert-parallel communication, high-precision
Tensor Core router computation, and IO-efficient MXFP8 expert
computation to address the execution challenges arising from
increasing expert granularity. Our evaluation demonstrates that
\sys substantially improves computational efficiency and
reduces memory consumption across diverse MoE configurations,
while achieving high numerical accuracy.

\bibliographystyle{ACM-Reference-Format}
\bibliography{references}

\appendix

\setcounter{dbltopnumber}{3}
\renewcommand{\dbltopfraction}{0.9}
\renewcommand{\dblfloatpagefraction}{0.9}
\renewcommand{\topfraction}{0.9}
\renewcommand{\floatpagefraction}{0.9}
\renewcommand{\textfraction}{0.08}
\setlength{\emergencystretch}{2em}
\setlength{\dblfloatsep}{8pt}
\setlength{\dbltextfloatsep}{12pt}

\section{Additional Implementation Details}
\label{sec:moe-app}

\subsection{MXFP8 Computation Workflow}
\label{sec:moe-app-workflow}

\begin{figure*}[t]
  \centering
  \input{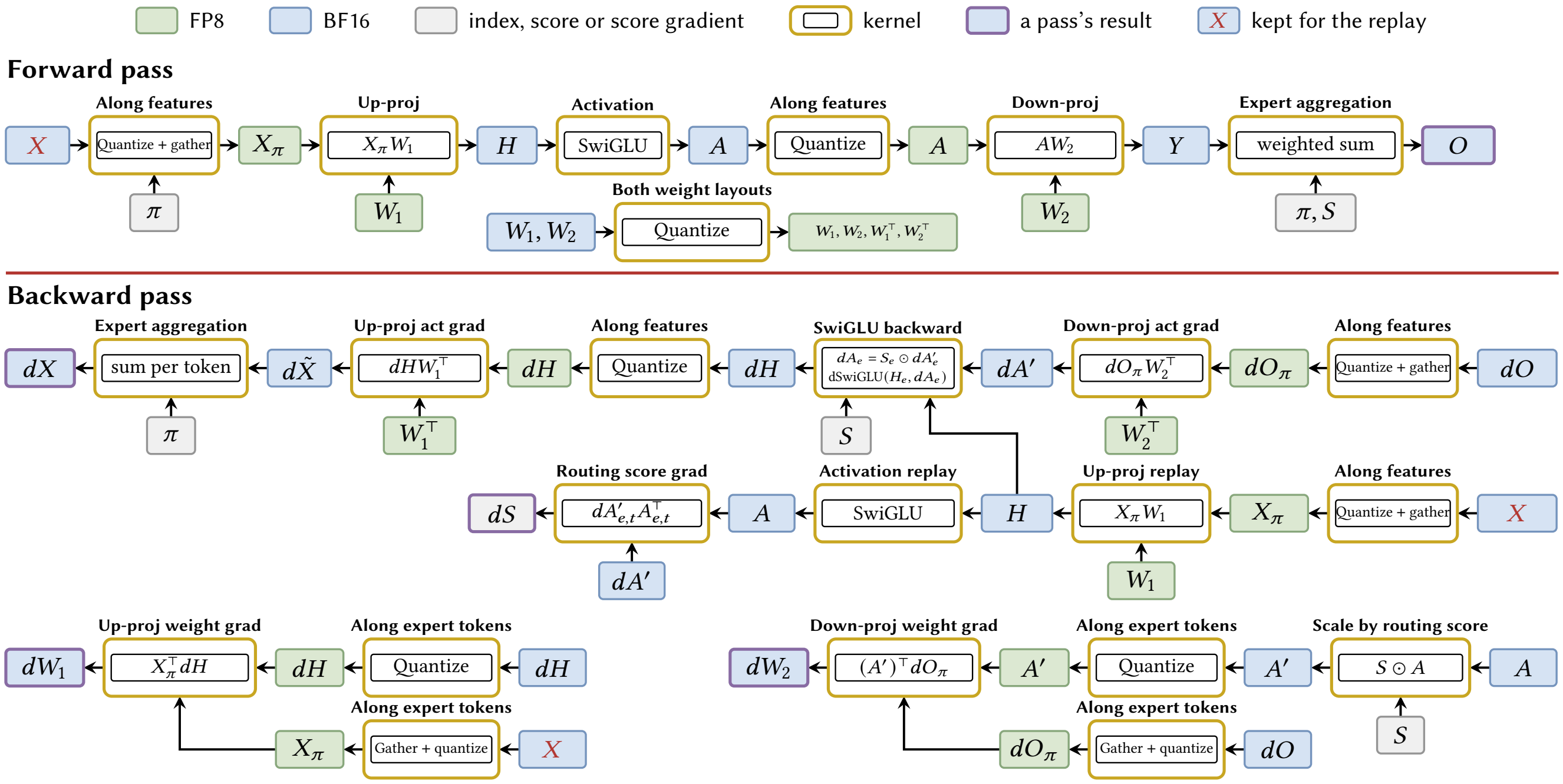}
  \caption{Forward and checkpointed backward passes of the routed experts
    in the unfused MXFP8 pipeline. Repeated tensor labels
    carry values between paths. Each gather and aggregation uses $\pi$.}
  \Description{Expert workflow showing both forward GEMMs, activation and
    weighted aggregation, and the backward replay, activation gradients,
    token-axis weight gradients, input-gradient aggregation and routing
    score gradient. Each GEMM consumes two MXFP8 operands.}
  \label{fig:moe-unfused-full}
\end{figure*}

Figure~\ref{fig:moe-unfused-full} shows the full forward and checkpointed
backward passes of the unfused pipeline from
Section~\ref{sec:moe-background}. Figure~\ref{fig:moe-workflow} shows our
fused pipeline, whose six grouped GEMMs are listed in
Table~\ref{tab:moe-products}. The row-quantizer box in the fused workflow
covers the row quantizer and scale gather in
Algorithm~\ref{alg:fused_mxfp8_forward_colored}.

\begin{table*}[t]
  \centering
  \caption{Operands and outputs of the six grouped GEMMs in our MXFP8
  pipeline. $Q_b(\cdot)$ is an FP8 payload with one scale per block $b$.
  Shapes are shown in brackets, with $P=TK$ denoting the number of routed rows.}
  \label{tab:moe-products}
  \small
  \begin{tabular}{@{}p{0.26\textwidth}p{0.26\textwidth}p{0.135\textwidth}p{0.265\textwidth}@{}}
    \toprule
    Product & Row operand & Second operand & Result \\
    \midrule
    \multicolumn{4}{@{}l}{\emph{Forward pass}} \\
    Up-proj: $A = \mathrm{SwiGLU}(X_{\pi} W_1)$
      & $Q_{1{\times}32}(X)$ [$T{\times}d$], payload rows gathered in the kernel
      & $Q_{32{\times}32}(W_1)$ [$d{\times}2n$]
      & $Q_{1{\times}32}(A)$ [$P{\times}n$], written by the epilogue \\
    Down-proj: $Y = A\, W_2$
      & $Q_{1{\times}32}(A)$ [$P{\times}n$]
      & $Q_{32{\times}32}(W_2)$ [$n{\times}d$]
      & $Y$ in BF16 [$P{\times}d$], summed with $S$ into $O$ \\
    \midrule
    \multicolumn{4}{@{}l}{\emph{Backward pass}} \\
    Down-proj act grad ($dH$ kernel): $dA' = dO_{\pi} W_2^{\top}$, then SwiGLU backward on $H$ with gradient $S\odot dA'$, with the replay $H = X_{\pi} W_1$
      & $Q_{1{\times}32}(dO)$ and, for the replay, $Q_{1{\times}32}(X)$ [both $T{\times}d$], payload rows gathered in the kernel
      & $Q_{32{\times}32}(W_2)$; replay: $Q_{32{\times}32}(W_1)$
      & $Q_{32{\times}32}(dH)$ [$P{\times}2n$], $Q_{32{\times}1}(A')$ [$P{\times}n$], partial sums of $dS$ \\
    Up-proj act grad: $d\tilde{X} = dH\, W_1^{\top}$
      & $Q_{32{\times}32}(dH)$ [$P{\times}2n$]
      & $Q_{32{\times}32}(W_1)$
      & $d\tilde{X}$ in BF16 [$P{\times}d$], summed into $dX$ \\
    Down-proj weight grad: $dW_2 = {A'}^{\top} dO_{\pi}$
      & $Q_{32{\times}1}(dO_{\pi})$ [$P{\times}d$], gathered by the quantizer
      & $Q_{32{\times}1}(A')$ [$P{\times}n$]
      & BF16 [$n{\times}d$], in the gradient buffer \\
    Up-proj weight grad: $dW_1 = X_{\pi}^{\top} dH$
      & $Q_{32{\times}1}(X_{\pi})$ [$P{\times}d$], gathered by the quantizer
      & $Q_{32{\times}32}(dH)$ [$P{\times}2n$]
      & BF16 [$d{\times}2n$], in the gradient buffer \\
    \bottomrule
  \end{tabular}
\end{table*}

\noindent\textbf{Scale gathering.} A packing kernel gathers the scales
of $X$ and $dO$ per expert. The tensor cores consume scales in
128-row tiles where each row's scale bytes are noncontiguous. At the
main shape with \moeTokMain{} tokens, this scale table is about
$1/\moeScaleTableOneIn$ the size of a gathered FP8 payload. The grouped
GEMMs gather FP8 payload rows on load. For the weight gradients, the
along-token quantizers gather and write two FP8 operands with $P$ rows,
each live for one product. SonicMoE gathers those operand rows on the
fly~\cite{guo2025sonicmoe}. Fusing along-token quantization into the
weight-gradient GEMMs would repeat that work for every output tile.
At the pinned configuration, each tile spans 256 output columns,
so the main shape would repeat quantization \moeWgradRepeatUp{} times
for the up projection and \moeWgradRepeatDown{} times for the down projection.

\noindent\textbf{Operations outside GEMMs.} Our layer
launches the routing's grouping (again in the replay), the row quantizer
with the packing of its scales per expert, the along-token quantizer of
each weight-gradient product, the expert aggregation's sum over a
token's experts, and a few small operations, among them the two that
finish $dS$ (the sum
of its partial sums and their reordering into the scores' order); the
weight quantizer runs when a pass begins, and a
small layout kernel lays each weight's scales out for the two directions.

\subsection{Kernel Implementation}
\label{sec:moe-app-method}

\noindent\textbf{Fused replay.} In the $dH$ kernel, a pair of thread
blocks works on 256 rows of one expert and two 128-channel tiles.
When the number of channel tiles is odd, the last work unit holds a
single tile. The fused kernel uses single-buffered accumulators. The
library kernel alternates between two accumulator regions to begin the
next tile's products while the epilogue drains the previous region.
Our tests check that fused and two-kernel replay agree bit for bit.
The 128-channel case uses the two-kernel replay and writes $H$ in BF16.
All evaluated shapes use the fused path.

\noindent\textbf{Chunking.} The expert-parallel layer splits the tokens
into two chunks by default and also supports a fixed chunk size.
With the two-kernel replay, the layer holds each chunk's $H$ until that
chunk's backward computation. The fused $dH$ kernel keeps $H$ on chip,
allowing temporary tensors with one row per routed pair to be scoped
to a single chunk.

\noindent\textbf{Launch configurations.}
\label{sec:moe-tuner}
The GEMM kernels support different tile shapes, cluster sizes, tile
scheduling policies, and row-gather options. The $dH$ kernel uses a
single configuration. All configurations produce bit-identical outputs
in our tests. In the pinned configuration, the down projection and the
up-projection activation gradient can use a narrower tensor-core
instruction for a short final row tile. The launch selects that path
using the expert row counts from an earlier call.

\noindent\textbf{SwiGLU backward.} The two-FMA expression for the
derivative can incur relative error up to
$h^{\mathrm{g}}\cdot 2^{-24}$ at gate preactivation $h^{\mathrm{g}}$.
Both of our $dH$ kernels cap SiLU at \moeCapAt{} within the derivative.
Above the cap, the SiLU slope rounds to one in FP32. At or below the cap,
the computation is bit-identical to the uncapped expression.

\section{Additional Experimental Setup}
\label{sec:moe-app-setup}

\begingroup
\setlength{\emergencystretch}{2em}

\subsection{Baseline Implementations}
\label{sec:moe-app-baselines}

\noindent\textbf{Expert-parallel communication.}
We compare \sys with NCCL All-to-Allv,
DeepEP~v2, and HybridEP.
All three sparse baselines deduplicate tokens
by destination GPU so that each token is
transferred at most once per remote GPU.

For the GEMM-ready dispatch critical path, all
four systems start from GPU-resident local BF16
activations, execute the same trained-mode router
forward pass, and produce expert-ready activations
and routing plans verified against a common
reference across all eight GPUs.
The NCCL All-to-Allv path exchanges routing
metadata via AllGather, deduplicates and packs
tokens by destination GPU, synchronizes send and
receive split counts to pinned host memory, and
overlaps expert-grouping plan construction with
variable-split activation transfer.
DeepEP~v2 uses its node-local \texttt{ElasticBuffer}
in non-expand mode ($K\leq 32$) followed by local
expert-grouping plan construction.
HybridEP uses \texttt{HybridEPBuffer} with dense
\texttt{int16} Top-$K$ routing; we report its
sync-free non-blocking configuration (with known
permuted token capacity) in Figure~\ref{fig:ep-topk}
and also note its dynamic count-readback latency.
\sys launches activation AllGather concurrently
with router computation on a separate CUDA stream
(16 CTAs), exchanges routing metadata via
AllGather, and constructs expert-grouped row
indices directly into the dense activation buffer
without compact extraction or host synchronization.

For isolated activation dispatch, routing decisions
are precomputed before timing.
For combine, each system aggregates local expert
outputs back to the source GPUs' reduced output
tensors, verified against an FP32-accumulated
reference.

\noindent\textbf{Router computation.}
We compare \sys with four baselines:

\begin{itemize}
    \item \textbf{CUDA Core FP32.}
    This baseline performs router GEMMs in FP32
    using CUDA cores.

    \item \textbf{TF32 Tensor Core.}
    This baseline uses TF32 operands for Tensor
    Core computation.

    \item \textbf{BF16 Tensor Core.}
    This baseline uses BF16 operands for Tensor
    Core computation.

    \item \textbf{Chained BF16$\times$3.}
    This baseline computes the router logits $Z$
    and the weight gradient $dW_r$ using three
    separate cuBLAS BF16 GEMMs followed by
    FP32 summation.
    It uses the same cuBLAS BF16$\times$9
    implementation as \sys for the router
    input gradient $dX_{\mathrm{router}}$.
\end{itemize}

\noindent\textbf{MXFP8 expert computation.}
Table~\ref{tab:moe-systems-full}
lists the library releases, entry points,
weight quantization strategies, and tuning
options of the evaluated implementations.

\begin{table*}[t]
  \centering
  \caption{MXFP8 baselines, library releases, entry points, and tuning
  options. The weight-quantization column indicates whether forward and
  backward call timings include weight quantization.}
  \label{tab:moe-systems-full}
  \small
  \begin{tabular}{@{}p{0.15\textwidth}p{0.06\textwidth}p{0.36\textwidth}p{0.12\textwidth}p{0.20\textwidth}@{}}
    \toprule
    System & Release & Entry points & Weights quantized & Tuning \\
    \midrule
    Megatron-Core (Transformer Engine)
      & \moeVersionTE
      & \texttt{GroupedLinear}, \texttt{ScaledSwiGLU} and \texttt{GroupedLinear} of Transformer Engine's PyTorch operations, fused by the library, as Megatron-Core's MoE~\cite{megatroncore} runs them with its op-fuser option; called directly, all experts at once; on this release under the library's switches \texttt{NVTE\_CUTEDSL\_FUSED\_GROUPED\_MLP} and \texttt{NVTE\_GROUPED\_LINEAR\_SINGLE\_PARAM}
      & ahead of the timed calls
      & its two parameter forms, the faster per token count and pass; at \moeTokMin{} tokens in the backward call also one argument of its kernel that our adapter forwards; its whole step at Kimi K3 runs with the allocator option \texttt{expandable\_segments} on both sides \\
    PyTorch (TorchAO)
      & \moeVersionTorchAO
      & \texttt{\_to\_mxfp8\_then\_scaled\_grouped\_mm} of TorchAO's MoE training prototype, two grouped products per expert MLP (gate and up as one product); called directly
      & inside every call
      & \texttt{torch.compile}: none, around the entry or around the whole call, and its modes; the fastest per token count and pass \\
    DeepGEMM++
      & \moeVersionDeepGEMM
      & \texttt{m\_grouped\_fp8\_gemm\_nt\_contiguous}, its \texttt{nn} form and \texttt{k\_grouped\_fp8\_gemm\_tn\_contiguous}
      & ahead of the timed calls
      & the library's options (group alignment, layout, launch), the fastest per token count and pass \\
    QuACK++
      & \moeVersionQuack
      & its public function \texttt{quack.gemm\_interface.gemm} with block-scaled operands and ragged groups; the activation is a kernel between two products
      & ahead of the timed calls
      & its own tuner and its default configuration, the faster per token count and pass \\
    \bottomrule
  \end{tabular}
\end{table*}

Our implementation uses QuACK~\cite{quack} \moeVersionOurs{} and
CuTe DSL \moeVersionOursDsl.
We use Transformer Engine~\cite{transformerengine} \moeVersionTE{} so that
all experts can execute in a single invocation
of its fused path.
The fused path in Transformer Engine \moeVersionTELater{}
supports at most \moeTEGroupMax{} experts per invocation.

TorchAO's~\cite{torchao} weight-gradient kernel requires a
power-of-two expert count, which excludes the
Kimi K3 configuration.

DeepGEMM++ and QuACK++ combine the public GEMM
kernels of DeepGEMM~\cite{deepgemm} and QuACK, respectively,
with separate kernels for the remaining
operations in standard MXFP8 expert computation,
using PyTorch for one gather operation.
QuACK \moeVersionQuack{} does not provide SonicMoE's
fusions for block-scaled ragged operands.

TorchAO quantizes weights within each timed
forward and backward call.
\sys, Transformer Engine, DeepGEMM++,
and QuACK++ quantize weights before each call.
Whole-step timings include weight quantization
for all implementations.

We additionally compare \sys with the
released BF16 expert layer of SonicMoE~\cite{guo2025sonicmoe}
(version \moeBFVersion), using the same driver
and BF16 weights.

\noindent\textbf{Distributed MoE layer.}
Table~\ref{tab:moe-layer-systems}
summarizes the evaluated distributed MoE
implementations and their communication schemes.

\begin{table}[t]
  \centering
  \caption{Systems for the distributed MoE layer comparison. Each uses
  MXFP8 for routed expert GEMMs.}
  \label{tab:moe-layer-systems}
  \small
  \setlength{\tabcolsep}{3pt}
  \begin{tabular}{@{}l>{\raggedright\arraybackslash}p{0.49\columnwidth}@{}}
    \toprule
    System & Communication \\
    \midrule
    Megatron-Core (A2A) & All-to-All \\
    Megatron-Core (AG) & AllGather--ReduceScatter \\
    Megatron-Core (DeepEP v2) & DeepEP v2 \\
    Megatron-Core (HybridEP) & HybridEP \\
    TorchTitan (TorchAO) & Native EP dispatcher \\
    Dist-MoE + TorchTitan router & Fused communication and expert computation \\
    \sys (ours) & Routing-decoupled AllGather--ReduceScatter \\
    \bottomrule
  \end{tabular}
\end{table}

The four Megatron-Core~\cite{megatroncore} variants share the
same router and Transformer Engine expert
implementation and differ in their token
dispatchers.
The TorchAO and Dist-MoE configurations
include the TorchTitan router and its backward
computation.
Dist-MoE receives the Top-$K$ indices and
routing scores from the router~\cite{distmoe}.

Megatron-Core AllGather gathers BF16 inputs
and reduce-scatters FP32 partial outputs with
its FP32 router.
All-to-All, DeepEP v2, HybridEP, TorchAO,
and Dist-MoE use BF16 for dispatched
activations and combined outputs.
Their corresponding backward activation
collectives use the same payload data types.

\sys gathers E4M3 activations with E8M0
scales, combines BF16 outputs, and communicates
BF16 activation gradients and FP32 routing-score
gradients.

\sys uses fixed kernel schedules.
Dist-MoE uses its MXFP8 Mega pipeline on
the node's PyTorch 2.13.0 build.
The evaluated DeepEP v2 build supports
dispatch with $K\leq32$.
At $K=64$, the PyTorch routers use ATen CUDA
Top-$K$ on the evaluated software stack.
For the Kimi K3 configuration, the TorchAO
implementation uses a masked prefix sum in
the MXFP8 quantizer to support 112 local experts.

\subsection{Model and Workload Configurations}
\label{sec:moe-app-models}

\noindent\textbf{Expert-parallel communication.}
The communication comparison is conducted on a single
eight-GPU node with a switch-based interconnect.
We use 512 experts, a hidden dimension of
2,048, and 4,096 tokens per GPU.
We evaluate
$K\in\{2,4,8,16,32,64\}$.
All four communication schemes use BF16 activations
and compute routing from synthetic Gaussian
activations using a shared router instance across
paths (falling back from the fused router
post-processing kernel to ATen CUDA Top-$K$ at
$K=64$, beyond its $K\leq 32$ range), while
logical payload volumes follow uniform Top-$K$
routing.

\noindent\textbf{Router computation.}
Our main router configuration uses
$T=32{,}768$ tokens per GPU,
$d=2{,}048$, $E=512$, and $K=32$.

We evaluate two workload dimensions:

\begin{itemize}
    \item \textbf{Expert count.}
    We vary
    $E\in\{64,128,256,512,1024\}$
    while fixing $T=32{,}768$.

    \item \textbf{Token count.}
    We vary $T$ over 4,096, 8,192, 16,384, 32,768, and 65,536
    while fixing $E=512$.
\end{itemize}

At $E=64$, the CUDA Core FP32 baseline pads
the expert dimension to 128 and includes
padding and slicing in its measured time.
Both implementations use the production
fallback for score processing at this shape.

For the windowed accumulation ablation,
we vary the window size $w$ while keeping
the input, tile shape, and other kernel
configurations unchanged.
A full window spans 2,048 features for $Z$
and 32,768 tokens for $dW_r$.
The double-buffering ablation compares
single-buffered and double-buffered
implementations at $w=128$.

\noindent\textbf{MXFP8 expert computation.}
We evaluate the expert dimensions of
five public MoE models in the same
SwiGLU expert-layer benchmark.
Each configuration specifies the expert
count $E$, the number of selected experts
$K$, the expert input width $d$, and the
expert intermediate width $n$.

Our main configuration uses
$E=512$, $K=32$, $d=2{,}048$, and $n=1{,}280$.

We evaluate token counts $T$ of 4,096, 8,192, 16,384, 32,768,
65,536, and 98,304, and Top-$K$ values $K\in\{8,16,32\}$.
The Top-$K$ sweep and public-model
configurations use 32,768 tokens.

Table~\ref{tab:moe-model-configs}
lists the corresponding model dimensions.
For LatentMoE configurations, including
Kimi K3 and Nemotron 3 Ultra, $d$ denotes
the latent width received by each expert.
These experiments cover the routed
expert computation rather than the
complete model architecture.

\begin{table}[!ht]
  \caption{Expert dimensions used by the MXFP8 benchmark.}
  \label{tab:moe-model-configs}
  \small
  \centering
  \def\moeModelColumns#1, #2, #3, #4\relax{#1 & #2 & #3 & #4}
  \begin{tabular}{@{}lrrrr@{}}
    \toprule
    Configuration & $E$ & $K$ & $d$ & $n$ \\
    \midrule
    Main configuration & \expandafter\moeModelColumns\moeShapeDimsMA\relax \\
    \moeBFShapeMB~\cite{glm52config} & \expandafter\moeModelColumns\moeShapeDimsMB\relax \\
    \moeBFShapeMC~\cite{qwen35config} & \expandafter\moeModelColumns\moeShapeDimsMC\relax \\
    \moeBFShapeMD~\cite{deepseekv4flashconfig} & \expandafter\moeModelColumns\moeShapeDimsMD\relax \\
    \moeBFShapeME~\cite{kimi2026k3} & \expandafter\moeModelColumns\moeShapeDimsME\relax \\
    \moeBFShapeMF~\cite{nvidia2026nemotron3ultra} & \expandafter\moeModelColumns\moeShapeDimsMF\relax \\
    \bottomrule
  \end{tabular}
\end{table}

We uniformly sample $K$ distinct experts
per token using a fixed random seed.
All expert computation experiments use
one GPU with native block-scaled FP8
Tensor Cores.

\noindent\textbf{Distributed MoE layer.}
We evaluate a complete routed MoE layer
on an eight-GPU node using $\mathrm{EP}=8$ and $\mathrm{TP}=1$.
The main configuration uses
$T=32{,}768$ input tokens per GPU,
$E=512$, $K=32$, $d=2{,}048$, and $n=1{,}280$.

We vary the number of tokens per GPU from
4,096 to 65,536 and evaluate
$K\in\{8,16,32,64\}$.

We additionally evaluate routed-expert
dimensions derived from GLM-5.2,
Qwen3.5-397B-A17B, DeepSeek-V4-Flash,
and Kimi K3~\cite{glm52config,qwen35config,deepseekv4flashconfig,kimi2026k3},
using the routed latent width for Kimi K3.
The Top-$K$ and model configuration
sweeps use 32,768 tokens per GPU.

All distributed MoE layer experiments
use activation checkpointing.

\subsection{Measurement Methodology}
\label{sec:moe-app-protocol}

\noindent\textbf{Expert-parallel communication.}
We count logical activation bytes sent to
remote GPUs, with one BF16 activation
payload per token and destination GPU.
For the communication comparison, we
report the median of 48 rounds, taking
the slowest GPU in each round; the
dispatch critical-path benchmark uses
12 warm-up rounds followed by 48
interleaved rounds across modes, keeping
required device-to-host split synchronization
within the measured interval.

\noindent\textbf{Router computation.}
We measure the latency of complete router
forward and backward passes using
GPU-resident inputs, including expert
selection and score normalization.
The timings include operand decomposition,
layout conversions, and partial-sum merging
wherever required.

We use CUDA events with a prefilled GPU
queue and report the median of 15 rounds,
taking the slowest of the eight GPUs
in each round.
We additionally report eager execution
latency, which includes host-side
kernel launch overhead.

For the performance breakdown, each of
the three router GEMMs is timed independently.
The complete router forward and backward
pass is measured directly.

\noindent\textbf{MXFP8 expert computation.}
We time calls using GPU events in
0.5-second bursts following 0.5 seconds
of idle time, with free-running GPU clocks.
Throughput is the mean of two processes,
each taking the median of three bursts.

For forward and backward expert computation,
we calculate throughput using nominal
FLOP counts of $6TKdn$ and $12TKdn$,
respectively.
Activation replay time is included in
backward latency.
Whole-step latency includes forward,
backward, and weight quantization.
The execution-time breakdown in Figure~\ref{fig:moe-where} uses a
separate run with the same timing procedure.

Each baseline runs alongside our implementation.
For Transformer Engine, we additionally
run a standalone job and use the faster
measured result.
For each configuration and pass, we
use the fastest measured baseline option.

For our implementation, QuACK's tuner
proposes a kernel configuration.
Repeated timing bursts must confirm a
speedup over the pinned configuration.
We alternate between the two configurations
and report the faster result.

\noindent\textbf{Activation checkpointing.}
All expert computation comparisons use
activation checkpointing.
Transformer Engine, TorchAO, and SonicMoE BF16
recompute both forward GEMMs during replay,
while DeepGEMM++, QuACK++, and \sys
recompute only the up projection.

In the additional comparison against
SonicMoE BF16, \sys uses 32,768-token
chunks, whereas SonicMoE processes the
entire batch in one call.

\noindent\textbf{Peak memory for expert computation.}
We report peak allocated GPU memory
separately for forward and backward.
Memory measurements use each system's
default configuration, except that
DeepGEMM++ uses its timed configuration.
Weight gradients are excluded from
the measurement.

For implementations that read BF16 weights,
such as TorchAO and SonicMoE BF16, the measurement
includes BF16 weights.
For implementations that prequantize weights,
the measurement includes the FP8 weight
representations and excludes the BF16
master weights.
This models sharded training in which
each rank quantizes its local weight shard
before gathering FP8 payloads and scales.

\noindent\textbf{Distributed MoE layer latency.}
Each forward and backward pass starts
from GPU-resident inputs.
Forward includes router computation,
token dispatch, expert computation, and
output combination.
Backward includes activation recomputation
and the computation of input and
parameter gradients.

We include expert weight quantization
required during either pass, while
excluding optimizer updates and FSDP
parameter collectives from the layer
measurement.

We report the median of 15 latency samples
following five warm-up iterations,
using the slowest rank in each sample.
Combined forward and backward latency
is calculated by adding their respective
median latencies.

\noindent\textbf{Peak memory for the distributed MoE layer.}
We measure peak GPU memory allocated
through the PyTorch allocator during
each pass and report the median of
per-sample maxima across ranks.
Symmetric communication buffers reported
separately by the runtime are identified
separately from allocator peaks.

These measurements characterize layer-level
allocator memory rather than total device
memory.
Device-level peak memory is measured
separately in the end-to-end training
experiments.

\subsection{Numerical Accuracy Settings}

\noindent\textbf{Router computation.}
We use the main router dimensions ($T=32{,}768$, $d=2{,}048$,
$E=512$). We generate synthetic Gaussian activations
and logit gradients with unit standard
deviation, and router weights with
a standard deviation of 0.02.
Activations are stored in BF16, while
router weights and logit gradients
are stored in FP32.

To obtain the reference results, we promote
the same stored inputs to FP64 and
compute the corresponding GEMMs using
native FP64 cuBLAS implementations.
We measure the relative $L_2$ error:
\begin{equation}
    \epsilon_{L_2}
    =
    \frac{\|\widehat{y}-y\|_2}{\|y\|_2},
\end{equation}
where $y$ is the reference result and
$\widehat{y}$ is the computed result.
We report the median over eight random seeds.

To evaluate expert selection accuracy,
we compare the experts selected by the
production scoring path against those
selected using FP64 logits, sigmoid
computation, and selection bias.
For each token, we count selected experts
that are absent from the reference set.

We aggregate the results across eight
random seeds,
$K\in\{2,4,8,16,32,64\}$,
and both zero and Gaussian selection
biases, covering a total of 66,060,288
selected expert slots.

For the windowed accumulation ablation,
we additionally measure the signed
error projection:
\begin{equation}
    \epsilon_{\mathrm{proj}}
    =
    \frac{\langle\widehat{y}-y,y\rangle}
    {\|y\|_2^2}.
\end{equation}

This metric characterizes the systematic
contraction or expansion of the computed
result relative to the reference.

\noindent\textbf{MXFP8 expert computation.}
Each numerical comparison uses identical
input bytes across systems and compares
the resulting outputs and gradients
against FP32 reference computation.

We measure relative $L_1$ errors:
\begin{equation}
    \epsilon_{L_1}
    =
    \frac{\|\widehat{y}-y\|_1}{\|y\|_1},
\end{equation}
for the expert layer output $O$,
input gradient $dX$, and weight gradients
$dW_{\mathrm{gate}}$, $dW_{\mathrm{up}}$,
and $dW_2$.

We evaluate two input distributions:

\begin{itemize}
    \item \textbf{Gaussian inputs.}
    Inputs and weights are sampled
    from Gaussian distributions.

    \item \textbf{Stress inputs.}
    We multiply every row of the inputs
    and weights by a log-normal factor
    $\exp(2z)$, where $z\sim\mathcal{N}(0,1)$,
    and multiply four entries per row
    by 1,024.
\end{itemize}

Under the stress distribution, the
32 rows sharing a scaling block differ
by 12 binades in the median.

The main numerical accuracy comparison
uses 32,768 tokens and the main expert
configuration.
The corresponding table in the main text
reports the first of five random draws,
with the minimum and maximum errors of
the four standard MXFP8 baselines.
We additionally compare \sys and
QuACK++ across all five draws.

\noindent\textbf{Distributed MoE layer.}
We use 256 tokens per GPU and the main
distributed MoE layer dimensions.
We evaluate both Gaussian and stress inputs.

For stress inputs, we multiply every
64th Gaussian channel by 16 and its
adjacent channel by 0.01.

For each implementation, the corresponding
FP32 reference disables TF32 and uses
that implementation's weights.
We compare Top-$K$ expert selection
against this reference, and measure the
relative $L_2$ errors of the output $O$,
input gradient $dX$, router weight gradient
$dW_r$, and expert weight gradients
$dW_1$ and $dW_2$.

\subsection{End-to-End Training Configurations}
\label{sec:moe-app-e2e-setup}

\noindent\textbf{Model architecture.}
We train FG-OLMoE, a fine-grained variant
of OLMoE-1B-7B~\cite{muennighoff2025olmoe}, from scratch on a subset
of FineWeb-Edu~\cite{penedo2024fineweb} using Megatron-Core~\cite{megatroncore}.

FG-OLMoE consists of 16 layers, each
with 256 routed experts of intermediate
dimension 256 and Top-32 routing.
Relative to the original OLMoE model,
this configuration preserves both
the total and activated expert MLP
parameter counts.

\noindent\textbf{Training configurations.}
All systems use the same initial weights
and data order.
Training is conducted on an eight-GPU node with a switch-based
interconnect using $\mathrm{EP}=8$,
a sequence length of 4,096, a global batch size of 64,
and a main microbatch size of 8 (32,768 tokens per GPU,
matching the main distributed MoE layer configuration).
To characterize sensitivity to per-call batch size, we
additionally sweep $\mathrm{MBS}\in\{1,2,4,8\}$ (4,096 to
32,768 tokens per GPU) on the same node at fixed
$\mathrm{GBS}=64$.

All systems use distributed AdamW,
activation checkpointing for self-attention,
Megatron-Core's manual Python garbage-collection
control (\texttt{-{}-manual-gc}) to prevent asynchronous
host GC stalls during timed steps, and a shared
routing configuration with FP32 logits,
softmax before Top-$K$, and the same
load-balancing and router $z$-loss
objectives.

\begin{sloppypar}
The baselines use Megatron-Core with
BF16 All-to-All or MXFP8 expert
computation with All-to-All,
AllGather--\allowbreak{}ReduceScatter, or HybridEP under
selective expert-activation checkpointing
(\texttt{moe\_act}).
For MXFP8 HybridEP, the fastest baseline, we
also evaluate full MoE-layer recomputation
(\texttt{moe}) to match the full-layer
checkpointing granularity of
Section~\ref{sec:eval-moe-layer} and \sys.
\sys integrates its router, expert-parallel communication,
and MXFP8 expert implementations with fused backward
activation replay into the same training stack.
\end{sloppypar}

\noindent\textbf{Training throughput.}
For each system, we conduct three
independent training runs.
We discard the first 20 optimizer
steps as warm-up and measure
steps 21--120.

All runs use the same expandable-segment
CUDA allocator setting.
For each optimizer step, we take the
largest synchronized step time across
all ranks, including forward and
backward passes, communication,
weight quantization, optimizer updates,
and any stalls.

We compute training throughput as
\begin{equation}
    \mathrm{Throughput}
    =
    \frac{N_{\mathrm{tokens}}}
    {P\sum_{i=21}^{120}t_i},
\end{equation}
where $N_{\mathrm{tokens}}$ is the
total number of training tokens
processed across all GPUs during
the measured steps, $P$ is the
number of GPUs, and $t_i$ is the
largest synchronized step time
across ranks at step $i$.

We report the mean and population
standard deviation across the three runs.

\noindent\textbf{Peak device memory.}
Unlike the isolated expert and
distributed MoE layer experiments,
we measure peak GPU memory at
the device level.

For each run, we obtain the larger
of the NVML peak sampled every 20\,ms
and the PyTorch reserved peak plus
persistent allocations outside
its allocator.
We report the maximum across ranks
and repetitions.

\noindent\textbf{Training convergence.}
We compare BF16 All-to-All,
MXFP8 HybridEP, and \sys over
4,000 optimizer steps (1.05B tokens),
with one run per system.
All three systems passed 100-step
stability and checkpoint-resume checks.

Each run uses 200 learning-rate
warm-up steps followed by cosine
decay from $3\times10^{-4}$ to
$3\times10^{-5}$.
Every 100 optimizer steps, all
systems evaluate the same 1,024
validation sequences for that
step using BF16 experts.

We report validation loss as a
function of the number of consumed
training tokens and cumulative
training-step time.
The former measures convergence
behavior independently of execution
speed, while the latter measures
the time required to reach a given
validation loss.

Cumulative training-step time
excludes validation, checkpointing,
and process startup.
All three 4,000-step runs execute
continuously from step~0 to step~4,000
at $\mathrm{MBS}=8$ on the same
eight-GPU node used for the throughput
evaluation, with SHA-256 optimizer-state
digest verification at every checkpoint.

\noindent\textbf{Multi-node 120B LatentMoE training.}
For the 64-GPU evaluation in
Section~\ref{sec:eval-end-to-end}, all systems
start from the official pretrained
Nemotron~3 Super (120B-A12B) BF16
checkpoint~\cite{nvidia2026nemotron3super}
(124.1B serialized elements across 88 hybrid
Mamba-2, grouped-query attention, and LatentMoE
layers plus depth-2 repeated multi-token
prediction) and continue pretraining on
FineWeb-Edu for 1,000 optimizer steps
(1.05B tokens) across 64 GPUs on eight
eight-GPU nodes.
We partition the model using pipeline parallelism
$\mathrm{PP}=2$ (a balanced $46\mid42$ layer split,
placing the repeated multi-token prediction
module and output head on stage~1), intra-node
expert parallelism $\mathrm{EP}=8$ (64 local
experts per GPU), and data parallelism
$\mathrm{DP}=32$ at $\mathrm{MBS}=1$ and
$\mathrm{GBS}=256$ (eight 4,096-token
microbatches per 1F1B pipeline step, satisfying
$N_{\mathrm{mb}}=4\times\mathrm{PP}$).

Each LatentMoE layer uses FP32 sigmoid Top-22
routing with dynamic expert-load bias correction
and sequence-level load-balancing auxiliary loss,
projects 4,096-dimensional activations to a
1,024-dimensional latent space, applies 512
non-gated squared-ReLU routed experts
($1{,}024\to2{,}688\to1{,}024$), projects back to
4,096 dimensions, and adds a full-width BF16
squared-ReLU shared expert
($4{,}096\to5{,}376\to4{,}096$).
In all MXFP8 configurations, MXFP8 (E4M3 with
$1\times32$ E8M0 block scales) is applied solely
to the routed-expert projections, while Mamba-2,
attention, latent projections, shared experts,
embeddings, norms, and output heads execute in
BF16; all validation passes execute routed experts
in BF16.
Training uses distributed AdamW with overlapped
gradient reduction and parameter gathering,
50 learning-rate warm-up steps followed by cosine
decay from $10^{-5}$ to $10^{-6}$, and manual
garbage-collection control (\texttt{-{}-manual-gc}).
Every checkpoint boundary verifies bit-exact
64-rank SHA-256 digests across model weights,
routing biases, and sharded optimizer states.
Steady-state throughput and matched-hardware
cumulative step time are computed over clean
post-warmup steps on the primary 64-GPU cluster
(excluding one-off cold kernel-compilation steps).
\par
\endgroup

\section{Additional Experimental Results}
\label{sec:moe-app-results}

\subsection{Detailed Performance and Memory Results}
\label{sec:moe-app-performance}

Table~\ref{tab:moe-step} provides the whole-step speedup for each MXFP8
comparison. Table~\ref{tab:moe-shapes} gives the forward and backward
call speedups and peak-memory ratios for each configuration at
\moeTokMain{} tokens.

\begin{table*}[!t]
  \centering
  \caption{Whole-step speedup of our layer over each MXFP8 baseline
  (baseline time divided by ours). A dash marks an unsupported
  configuration (Appendix~\ref{sec:moe-app-baselines}). Public-model
  shapes and smaller $K$ use \moeTokMain{} tokens.}
  \label{tab:moe-step}
  \small
  \begin{tabular}{@{}lcccc@{}}
    \toprule
    Cell & Megatron-Core (TE) & PyTorch (TorchAO) & DeepGEMM++ & QuACK++ \\
    \midrule
    \moeTokTa{} tokens & \moeStepTimedTETa & \moeStepTimedAOTa & \moeStepTimedDGTa & \moeStepAllTa \\
    \moeTokTb{} tokens & \moeStepTimedTETb & \moeStepTimedAOTb & \moeStepTimedDGTb & \moeStepAllTb \\
    \moeTokTc{} tokens & \moeStepTimedTETc & \moeStepTimedAOTc & \moeStepTimedDGTc & \moeStepAllTc \\
    \moeTokTd{} tokens & \moeStepTimedTETd & \moeStepTimedAOTd & \moeStepTimedDGTd & \moeStepAllTd \\
    \moeTokTe{} tokens & \moeStepTimedTETe & \moeStepTimedAOTe & \moeStepTimedDGTe & \moeStepAllTe \\
    \moeTokTf{} tokens & \moeStepTimedTETf & \moeStepTimedAOTf & \moeStepTimedDGTf & \moeStepAllTf \\
    \midrule
    \moeBFShapeMB & \moeStepTimedTEMB & \moeStepTimedAOMB & \moeStepTimedDGMB & \moeStepAllMB \\
    \moeBFShapeMC & \moeStepTimedTEMC & \moeStepTimedAOMC & \moeStepTimedDGMC & \moeStepAllMC \\
    \moeBFShapeMD & \moeStepTimedTEMD & \moeStepTimedAOMD & \moeStepTimedDGMD & \moeStepAllMD \\
    \moeBFShapeME & \moeStepTimedTEME & \moeStepTimedAOME & \moeStepTimedDGME & \moeStepAllME \\
    \moeBFShapeMF & \moeStepTimedTEMF & \moeStepTimedAOMF & \moeStepTimedDGMF & \moeStepAllMF \\
    \midrule
    $K = \moeTopkKA$ & \moeStepTimedTEKA & \moeStepTimedAOKA & \moeStepTimedDGKA & \moeStepAllKA \\
    $K = \moeTopkKB$ & \moeStepTimedTEKB & \moeStepTimedAOKB & \moeStepTimedDGKB & \moeStepAllKB \\
    \bottomrule
  \end{tabular}
\end{table*}

\begin{table*}[!t]
  \centering
  \caption{Forward / backward results at \moeTokMain{} tokens for the
  configurations in Table~\ref{tab:moe-model-configs} and the smaller $K$
  variants. Call speedup is baseline time divided by ours. Peak memory
  is our peak divided by the baseline's peak. A dash marks an unmeasured
  peak. Table~\ref{tab:moe-step} gives whole-step timings.}
  \label{tab:moe-shapes}
  \small
  \setlength{\tabcolsep}{4pt}
  \begin{tabular}{@{}lccccc@{}}
    \toprule
    & \multicolumn{3}{c}{Call speedup} & \multicolumn{2}{c}{Peak memory ratio} \\
    \cmidrule(lr){2-4} \cmidrule(lr){5-6}
     & Megatron- &  &  & Megatron- &  \\
    Configuration & Core (TE) & DeepGEMM++ & QuACK++ & Core (TE) & QuACK++ \\
    \midrule
    Main shape & \moeCellSpdTEMA & \moeCellSpdDeepGEMMMA & \moeCellSpdQuackMA & \moeCellMemTEMA & \moeCellMemQuackMA \\
    \moeBFShapeMB & \moeCellSpdTEMB & \moeCellSpdDeepGEMMMB & \moeCellSpdQuackMB & \moeCellMemTEMB & \moeCellMemQuackMB \\
    \moeBFShapeMC & \moeCellSpdTEMC & \moeCellSpdDeepGEMMMC & \moeCellSpdQuackMC & \moeCellMemTEMC & \moeCellMemQuackMC \\
    \moeBFShapeMD & \moeCellSpdTEMD & \moeCellSpdDeepGEMMMD & \moeCellSpdQuackMD & \moeCellMemTEMD & \moeCellMemQuackMD \\
    \moeBFShapeME & \moeCellSpdTEME & \moeCellSpdDeepGEMMME & \moeCellSpdQuackME & \moeCellMemTEME & \moeCellMemQuackME \\
    \moeBFShapeMF & \moeCellSpdTEMF & \moeCellSpdDeepGEMMMF & \moeCellSpdQuackMF & \moeCellMemTEMF & \moeCellMemQuackMF \\
    \midrule
    Main shape, $K = \moeTopkKA$ & \moeCellSpdTEKA & \moeCellSpdDeepGEMMKA & \moeCellSpdQuackKA & \moeCellMemTEKA & \moeCellMemQuackKA \\
    Main shape, $K = \moeTopkKB$ & \moeCellSpdTEKB & \moeCellSpdDeepGEMMKB & \moeCellSpdQuackKB & \moeCellMemTEKB & \moeCellMemQuackKB \\
    \bottomrule
  \end{tabular}
\end{table*}

\subsection{Comparison with BF16}
\label{sec:moe-app-bf16}

Our whole-step speedup over SonicMoE BF16 is
\moeStepTimedBFCells{}$\times$ (Table~\ref{tab:moe-bf}). Our layer uses
\moeBFWithin{} of the BF16 peak memory within one chunk and
\moeBFBeyond{} when multiple chunks are used. Against the FP32
reference in Table~\ref{tab:moe-accuracy-compact}, SonicMoE BF16 has
relative $L_1$ errors of \moeAccBfGauss{} on Gaussian inputs and
\moeAccBfHard{} on stress inputs. The largest stress-input errors occur
in $dX$ and $dW_{\mathrm{gate}}$.

\begin{table*}[!tbp]
  \centering
  \caption{Comparison with SonicMoE BF16. Memory is forward / backward
  in GiB. The BF16 peak sums weights and other memory. Speedup is BF16
  step time divided by MXFP8 step time. Public-model shapes and smaller
  $K$ use \moeTokMain{} tokens. Smaller $K$ has timing only.\moeStepBFPartialClause}
  \label{tab:moe-bf}
  \small
  \setlength{\tabcolsep}{4pt}
  \begin{tabular}{@{}lrccccc@{}}
    \toprule
    & \multicolumn{2}{c}{BF16 layer} & \multicolumn{2}{c}{Ours} & Peak ratio & Whole-step \\
    \cmidrule(lr){2-3} \cmidrule(lr){4-5}
    Configuration & weights & other & weight payloads & peak & ours / BF16 & speedup \\
    \midrule
    \moeTokTa{} tokens & \moeBFWeightsTa & \moeBFRestTa & \moeBFOursCopiesTa & \moeBFOursMemTa & \moeBFRatioTa & \moeStepTimedBFTa \\
    \moeTokTb{} tokens & \moeBFWeightsTb & \moeBFRestTb & \moeBFOursCopiesTb & \moeBFOursMemTb & \moeBFRatioTb & \moeStepTimedBFTb \\
    \moeTokTc{} tokens & \moeBFWeightsTc & \moeBFRestTc & \moeBFOursCopiesTc & \moeBFOursMemTc & \moeBFRatioTc & \moeStepTimedBFTc \\
    \moeTokTd{} tokens & \moeBFWeightsTd & \moeBFRestTd & \moeBFOursCopiesTd & \moeBFOursMemTd & \moeBFRatioTd & \moeStepTimedBFTd \\
    \moeTokTe{} tokens & \moeBFWeightsTe & \moeBFRestTe & \moeBFOursCopiesTe & \moeBFOursMemTe & \moeBFRatioTe & \moeStepTimedBFTe \\
    \moeTokTf{} tokens & \moeBFWeightsTf & \moeBFRestTf & \moeBFOursCopiesTf & \moeBFOursMemTf & \moeBFRatioTf & \moeStepTimedBFTf \\
    \midrule
    \moeBFShapeMB & \moeBFWeightsMB & \moeBFRestMB & \moeBFOursCopiesMB & \moeBFOursMemMB & \moeBFRatioMB & \moeStepTimedBFMB \\
    \moeBFShapeMC & \moeBFWeightsMC & \moeBFRestMC & \moeBFOursCopiesMC & \moeBFOursMemMC & \moeBFRatioMC & \moeStepTimedBFMC \\
    \moeBFShapeMD & \moeBFWeightsMD & \moeBFRestMD & \moeBFOursCopiesMD & \moeBFOursMemMD & \moeBFRatioMD & \moeStepTimedBFMD \\
    \moeBFShapeME & \moeBFWeightsME & \moeBFRestME & \moeBFOursCopiesME & \moeBFOursMemME & \moeBFRatioME & \moeStepTimedBFME \\
    \moeBFShapeMF & \moeBFWeightsMF & \moeBFRestMF & \moeBFOursCopiesMF & \moeBFOursMemMF & \moeBFRatioMF & \moeStepTimedBFMF \\
    \midrule
    Main shape, $K = \moeTopkKA$ & -- & -- & -- & -- & -- & \moeStepTimedBFKA \\
    Main shape, $K = \moeTopkKB$ & -- & -- & -- & -- & -- & \moeStepTimedBFKB \\
    \bottomrule
  \end{tabular}
\end{table*}

\subsection{Additional Ablation Studies}
\label{sec:moe-app-ablations}

\noindent\textbf{Chunking.} Disabling chunking gives forward / backward
peaks of \moeOneChunkMemTe\,GiB at \moeTokTe{} tokens and
\moeOneChunkMemTf\,GiB at \moeTokMax{} tokens. These peaks are
\moeOneChunkExtra\,GiB higher than with chunking.

\noindent\textbf{Fused activation replay.} Relative to the two kernels
in the prior deployed stack, the fused kernel takes \moeFusedTime{} of
their time across the main shape's \moeTierCount{} token counts and
\moeFusedModKernel{} across the public-model shapes
(Table~\ref{tab:moe-fused}). For the peak-memory comparison within our
layer, fusion removes the stored $P\times 2n$ preactivation $H$, which
uses \moeHGiB\,GiB per chunk at the main shape. At \moeTokMax{} tokens,
the backward peak falls from \moeTwoPeakMax{} to \moeFusedPeakMax\,GiB
and shifts from the replay to expert aggregation. At
\moeFusedLevelShapes{}, expert aggregation sets the peak in both
variants, so fusion leaves the peak unchanged.

\noindent\textbf{Kernel tuning.} The tuned-to-pinned time ratio spans
\moeTunedRange{} across configurations and passes. The throughput
figures use the faster choice for each case and pass.

\begin{table*}[!tbp]
  \centering
  \caption{Fused replay ablation. \textbf{Peak} is whole-backward memory
  with our fused $dH$ kernel or our two-kernel replay. \textbf{Time ratio}
  compares the fused kernel with the replay GEMM and first backward
  kernel from the prior deployed stack, in the same loop and job.
  Public-model shapes use \moeTokMain{} tokens.}
  \label{tab:moe-fused}
  \small
  \setlength{\tabcolsep}{4pt}
  \begin{tabular}[t]{lrrr}
    \toprule
    & \multicolumn{2}{c}{Peak (GiB)} & \\
    \cmidrule(lr){2-3}
    Cell & $dH$ kernel & two-kernel replay & Time ratio \\
    \midrule
    \moeTokTa{} tokens & \moeFusedPeakTa & \moeTwoPeakTa & \moeFusedTimeTa \\
    \moeTokTb{} tokens & \moeFusedPeakTb & \moeTwoPeakTb & \moeFusedTimeTb \\
    \moeTokTc{} tokens & \moeFusedPeakTc & \moeTwoPeakTc & \moeFusedTimeTc \\
    \moeTokTd{} tokens & \moeFusedPeakTd & \moeTwoPeakTd & \moeFusedTimeTd \\
    \moeTokTe{} tokens & \moeFusedPeakTe & \moeTwoPeakTe & \moeFusedTimeTe \\
    \moeTokTf{} tokens & \moeFusedPeakTf & \moeTwoPeakTf & \moeFusedTimeTf \\
    \bottomrule
  \end{tabular}
  \qquad
  \begin{tabular}[t]{lrrr}
    \toprule
    & \multicolumn{2}{c}{Peak (GiB)} & \\
    \cmidrule(lr){2-3}
    Cell & $dH$ kernel & two-kernel replay & Time ratio \\
    \midrule
    \moeBFShapeMB & \moeFusedPeakMB & \moeTwoPeakMB & \moeFusedTimeMB \\
    \moeBFShapeMC & \moeFusedPeakMC & \moeTwoPeakMC & \moeFusedTimeMC \\
    \moeBFShapeMD & \moeFusedPeakMD & \moeTwoPeakMD & \moeFusedTimeMD \\
    \moeBFShapeME & \moeFusedPeakME & \moeTwoPeakME & \moeFusedTimeME \\
    \moeBFShapeMF & \moeFusedPeakMF & \moeTwoPeakMF & \moeFusedTimeMF \\
    \bottomrule
  \end{tabular}
\end{table*}

\subsection{Additional Numerical Accuracy Results}
\label{sec:moe-app-accuracy}

Table~\ref{tab:moe-accuracy-compact} compares our layer with the
\moeAccStdCount{} MXFP8 baselines listed in Table~\ref{tab:moe-systems-full}.

\noindent\textbf{Variation across draws.} Across \moeSeedsCount{}
Gaussian draws, our errors are within \moeSeedsGaussWithin\,\% of
\moeTheQuack{}'s. On stress inputs, $dW_{\mathrm{gate}}$ has a larger
whole-tensor error in every draw, averaging \moeSeedsWgOurs{} versus
\moeSeedsWgStd. The gap is more pronounced in small-magnitude rows of $dW_1$.
At the 99th percentile, row errors are \moeSeedsWgTopOurs{} versus
\moeSeedsWgTopStd{} for $dW_{\mathrm{gate}}$ and \moeSeedsWuTopOurs{}
versus \moeSeedsWuTopStd{} for $dW_{\mathrm{up}}$. The corresponding
ratios across draws are \moeSeedsWgTopOver{} and \moeSeedsWuTopOver{}.
For $dX$, the 99th-percentile per-token error ratio is \moeSeedsDxTopOver.

\noindent\textbf{One-dimensional weight scaling.}
Weights affect $dW_1=X_{\pi}^{\top}dH$ through $dH$. The backward
pass uses $W_1$ to replay $H$ and $W_2$ to compute $dA'$. Standard MXFP8 weight scaling
brings $dW_{\mathrm{gate}}$ to \moeTheQuack{}'s error in each draw,
with whole-tensor error \moeWkWgWhole{} and 99th-percentile row error
\moeWkWgTop. At the same percentile, row errors for $dW_{\mathrm{up}}$
are \moeWkWuTopOver{} times \moeTheQuack{}'s and per-token errors for
$dX$ are \moeWkDxTopOver{} times. We attribute the remaining difference
to the $32\times32$ blocks of $dH$.

\noindent\textbf{SwiGLU derivative cap.} In a separate stress-input draw,
the maximum gate preactivation across configurations ranged from
$\moeGateMaxLow$ to $\moeGateMaxHigh$. With the cap, the relative $L_1$
error of $dW_{\mathrm{gate}}$ was \moeAccOursWgAll{} across
\moeAccOursCells{} configurations. The error of $dX$ was
\moeAccOursDxElse{} except at \moeAccOursDrawTokens{} tokens, where
the cap lowered it from \moeAccOursDrawDxBefore{} to \moeAccOursDrawDx.

\subsection{Additional End-to-End Training Results}
\label{sec:moe-app-e2e-results}

\begin{figure*}[t]
  \centering
  \begingroup
\definecolor{convBlue}{HTML}{335D82}
\definecolor{convGreen}{HTML}{26815E}
\definecolor{convOrange}{HTML}{AE5325}
\tikzset{
  e2etokplot/.style={x=1pt,y=1pt,
    every node/.style={inner sep=0pt,outer sep=0pt,
      font=\sffamily\fontsize{7.5}{9}\selectfont}},
  convbf/.style={draw=convBlue,line width=.95pt,
    dash pattern=on 2.8pt off 1.6pt},
  convhybrid/.style={draw=convGreen,line width=.95pt,
    dash pattern=on 1.1pt off 1.2pt},
  convours/.style={draw=convOrange,line width=1.0pt},
  e2eaxis/.style={draw=black!70,line width=.4pt},
  e2egrid/.style={draw=black!17,line width=.3pt}}
\captionsetup[subfigure]{font={footnotesize,sf},skip=3pt,
  justification=centering,singlelinecheck=false}

\begin{tikzpicture}[e2etokplot]
  \draw[convbf] (0,0) -- (15,0);
  \node[anchor=west] at (19,0) {BF16 All-to-All};
  \draw[convhybrid] (102,0) -- (117,0);
  \node[anchor=west] at (121,0) {MXFP8 HybridEP};
  \draw[convours] (216,0) -- (231,0);
  \node[anchor=west] at (235,0) {\sysname};
\end{tikzpicture}\par\smallskip

\begin{subfigure}[t]{0.48\textwidth}
  \centering
  \begin{tikzpicture}[e2etokplot]
    \path[use as bounding box] (-34,-23) rectangle (186,81);
    \foreach \idx/\lbl in {0/3,1/4,2/5,3/6,4/7} {%
      \draw[e2egrid] (0,{19*\idx}) -- (176,{19*\idx});
      \node[anchor=east] at (-3.5,{19*\idx}) {\lbl};
    }%
    \draw[e2eaxis] (0,78) -- (0,0) -- (176,0);
    \foreach \pos/\val in {0.00/0,40.00/250,80.00/500,120.00/750,160.00/1{,}000} {%
      \draw[e2eaxis] (\pos,0) -- (\pos,-1.8);
      \node[anchor=north] at (\pos,-3.2) {\val};
    }%
    \node[anchor=north] at (88,-13.5) {Training tokens (M)};
    \node[rotate=90] at (-21,38) {Validation loss};
    \draw[convours] plot coordinates {
      (4.20,72.62) (8.40,53.14) (12.58,38.20) (16.78,28.94) (20.97,22.95)
      (25.17,18.92) (29.35,16.64) (33.55,14.37) (37.75,12.96) (41.95,11.69)
      (46.15,10.81) (50.32,9.42) (54.52,8.64) (58.72,8.13) (62.92,7.35)
      (67.10,6.89) (71.30,6.75) (75.50,5.88) (79.69,5.45) (83.89,5.02)
      (88.07,4.82) (92.27,4.06) (96.47,3.80) (100.67,3.18) (104.87,2.75)
      (109.05,2.88) (113.25,2.72) (117.44,1.87) (121.64,1.77) (125.82,1.85)
      (130.02,1.46) (134.22,1.21) (138.42,0.99) (142.62,1.17) (146.79,1.09)
      (150.99,0.57) (155.19,0.69) (159.39,0.77) (163.57,0.23) (167.77,0.25)
    };
    \draw[convhybrid] plot coordinates {
      (4.20,73.09) (8.40,53.80) (12.58,37.91) (16.78,29.09) (20.97,22.82)
      (25.17,18.84) (29.35,16.59) (33.55,14.27) (37.75,12.90) (41.95,11.62)
      (46.15,10.71) (50.32,9.35) (54.52,8.59) (58.72,8.06) (62.92,7.27)
      (67.10,6.84) (71.30,6.70) (75.50,5.82) (79.69,5.38) (83.89,4.98)
      (88.07,4.78) (92.27,4.02) (96.47,3.78) (100.67,3.17) (104.87,2.72)
      (109.05,2.85) (113.25,2.70) (117.44,1.86) (121.64,1.76) (125.82,1.85)
      (130.02,1.44) (134.22,1.19) (138.42,0.98) (142.62,1.15) (146.79,1.08)
      (150.99,0.56) (155.19,0.69) (159.39,0.75) (163.57,0.22) (167.77,0.24)
    };
    \draw[convbf] plot coordinates {
      (4.20,73.12) (8.40,53.30) (12.58,38.49) (16.78,29.24) (20.97,23.10)
      (25.17,19.09) (29.35,16.85) (33.55,14.50) (37.75,13.10) (41.95,11.78)
      (46.15,10.87) (50.32,9.53) (54.52,8.73) (58.72,8.19) (62.92,7.40)
      (67.10,6.98) (71.30,6.84) (75.50,5.96) (79.69,5.52) (83.89,5.11)
      (88.07,4.90) (92.27,4.14) (96.47,3.88) (100.67,3.28) (104.87,2.85)
      (109.05,2.98) (113.25,2.81) (117.44,1.96) (121.64,1.86) (125.82,1.96)
      (130.02,1.53) (134.22,1.29) (138.42,1.08) (142.62,1.25) (146.79,1.18)
      (150.99,0.67) (155.19,0.78) (159.39,0.85) (163.57,0.33) (167.77,0.35)
    };
  \end{tikzpicture}
  \caption{FG-OLMoE (8 GPUs)}
  \label{fig:app-e2e-tokens-fg}
\end{subfigure}\hfill%
\begin{subfigure}[t]{0.48\textwidth}
  \centering
  \begin{tikzpicture}[e2etokplot]
    \path[use as bounding box] (-34,-23) rectangle (186,81);
    \foreach \idx/\lbl in {0/1.67,1/1.68,2/1.69,3/1.70,4/1.71} {%
      \draw[e2egrid] (0,{19*\idx}) -- (176,{19*\idx});
      \node[anchor=east] at (-3.5,{19*\idx}) {\lbl};
    }%
    \draw[e2eaxis] (0,78) -- (0,0) -- (176,0);
    \foreach \pos/\val in {0.00/0,40.00/250,80.00/500,120.00/750,160.00/1{,}000} {%
      \draw[e2eaxis] (\pos,0) -- (\pos,-1.8);
      \node[anchor=north] at (\pos,-3.2) {\val};
    }%
    \node[anchor=north] at (88,-13.5) {Training tokens (M)};
    \node[rotate=90] at (-27,38) {Cumulative training loss};
    \draw[convours] plot coordinates {
      (4.19,66.75) (8.39,51.66) (12.58,45.38) (16.78,41.72) (20.97,37.39)
      (25.17,36.39) (29.36,35.01) (33.55,32.95) (37.75,31.15) (41.94,30.98)
      (46.14,30.19) (50.33,28.45) (54.53,26.91) (58.72,27.03) (62.91,27.51)
      (67.11,26.51) (71.30,24.95) (75.50,24.59) (79.69,24.53) (83.89,24.48)
      (88.08,24.78) (92.27,24.17) (96.47,23.11) (100.66,22.32) (104.86,22.09)
      (109.05,22.17) (113.25,22.17) (117.44,21.95) (121.63,21.68) (125.83,21.01)
      (130.02,20.05) (134.22,19.94) (138.41,19.48) (142.61,19.21) (146.80,19.15)
      (150.99,19.00) (155.19,19.07) (159.38,18.58) (163.58,18.38) (167.77,18.07)
    };
    \draw[convhybrid] plot coordinates {
      (4.19,66.75) (8.39,51.62) (12.58,45.37) (16.78,41.69) (20.97,37.37)
      (25.17,36.36) (29.36,34.99) (33.55,32.93) (37.75,31.12) (41.94,30.97)
      (46.14,30.19) (50.33,28.46) (54.53,26.92) (58.72,27.03) (62.91,27.51)
      (67.11,26.51) (71.30,24.95) (75.50,24.59) (79.69,24.54) (83.89,24.49)
      (88.08,24.79) (92.27,24.18) (96.47,23.12) (100.66,22.33) (104.86,22.10)
      (109.05,22.19) (113.25,22.19) (117.44,21.97) (121.63,21.70) (125.83,21.02)
      (130.02,20.06) (134.22,19.95) (138.41,19.50) (142.61,19.23) (146.80,19.16)
      (150.99,19.01) (155.19,19.07) (159.38,18.59) (163.58,18.39) (167.77,18.08)
    };
    \draw[convbf] plot coordinates {
      (4.19,65.63) (8.39,50.50) (12.58,44.20) (16.78,40.50) (20.97,36.19)
      (25.17,35.17) (29.36,33.79) (33.55,31.72) (37.75,29.92) (41.94,29.76)
      (46.14,28.98) (50.33,27.24) (54.53,25.70) (58.72,25.81) (62.91,26.28)
      (67.11,25.29) (71.30,23.73) (75.50,23.36) (79.69,23.31) (83.89,23.26)
      (88.08,23.56) (92.27,22.95) (96.47,21.90) (100.66,21.10) (104.86,20.88)
      (109.05,20.95) (113.25,20.96) (117.44,20.73) (121.63,20.47) (125.83,19.79)
      (130.02,18.83) (134.22,18.72) (138.41,18.27) (142.61,18.00) (146.80,17.93)
      (150.99,17.78) (155.19,17.84) (159.38,17.35) (163.58,17.15) (167.77,16.84)
    };
  \end{tikzpicture}
  \caption{Nemotron 3 Super (64 GPUs)}
  \label{fig:app-e2e-tokens-nemotron}
\end{subfigure}
\endgroup
  \caption{End-to-end loss trajectories as a function of consumed
  training tokens over 1.05B tokens on
  (\subref{fig:app-e2e-tokens-fg})~FG-OLMoE (8~GPUs, 4,000 steps;
  validation loss) and (\subref{fig:app-e2e-tokens-nemotron})~Nemotron~3
  Super (64~GPUs, 1,000 steps; cumulative mean training loss).}
  \Description{Two side-by-side plots with a shared legend comparing
  BF16 All-to-All, MXFP8 HybridEP, and \sys by consumed training
  tokens up to 1.05B tokens. All three curves overlap closely on both
  FG-OLMoE and Nemotron 3 Super.}
  \label{fig:app-e2e-tokens}
\end{figure*}
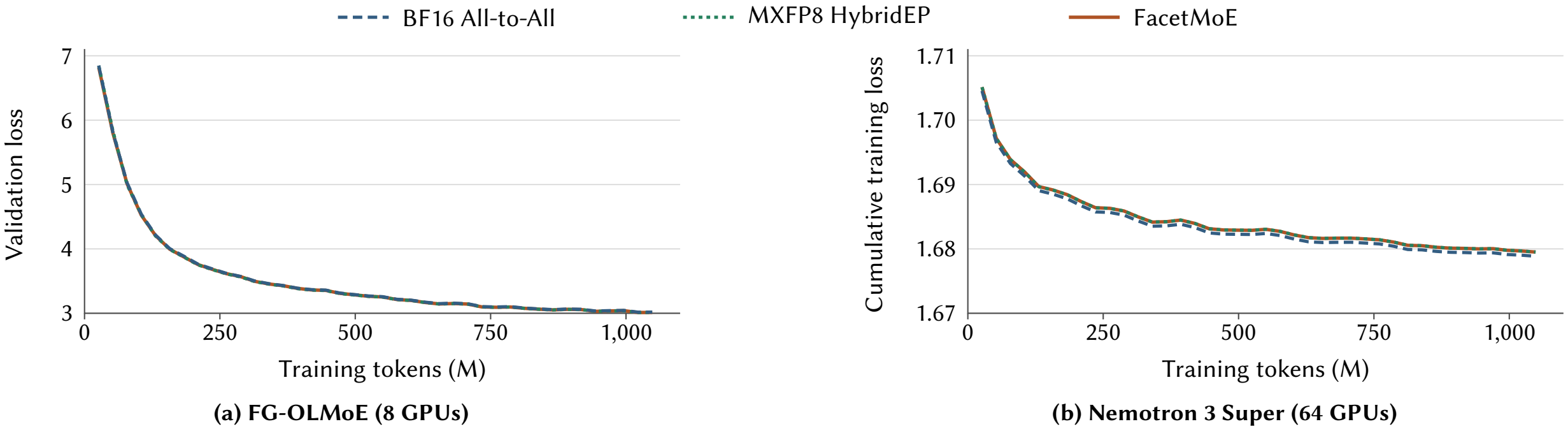

\noindent\textbf{Token-indexed convergence and numerical stability.}
Figure~\ref{fig:app-e2e-tokens} plots the token-indexed loss
trajectories corresponding to the time-to-quality curves in
Figure~\ref{fig:eval-e2e-time}.
Across all 4,000-step FG-OLMoE runs and 1,000-step Nemotron~3 Super
runs, every system completed training with zero NaN/Inf values or
skipped iterations and passed full-rank SHA-256 checkpoint-resume
digest checks.
On FG-OLMoE (Figure~\ref{fig:app-e2e-tokens}\subref{fig:app-e2e-tokens-fg}),
the three systems follow virtually identical trajectories across all
40 validation checkpoints, reaching final losses of 3.0185, 3.0128,
and 3.0132; over the second half of training (steps 2,000--4,000),
the paired validation-loss difference between \sys and MXFP8
HybridEP averages $+0.0010$ ($+0.0001$ to $+0.0021$), well within
single-seed variation, while \sys averages $0.0047$ lower than
BF16 All-to-All.
After the initial warm-up phase (steps 401--4,000), \sys sustains
48,977\,tokens/s/GPU compared with 36,048\,tokens/s/GPU for selective
MXFP8 HybridEP ($1.36\times$) and 25,217\,tokens/s/GPU for BF16
All-to-All ($1.94\times$).

On Nemotron~3 Super, prior to the 64-GPU runs we verified \sys's
LatentMoE layer (windowed Tensor Core router, MXFP8 latent
AllGather--ReduceScatter, and producer-fused squared-ReLU MXFP8
kernels with fused backward replay) against a distributed FP32
reference on Layer~1 of the pretrained checkpoint across eight GPUs,
achieving 100.0\% Top-22 expert-selection agreement and relative $L_2$
errors of 1.15\% on layer outputs and 2.91\% on input gradients
(0.29\% on the BF16 evaluation path).
During the 1,000-step 64-GPU training runs
(Figure~\ref{fig:app-e2e-tokens}\subref{fig:app-e2e-tokens-nemotron}),
all three systems track identical cumulative training-loss dynamics
from 1.705 down to 1.679.
Across all ten 100-step paired BF16 validation checkpoints (10,240
distinct 4,096-token sequences), \sys's validation loss remains
within $[-0.00008, +0.00013]$ of BF16 All-to-All (mean $+0.00006$)
and averages $0.00005$ lower than MXFP8 HybridEP over steps 500--1,000
(1.6711 vs.\ 1.6709 and 1.6712 on the step-1,000 validation shard, and
1.6845 vs.\ 1.6844 and 1.6845 on the full-reset validation set).

\begin{table}[!ht]
  \centering
  \caption{FG-OLMoE short-run end-to-end training throughput and peak
  device memory on an eight-GPU node at 32,768 tokens per GPU
  ($\mathrm{MBS}=8$, $\mathrm{GBS}=64$, steps 21--120). Throughput is
  the mean $\pm$ population standard deviation over three runs.}
  \label{tab:app-e2e-fg-throughput}
  \small
  \setlength{\tabcolsep}{3pt}
  \begin{tabular}{@{}lrr@{}}
    \toprule
    & Throughput & Peak memory \\
    System & (tokens/s/GPU) & (GiB) \\
    \midrule
    BF16 A2A (selective) & $23{,}537\pm77$ & 197.5 \\
    MXFP8 A2A (selective) & $22{,}252\pm64$ & 180.7 \\
    MXFP8 AG--RS (selective) & $29{,}563\pm123$ & 164.2 \\
    MXFP8 HybridEP (full) & $27{,}980\pm17$ & 91.6 \\
    MXFP8 HybridEP (selective) & $33{,}070\pm67$ & 141.2 \\
    \textbf{\sys (ours)} & $\mathbf{46{,}980\pm168}$ & \textbf{63.6} \\
    \bottomrule
  \end{tabular}
\end{table}

\begin{table}[!ht]
  \centering
  \caption{FG-OLMoE end-to-end throughput (tokens/s/GPU) and peak device
  memory (GiB) across microbatch sizes on the same eight-GPU node at
  fixed $\mathrm{GBS}=64$ (\emph{sel.} denotes selective checkpointing).}
  \label{tab:app-e2e-fg-scaling}
  \small
  \setlength{\tabcolsep}{3.5pt}
  \begin{tabular}{@{}lrrrr@{}}
    \toprule
    & \multicolumn{4}{c}{Microbatch size ($\mathrm{MBS}$)} \\
    \cmidrule(l){2-5}
    System & 1 & 2 & 4 & 8 \\
    \midrule
    \multicolumn{5}{@{}l}{\emph{Throughput (tokens/s/GPU)}} \\
    BF16 A2A (sel.) & 5,480 & 9,883 & 16,881 & 23,537 \\
    MXFP8 HybridEP (full) & 7,677 & 13,855 & 22,908 & 27,980 \\
    MXFP8 HybridEP (sel.) & 9,220 & 16,149 & 26,293 & 33,070 \\
    \textbf{\sys (ours)} & \textbf{10,124} & \textbf{19,621} & \textbf{33,986} & \textbf{46,980} \\
    \midrule
    \multicolumn{5}{@{}l}{\emph{Peak device memory (GiB)}} \\
    BF16 A2A (sel.) & 48.2 & 70.3 & 109.1 & 197.5 \\
    MXFP8 HybridEP (full) & 33.6 & 40.9 & 56.4 & 91.6 \\
    MXFP8 HybridEP (sel.) & 40.5 & 54.7 & 83.7 & 141.2 \\
    \textbf{\sys (ours)} & \textbf{30.0} & \textbf{35.0} & \textbf{44.4} & \textbf{63.6} \\
    \bottomrule
  \end{tabular}
\end{table}

\noindent\textbf{FG-OLMoE dispatcher, recomputation, and microbatch sweeps.}
Table~\ref{tab:app-e2e-fg-throughput} compares all six FG-OLMoE
configurations at $\mathrm{MBS}=8$ (32,768 tokens per GPU), including
both full MoE-layer recomputation (\emph{full}, matching the
checkpointing granularity of Section~\ref{sec:eval-moe-layer} and
\sys) and Megatron-Core's selective expert-activation
recomputation (\emph{selective}).
\sys achieves $46{,}980\pm168$\,tokens/s/GPU at 63.6\,GiB peak
device memory---delivering $2.00\times$, $1.68\times$, and
$1.42\times$ speedups and 67.8\%, 30.6\%, and 55.0\% memory reductions
over BF16 All-to-All, full-recompute MXFP8 HybridEP, and selective
MXFP8 HybridEP, respectively.
Among Megatron-Core's MXFP8 dispatchers, AllGather--ReduceScatter
outperforms All-to-All by $1.33\times$ ($29{,}563$ vs.\
$22{,}252$\,tokens/s/GPU), confirming that dense collectives outperform
sparse All-to-All under Top-32 routing.
Table~\ref{tab:app-e2e-fg-scaling} sweeps $\mathrm{MBS}\in\{1,2,4,8\}$
at fixed $\mathrm{GBS}=64$: even at $\mathrm{MBS}=1$ where eight
gradient-accumulation microbatches expose host dispatch overhead,
\sys outperforms full and selective MXFP8 HybridEP by $1.32\times$
and $1.10\times$ ($1.85\times$ over BF16 All-to-All) at 30.0\,GiB.
Under an 80\,GiB per-GPU device-memory budget---where selective and
full-recompute MXFP8 HybridEP are limited to $\mathrm{MBS}=2$
(16,149\,tokens/s/GPU) and $\mathrm{MBS}=4$ (22,908\,tokens/s/GPU),
respectively---\sys sustains $\mathrm{MBS}=8$ at 63.6\,GiB,
yielding $2.91\times$ and $2.05\times$ higher reachable training
throughput.

\noindent\textbf{Nemotron 3 Super throughput and dispatcher breakdown.}
Under matched manual garbage-collection control in the 1,000-step
64-GPU runs, \sys achieves 2,891\,tokens/s/GPU (5.65\,s median
step time), outperforming BF16 All-to-All (2,149\,tokens/s/GPU,
7.60\,s) by $1.35\times$ and selective MXFP8 HybridEP
(2,097\,tokens/s/GPU, 7.79\,s) by $1.38\times$.
Table~\ref{tab:moe-app-nemotron-sweep} further compares all five
dispatchers over 120 steps on the same 64-GPU cluster under default
Python garbage collection.
MXFP8 AllGather--ReduceScatter continues to outperform MXFP8
All-to-All under both whole-window and 10th-percentile pure-GPU step
throughput, whereas switching BF16 All-to-All to unfused MXFP8
All-to-All reduces window throughput by 11.8\% and adds 11.1\,GiB of
device memory.
At $\mathrm{MBS}=1$, each local expert receives only $\sim$1,408
tokens across narrow $1{,}024\times2{,}688$ projections while latent
compression already shrinks intra-node dispatch volume by $4\times$;
discrete block-scaled quantization, 32-row alignment padding, host
metadata synchronization, and dual-layout FP8 weight caching in the
baseline stack therefore outweigh raw MXFP8 GEMM savings and offset
HybridEP's communication gains (leaving MXFP8 HybridEP 2.4\% slower
and 9.2\,GiB heavier than BF16 All-to-All under \texttt{-{}-manual-gc}).
By combining pre-routing MXFP8 latent multicast, epilogue-fused
squared-ReLU quantization, and on-chip activation replay, \sys
eliminates these overheads and lowers 64-GPU peak device memory to
131.1\,GiB---making it the only evaluated system that fits
$\mathrm{PP}=2$ training within a 141\,GiB per-GPU memory budget.

\begin{table}[!ht]
  \centering
  \caption{Five-system 120-step comparison on Nemotron~3 Super (120B-A12B)
  across 64 GPUs ($\mathrm{PP}=2$, $\mathrm{EP}=8$, $\mathrm{DP}=32$,
  $\mathrm{MBS}=1$, $\mathrm{GBS}=256$) under default Python GC. Window
  and $p_{10}$ report steps 21--120 throughput and 10th-percentile
  pure-GPU step throughput (tokens/s/GPU); Alloc.\ and Device report
  PyTorch allocated and NVML device peak memory (GiB).}
  \label{tab:moe-app-nemotron-sweep}
  \small
  \setlength{\tabcolsep}{2.2pt}
  \begin{tabular}{@{}lrrrrr@{}}
    \toprule
    System & Window & $p_{10}$ & Alloc. & Device & Val.\ loss \\
    \midrule
    BF16 A2A (sel.) & 1,728 & 2,097 & 145.0 & 158.3 & 1.6867 \\
    MXFP8 A2A (sel.) & 1,523 & 1,907 & 155.9 & 169.4 & 1.6866 \\
    MXFP8 AG--RS (sel.) & 1,576 & 2,014 & 156.4 & 166.7 & 1.6867 \\
    MXFP8 HybridEP (sel.) & 1,756 & 2,110 & 155.8 & 167.0 & 1.6867 \\
    \textbf{\sys (ours)} & \textbf{2,214} & \textbf{2,896} & \textbf{120.1} & \textbf{130.5} & \textbf{1.6866} \\
    \bottomrule
  \end{tabular}
\end{table}

\end{document}